\documentclass{SciPost}
\hypersetup{
    colorlinks,
    linkcolor={red!50!black}, 
    citecolor={blue!50!black},
    urlcolor={blue!80!black}
}
\usepackage[normalem]{ulem}
\usepackage[bitstream-charter]{mathdesign}
\usepackage[capitalize]{cleveref}

\usepackage{xspace}
\usepackage[T1]{fontenc} 
\usepackage{longtable}
\usepackage{graphicx,slashed,multirow,mathtools,sidecap,tikz,bm,enumitem,booktabs,array,makecell}
\usepackage[svgnames]{xcolor}
\usepackage{physics}
\usepackage{multirow}
\usepackage{xspace}
\usepackage{subcaption}
\usepackage{units}
\usepackage{textcomp}
\usepackage{array}
\newcolumntype{P}[1]{>{\centering\arraybackslash}p{#1}}

\DeclareSymbolFont{usualmathcal}{OMS}{cmsy}{m}{n}
\DeclareSymbolFontAlphabet{\mathcal}{usualmathcal}

\fancypagestyle{SPstyle}{
\fancyhf{}
\lhead{\colorbox{scipostblue}{\bf \color{white} ~SciPost Physics Community Reports}}
\rhead{{\bf \color{scipostdeepblue} ~Submission }}

\fancyfoot[C]{\textbf{\thepage}}
}

\newcommand{\s}{\newline \vspace*{-3.5mm}}
\newcommand{\beq}{\begin{eqnarray}}
\newcommand{\eeq}{\end{eqnarray}}
\newcommand{\mathcalR}{\mathcal{R}}
\newcommand{\diag}{\text{diag}}

\newcommand{\RBc}[1]{{\color{blue} [RB: #1]}}

\newcommand{\eqn}{equation}
\newcommand{\GeV}{{\ensuremath\,\rm GeV}\xspace}
\newcommand{\TeV}{{\ensuremath\,\rm TeV}\xspace}
\newcommand{\fb}{{\ensuremath\,\rm fb}\xspace}
\newcommand{\lb}{\left (}
\newcommand{\rb}{\right )}

\begin{document}

\pagestyle{SPstyle}

\begin{center}{\Large \textbf{\color{scipostdeepblue}{
Di-Higgs Beyond-Standard Model Benchmarks 
}}}\end{center}

\begin{center}\textbf{
Henning Bahl\textsuperscript{1a},
Rafael Boto\textsuperscript{2b},
Johannes Braathen\textsuperscript{3c},
Guglielmo Coloretti\textsuperscript{4d},
Angela Conaci\textsuperscript{5e},
Andreas Crivellin\textsuperscript{6,7f},
Stefania De~Curtis\textsuperscript{8g},
Luigi Delle Rose\textsuperscript{5h},
Atri Dey\textsuperscript{9i},
Felix Egle\textsuperscript{3j},
Karim Elyaouti\textsuperscript{2k},
Martin Gabelmann\textsuperscript{10l},
Howard E.~Haber\textsuperscript{11m},
Sven Heinemeyer\textsuperscript{12n},
Anirban Karan\textsuperscript{13o},
Stefano Moretti\textsuperscript{9,14p},
Margarete M\"uhlleitner\textsuperscript{2q},
Wrishik Naskar\textsuperscript{3r},
Debankana Nath\textsuperscript{3s},
Mohamed Ouchemhou\textsuperscript{15t},
Snehashis Parashar\textsuperscript{16u},
Kateryna Radchenko Serdula\textsuperscript{12v},
Maimoona Razzaq\textsuperscript{5w},
Tania Robens\textsuperscript{15x},
Rui Santos\textsuperscript{17y},
Souad Semlali\textsuperscript{14,18z},
Claire H.~Shepherd-Themistocleous\textsuperscript{18aa},
Alain Verduras Schaeidt\textsuperscript{3bb},
Georg Weiglein\textsuperscript{3,19cc}
}\end{center}

\begin{center}

{\bf 1} Institut für Theoretische Physik, Universität Heidelberg, Philosophenweg 16,\\
69120 Heidelberg, Germany\\

{\bf 2} Institute for Theoretical Physics, Karlsruhe Institute of Technology,
Wolfgang-Gaede-Str. 1, 76131 Karlsruhe, Germany\\

{\bf 3} Deutsches Elektronen-Synchrotron DESY,
Notkestr.~85, 22607 Hamburg, Germany\\

{\bf 4} INFN, Sezione di Bologna,
Via Irnerio 46, 40126 Bologna, Italy\\

{\bf 5} Dipartimento di Fisica, Università della Calabria,
87036 Arcavacata di Rende, Cosenza, Italy\\

{\bf 6} Grup de F\'isica Te\`orica, Departament de F\'isica,
Universitat Aut\`onoma de Barcelona,
E-08193 Bellaterra (Barcelona), Spain\\

{\bf 7} ICREA, Instituci\'o Catalana de Recerca i Estudis Avan\c{c}ats,
Passeig de Llu\'is Companys 23, 08010 Barcelona, Spain\\

{\bf 8} INFN Sezione di Firenze, Department of Physics and Astronomy,
University of Florence, Via~Sansone, 1,
50029 Sesto Fiorentino, Firenze, Italy\\

{\bf 9} Department of Physics and Astronomy, Uppsala University,
Box 516, 75120 Uppsala, Sweden\\

{\bf 10} Albert-Ludwigs-Universit{\"a}t Freiburg, Physikalisches Institut,
Hermann-Herder-Str.~3, 79104 Freiburg, Germany\\

{\bf 11} Santa Cruz Institute for Particle Physics,
University of California, 1156 High Street,
Santa Cruz, CA 95064, USA\\

{\bf 12} Instituto de F\'isica Te\'orica (UAM/CSIC),
Universidad Aut\'onoma de Madrid,
Cantoblanco, 28049 Madrid, Spain\\

{\bf 13} Instituto de F\'isica Corpuscular (UV-CSIC),
E-46980 Paterna, Valencia, Spain\\

{\bf 14} School of Physics and Astronomy,
University of Southampton, Southampton SO17 1BJ,
United Kingdom\\

{\bf 15} Rudjer Boskovic Institute,
Bijenicka cesta 54, 10000 Zagreb, Croatia\\

{\bf 16} Institute of Physics,
Bhubaneswar, Odisha-751005, India\\

{\bf 17} Departamento de F\'{\i}sica, Faculdade de Ci\^{e}ncias,
Universidade de Lisboa, 1749-016 Lisboa, Portugal\\
and Centro de F\'{\i}sica Te\'{o}rica e Computacional,
Faculdade de Ci\^{e}ncias,
Universidade de Lisboa, Campo Grande, Edif\'{\i}cio C8,
1749-016 Lisboa, Portugal.\\

{\bf 18} Particle Physics Department,
Rutherford Appleton Laboratory,
Chilton, Didcot, Oxon OX11 0QX, United Kingdom\\

{\bf 19} II.\ Institut f\"ur Theoretische Physik,
Universit\"at Hamburg, Luruper Chaussee 149,\\
22761 Hamburg, Germany



\vspace{0.5truecm}

a \href{mailto:bahl@thphys.uni-heidelberg.de}{\small bahl@thphys.uni-heidelberg.de}\,,\\
b \href{mailto:rafael.boto@kit.edu}{\small rafael.boto@kit.edu}\,,\\
c \href{mailto:johannes.braathen@desy.de}{\small johannes.braathen@desy.de}\,,\\
d \href{mailto:guglielmo.coloretti@bo.infn.it}{\small guglielmo.coloretti@bo.infn.it}\,,\\
e \href{mailto:angela.conaci@unical.it}{\small angela.conaci@unical.it}\,,\\
f \href{mailto:andreas.crivellin@icrea.cat}{\small andreas.crivellin@icrea.cat}\,,\\
g \href{mailto:decurtis@fi.infn.it}{\small decurtis@fi.infn.it}\,,\\
h \href{mailto:luigi.dellerose@unical.it}{\small luigi.dellerose@unical.it}\,,\\
i \href{mailto:atri.dey@physics.uu.se}{\small atri.dey@physics.uu.se}\,,\\
j \href{mailto:felix.egle@desy.de}{\small felix.egle@desy.de}\,,\\
k \href{mailto:karim.elyaouti@partner.kit.edu}{\small karim.elyaouti@partner.kit.edu}\,,\\
l \href{mailto:martin.gabelmann@physik.uni-freiburg.de}{\small martin.gabelmann@physik.uni-freiburg.de}\,,\\
m \href{mailto:haber@scipp.ucsc.edu}{\small haber@scipp.ucsc.edu}\,,\\
n \href{mailto:Sven.Heinemeyer@cern.ch}{\small Sven.Heinemeyer@cern.ch}\,,\\
o \href{mailto:kanirban@ific.uv.es}{\small kanirban@ific.uv.es}\,,\\
p \href{mailto:stefano.moretti@cern.ch}{\small stefano.moretti@cern.ch}\,,\\
q \href{mailto:margarete.muehlleitner@kit.edu}{\small margarete.muehlleitner@kit.edu}\,,\\
r \href{mailto:wrishik.naskar@desy.de}{\small wrishik.naskar@desy.de}\,,\\
s \href{mailto:debankana.nath@desy.de}{\small debankana.nath@desy.de}\,,\\
t \href{mailto:ouchemhou2@gmail.com}{\small ouchemhou2@gmail.com}\,,\\
u \href{mailto:snehashis.p@iopb.res.in}{\small snehashis.p@iopb.res.in}\,,\\
v \href{mailto:kateryna.radchenko@desy.de}{\small kateryna.radchenko@desy.de}\,,\\
w \href{mailto:maimoonarazzaq10@gmail.com}{\small maimoonarazzaq10@gmail.com}\,,\\
x \href{mailto:trobens@irb.hr}{\small trobens@irb.hr}\,,\\
y \href{mailto:rasantos@ciencias.ulisboa.pt}{\small rasantos@ciencias.ulisboa.pt}\,,\\
z \href{mailto:soaud.semlali@soton.ac.uk}{\small souad.semlali@soton.ac.uk}\,,\\
aa \href{mailto:Claire.Shepherd@stfc.ac.uk}{\small Claire.Shepherd@stfc.ac.uk}\,,\\
bb \href{mailto:alain.verduras@desy.de}{\small alain.verduras@desy.de}\,,\\
cc \href{mailto:georg.weiglein@desy.de}{\small georg.weiglein@desy.de}\\

\vspace{0.5truecm}
Editors: Karim Elyaouti, Margarete M\"uhlleitner, and Tania Robens
\end{center}

\begin{abstract}
While the LHC experiments have tested the Standard Model (SM) of particle physics with impressive precision, there is still ample room left for physics beyond the SM (BSM), which may reveal itself in signatures involving multiple scalars in the final state. 
Multi-scalar production processes are of particular interest as they allow for the determination of the scalar self-couplings that in turn determine the structure of the Higgs potential which plays an important role in the evolution of the universe. In this contribution, we discuss new physics scenarios that allow for additional scalar particle content and give rise to the production of two (or even multiple) Higgs bosons in different channels and scenarios. We present benchmark points for archetypical Higgs sector extensions highlighting different characteristics of BSM physics, aimed at guiding experiments in the setup of their analyses. We furthermore point out BSM effects that can considerably modify the differential distributions of di-Higgs production cross sections, and that have to be taken into account in experimental analyses for the consistent interpretation of the results in the BSM context. They may emerge from additional resonances or significantly enhanced loop corrections to the scalar self-couplings in certain Higgs sector extensions and parameter regions. We provide insight into possible improved methodologies to take into account all quantum mechanical effects in such searches in a coherent way. 
\end{abstract}
\clearpage
\tableofcontents


\section{Introduction}
The discovery of the Higgs boson in 2012 marked a milestone for particle physics and structurally completed the Standard Model (SM) of particle physics. The subsequent investigation of the Higgs properties revealed its couplings to SM particles to be very SM-like \cite{ATLAS:2022vkf,CMS:2022dwd}. The Higgs sector itself, however, still leaves room for physics beyond the SM (BSM). At the Large Hadron Collider (LHC), the trilinear and quartic Higgs self-couplings are directly accessible in Higgs pair and triple Higgs production, respectively \cite{Djouadi:1999rca,DiMicco:2019ngk}. Here, the gluon fusion process provides the dominant production channel \cite{Baglio:2012np}. The cross section for triple Higgs production is of the order of ab and extremely challenging \cite{Plehn:2005nk,Binoth:2006ym,Stylianou:2023tgg}. The gluon fusion cross section for SM-like Higgs pair production with a value of 31.05~fb at FT$_{\text{approx}}$ and for a center-of-mass (c.m.)~energy of $\sqrt{s}=13$~TeV, however, can be tested by the LHC experiments.\footnote{At FT$_{\text{approx}}$ \cite{Grazzini:2018bsd} the cross section is computed at next-to-next-to-leading order (NNLO) in quantum chromodynamics (QCD) in the heavy-top limit \cite{deFlorian:2013uza,deFlorian:2013jea,Grigo:2014jma} with full leading-order (LO) \cite{Glover:1987nx,Plehn:1996wb} and next-to-leading-order (NLO) \cite{Borowka:2016ehy,Borowka:2016ypz,Baglio:2018lrj,Baglio:2020ini,Baglio:2020wgt} mass effects and full mass dependence in the one-loop double real corrections at NNLO QCD \cite{Grazzini:2018bsd}.} 
Non-resonant Higgs pair production searches have constrained the trilinear Higgs self-coupling, by ATLAS  to lie between $-1.5$ and 6.5 times the SM value at 95\% confidence level (C.L.)~\cite{ATLAS:2026pdi}, and by CMS to $-1.35$ and $6.37$ times the SM value at 95\% C.L.~\cite{CMS:2025ngq}, assuming all other involved couplings to be SM-like. \s

Despite the success of the SM in the description of the fundamental processes of Nature, there are open questions that cannot be answered by it, among which the nature of Dark Matter (DM) and the question why there is more matter than antimatter in the universe \cite{WMAP:2012fli}, belong to the most prominent ones. They require BSM physics, which often comes with extended Higgs sectors. The study of the vacuum structure of these BSM models can give us valuable insight. Higgs self-couplings play an important role in the mechanism of electroweak baryogenesis, which provides a dynamical explanation of the matter-antimatter asymmetry. Moreover, depending on the imposed symmetries on the Higgs potential, the Higgs can act as a portal to the dark sector. \s

The large variety of the BSM landscape induces a plethora of new effects in the di-Higgs signatures. In view of the challenge in extracting the trilinear Higgs self-coupling(s) from small cross sections that face a large background, guidance provided by theory is of utmost importance. This concerns information both on what kind of (sometimes exotic) signatures may be expected and on how the interpretation of observables can be affected by BSM effects. 
In this contribution, we examine archetypical Higgs sector extensions exhibiting different complexity and incorporating different symmetries. We will provide Higgs pair production benchmark points for experiments that exhibit distinctive features, and discuss the interpretation of di-Higgs observables in view of new significant effects arising from extended Higgs sectors. \s

{Before moving on to the main body of the paper, we take the occasion to discuss the application of higher-order corrections to gluon fusion into a pair of BSM Higgs bosons. For the UV-complete non-supersymmetric models, the QCD corrections, which are significant, can be taken over from the SM case in the heavy top limit, with straightforward modifications of the involved couplings and the addition of diagrams stemming from the further Higgs scalars contributing to the process, cf.~e.g.~\cite{Abouabid:2021yvw}. This includes the caveat, however, that the bottom-loop contributions to the cross section do not play an important role for the considered scenario. This cannot be guaranteed for enhanced bottom-quark couplings as they may arise in certain Higgs-sector extensions. The QCD corrections including full top-quark mass effects so far only exist for the production of two CP-even or two CP-odd bosons in the 2-Higgs Doublet Model \cite{Baglio:2023euv}. In the case of the CP-violating 2-Higgs Doublet Model, QCD corrections to the additional diagram from the $Z$-boson exchange must be considered and have been provided in \cite{Grober:2017gut}. In composite Higgs models, the QCD corrections to additional new diagrams have to be taken into account \cite{Grober:2015cwa,Grober:2016wmf,Gillioz:2012se,DeCurtis:2023pus}. In supersymmetry, furthermore the (supersymmetric) QCD corrections to the stop and sbottom loop contributions would have to be added, for which at present no public code is available. For the inclusion of the (supersymmetric) QCD corrections at next-to-next-to leading-order (SUSY) QCD to single Higgs production in case of resonant Higgs pair production, the code  using \texttt{SuSHi} ~\cite{Harlander:2012pb,Liebler:2015bka,Harlander:2016hcx} can be used in the case of the CP-conserving 2-Higgs Doublet Model or the (next-to-)minimal supersymmetric extensions of the SM. In the following analyses, at some places an approximate $K$-factor, the ratio of the higher-order to the leading-order cross section, of 2, respectively, of 2.2, is used for the production of a SM-like Higgs pair in the CP-conserving and CP-violating 2-Higgs-Doublet Model and its singlet extension and for the Aligned 2-Higgs-Doublet Model. The comparison with the actual calculation in the respective model in the heavy-top limit shows that a $K$-factor of $2 \pm 0.2$ is a good approximation. As for the electroweak corrections, these are model-dependent and quite involved, and there do not exist results for the complete next-to-leading order electroweak corrections to Higgs pair production in beyond-Standard Model Higgs sectors yet. In this contribution, the effect of modified effective trilinear Higgs self-couplings due to electroweak higher-order corrections will be discussed to give first hints about the impact of this kind of corrections.} \s

The outline of this contribution is as follows: In Sec.~\ref{sec:model}, we briefly introduce the models discussed subsequently, in order to set the notation and to be self-contained. Benchmarks for maximum resonant di-Higgs production in the CP-conserving and in the CP-violating 2-Higgs Doublet Model as well as in the singlet-extended 2-Higgs Doublet Model are presented in Sec.~\ref{sec:resonant_diHiggs_production}. Benchmarks for di-Higgs production in the Aligned 2-Higgs Doublet Model are given in Sec.~\ref{sec:a2hdm-benchmarks}. 
Section~\ref{sec:trsmbenchmarks} discusses benchmarks for multi-scalar production in the Two-Real Singlet Model. Benchmarks for di-Higgs production in the Composite 2-Higgs-Doublet Model are given in Sec.~\ref{sec:composite2hdm-benchmarks}, and for exotic Higgs-to-Higgs decays as they may arise in the 2-Higgs Doublet Model, the Next-to-Minimal Supersymmetric extension of the SM as well as the New Minimal Supersymmetric SM are displayed in Sec.~\ref{sec:exoticbenchmarks}. Section~\ref{sec:proposal} presents a proposal for improved experimental analyses of resonant BSM Higgs pair production, Sec.~\ref{sec:multipleresonances} contains the extension of the discussion to multiple scalar resonances in di-Higgs production. The impact of two-loop corrections to trilinear scalar couplings on di-Higgs production in the Real 2-Higgs Doublet Model is analyzed in Sec.~\ref{sec:2loopimpact}. Section~\ref{sec:newphysicsimpact} discusses the impact of new-physics contributions on the experimental determination of the trilinear Higgs self-coupling between SM-like Higgs bosons. Section \ref{sec:concl} contains the conclusions.

\section{The Models}\label{sec:model}

In this section, we briefly introduce the models that will be used later to exemplify features of multi-scalar production at the LHC. The introductions aim at describing the main features of the models and set the used notation. We refer the reader to the specific literature for further detailed information.

\subsection{The Real 2-Higgs Doublet Model (R2HDM)}

\textit{Authors:  R.~Boto, K.~Elyaouti, S.~Heinemeyer, M.~M\"uhlleitner, K.~Radchenko Serdula, R.~Santos, G.~Weiglein \s}

In this section we discuss one version of the Charge-Parity (CP) conserving 2HDM \cite{Lee:1973iz,Branco:2011iw}, which we refer to here as the R2HDM. The Higgs potential is built with two $SU(2)_L$ Higgs doublets $\Phi_1$ and $\Phi_2$ and invariant under the $\mathbb{Z}_2$ transformation $\Phi_1\rightarrow \Phi_1,\ \Phi_2
\rightarrow -\Phi_2$, which is softly broken by the dimension- two term $m_{12}^2$ in the  tree-level potential given by
\begin{align}
\begin{split}
V_{\text{R2HDM}} &= m_{11}^2 \Phi_1^\dagger \Phi_1 + m_{22}^2
\Phi_2^\dagger \Phi_2 - \left[m_{12}^2 \Phi_1^\dagger \Phi_2 +
  \mathrm{h.c.} \right] + \frac{1}{2} \lambda_1 ( \Phi_1^\dagger
\Phi_1)^2 +\frac{1}{2} \lambda_2 (\Phi_2^\dagger \Phi_2)^2 \\
&\quad + \lambda_3 (\Phi_1^\dagger \Phi_1)(\Phi_2^\dagger\Phi_2) +
\lambda_4 (\Phi_1^\dagger \Phi_2)(\Phi_2^\dagger \Phi_1)
+ \left[ \frac{1}{2} \lambda_5 (\Phi_1^\dagger\Phi_2)^2  + \mathrm{h.c.} \right] \ .
\end{split}\label{eq:model_1}
\end{align}
The parameters $\lambda_{1-4}$, $m^2_{11}$ and $m^2_{22}$ are real, while $m_{12}^2$ and $\lambda_{5}$ in general can be complex and are chosen to be real here to ensure CP conservation. 
The Higgs doublets can be parameterized in terms of the real fields $\rho_{i}$,
$\eta_i$, $\zeta_i$, and $\psi_i$ ($i=1,2$), and the real vacuum expectation values (VEVs) $v_1$ and $v_2$, as
\begin{align}
    \Phi_1 = \frac{1}{\sqrt{2}}\begin{pmatrix}\zeta_1+i\psi_1\\\rho_1+v_1+i\eta_1\end{pmatrix}\,,\quad\Phi_2 = \frac{1}{\sqrt{2}}\begin{pmatrix}\zeta_2+i\psi_2\\\rho_2+v_2+i  \eta_2\end{pmatrix}\,,
\label{eq:2hdmparam}
\end{align}
with $\sqrt{v_1^2 + v_2^2} \equiv v \approx 246 \mbox{ GeV}$.
The ratio of the CP-even VEVs is given by the mixing
angle $\beta$ as
\beq
\tan\beta = \frac{v_2}{v_1} \;.
\eeq
After electroweak symmetry breaking (EWSB), the Higgs spectrum consists of two scalar, $H_{1,2}$, and one
pseudoscalar, $A$, Higgs bosons, as well as a charged Higgs pair,
$H^\pm$. We take $H_1$ to be the lighter of the two CP-even Higgs bosons, i.e.~$m_{H_1} <
 m_{H_2}$. The mixing angles of the rotation matrix from the interaction to the mass basis are given by $\beta$ in the neutral CP-odd and charged Higgs sector, respectively, and by $\alpha$ in the neutral CP-even Higgs sector. They determine the phenomenology of the Higgs sector. 
The tree-level Higgs sector can be parametrized by eight input parameters which we choose as
\beq
v\,,\; \tan\beta\,, \; \alpha \,, \; m_{H_1} \,,\; m_{H_2} \,,\; m_{A} \,,\; m_{H^\pm} \,, \; m_{12}^2 \;.
\label{eq:2hdminput}
\eeq
Invariance under the $\mathbb{Z}_2$ symmetry is imposed to prevent  tree-level flavor-changing neutral couplings, which are  very constrained experimentally. The invariance leads to natural flavor conservation \,\cite{Glashow:1976nt,Paschos:1976ay}  by extending the symmetry to the Yukawa sector such that each of the three families of fermions couples to one and only one scalar field. Introducing the \mbox{up-, down-} and lepton-type fermion doublets as $\Phi_u$, $\Phi_d$ and $\Phi_\ell$, for  the doublet $\Phi_i\,(i=1,2)$ that respectively couples to up-type, down-type and charged leptons, there are four possible Yukawa types of the softly broken $\mathbb{Z}_2$ symmetric 2HDM:
\begin{itemize}
\item
Type-I:
$\Phi_u=\Phi_d=\Phi_\ell \equiv \Phi_2$
\item
Type-II:
$\Phi_u \equiv \Phi_2 \neq \Phi_d=\Phi_\ell \equiv \Phi_1$
\item
Lepton-Specific (LS):
$\Phi_u=\Phi_d \equiv \Phi_2 \neq \Phi_\ell \equiv \Phi_1$
\item
Flipped:
$\Phi_u=\Phi_\ell \equiv \Phi_2 \neq \Phi_d \equiv \Phi_1$.
\end{itemize}

We finally note that the observed 125 GeV Higgs boson is consistent with a neutral CP-even state. The observed 125 GeV Higgs boson can be identified with either of the two CP-even scalar states: the lighter state $H_{1}$, which we will refer to as "normal hierarchy" (NH) in the following, or the heavier state $H_{2}$, denoted as "inverted hierarchy" (IH). 
\subsection{The CP-Violating 2-Higgs Doublet Model (C2HDM)}

\textit{Authors:  R.~Boto, K.~Elyaouti, M.~M\"uhlleitner, R.~Santos \s}

One of the simplest extensions of the SM with CP violation is again the softly broken $\mathbb{Z}_2$ symmetric 2HDM,
known as the C2HDM~\cite{Ginzburg:2002wt,Gunion:2002zf,Barroso:2012wz,Ginzburg:2004vp,ElKaffas:2006gdt,Arhrib:2010ju,Inoue:2014nva,Fontes:2014xva,Grzadkowski:2014ada} .
We follow the notation of~\cite{Fontes:2017zfn} and write the scalar potential as
\begin{align}
\begin{split}
V_{\text{C2HDM}} &= m_{11}^2 \Phi_1^\dagger \Phi_1 + m_{22}^2
\Phi_2^\dagger \Phi_2 - \left[m_{12}^2 \Phi_1^\dagger \Phi_2 +
  \mathrm{h.c.} \right] + \frac{1}{2} \lambda_1 ( \Phi_1^\dagger
\Phi_1)^2 +\frac{1}{2} \lambda_2 (\Phi_2^\dagger \Phi_2)^2 \\
&\quad + \lambda_3 (\Phi_1^\dagger \Phi_1)(\Phi_2^\dagger\Phi_2) +
\lambda_4 (\Phi_1^\dagger \Phi_2)(\Phi_2^\dagger \Phi_1)
+ \left[ \frac{1}{2} \lambda_5 (\Phi_1^\dagger\Phi_2)^2  + \mathrm{h.c.} \right] \ .
\end{split}\label{eq:c2hdmpot}
\end{align}
The parameters $m_{12}^2$ and $\lambda_5$ are now complex, allowing for CP violation. The parameters of the scalar potential in Eq.~\eqref{eq:c2hdmpot} are defined in the basis in which the softly broken symmetry $\mathbb{Z}_2$ is manifest and the vacuum expectation values of the two scalar fields are real and positive. The doublet fields $\Phi_i$ ($i=1,2$) are then parametrized as in Eq.~(\ref{eq:2hdmparam}).
%
%
The minimum conditions can be written as three equations, 
\begin{eqnarray}
  m_{11}^2 v_1 + \frac{\lambda_1}{2} v_1^3 + \frac{\lambda_{345}}{2} v_1
v_2^2 &=& \textrm{Re} \left(m_{12}^2\right) v_2 \;, \label{eq:mincond1} \\
m_{22}^2 v_2 + \frac{\lambda_2}{2} v_2^3 + \frac{\lambda_{345}}{2} v_1^2
v_2 &=& \textrm{Re} \left(m_{12}^2\right) v_1 \;, \label{eq:mincond2} \\
2\, \mbox{Im} (m_{12}^2) &=& v_1 v_2 \mbox{Im} (\lambda_5)
\;, \label{eq:mincond3}  
\end{eqnarray}
which, for non-zero VEVs $v_1$ and $v_2$,
 guarantee a single independent CP-violating phase if
$\mbox{Im} \left\{\lambda_5^* \left(m_{12}^2\right)^2\right\} \neq 0$
\,\cite{Ginzburg:2002wt,Gunion:2002zf,Barroso:2012wz}.
In Eqs.~\eqref{eq:mincond1} and \eqref{eq:mincond2}, we have introduced the variable
\begin{equation}
    \lambda_{345} = \lambda_3 + \lambda_4 + \textrm{Re} (\lambda_5).
\end{equation}
The diagonalization procedure starts with a
rotation to the Higgs basis~\cite{Georgi:1978ri,Donoghue:1978cj,Lavoura:1994fv,Botella:1994cs},
\begin{equation}
     \left( \begin{array}{c} {\cal H}_1 \\ {\cal H}_2 \end{array} \right) =
 R^T_H \left( \begin{array}{c} \Phi_1 \\
     \Phi_2 \end{array} \right) \equiv
 \left( \begin{array}{cc} c_\beta & s_\beta \\ - s_\beta &
     c_\beta \end{array} \right) \left( \begin{array}{c} \Phi_1 \\
     \Phi_2 \end{array} \right) \;,
\end{equation}
with
\begin{equation}
 \tan \beta \equiv \frac{v_2}{v_1} \;.
\end{equation}
The doublets in the Higgs basis can then be written,
with the Goldstone bosons $G^\pm$ and $G^0$ in ${\cal H}_1$, as
\begin{equation}
 {\cal H}_1 = \left( \begin{array}{c} G^\pm \\ \frac{1}{\sqrt{2}} (v + H^0
     + i G^0) \end{array} \right) \quad \mbox{and} \qquad
 {\cal H}_2 = \left( \begin{array}{c} H^\pm \\ \frac{1}{\sqrt{2}} (R_2
     + i I_2) \end{array} \right) \;.
\end{equation}
The mass matrix for the neutral Higgs states is defined for
$\rho_1$, $\rho_2$, cf.~Eq.~(\ref{eq:2hdmparam}), and $\rho_3\equiv I_2$ as
\begin{equation}
 \;({\cal M}^2)_{ij} = \left\langle \frac{\partial^2 V}{\partial \rho_i
  \partial \rho_j} \right\rangle,
\label{eq:c2hdmmassmat}
\end{equation}
 which can be diagonalized by a general orthogonal matrix $R$~\cite{ElKaffas:2007rq}.
That is,
\begin{equation}
R {\cal M}^2 R^T = \mbox{diag} (m_{{H_1}}^2, m_{{H_2}}^2, m_{{H_3}}^2) \;,
\end{equation}
for which we consider the choice
\begin{equation}
R =
\left(
\begin{array}{ccc}
c_1 c_2 & s_1 c_2 & s_2\\
-(c_1 s_2 s_3 + s_1 c_3) & c_1 c_3 - s_1 s_2 s_3  & c_2 s_3\\
- c_1 s_2 c_3 + s_1 s_3 & -(c_1 s_3 + s_1 s_2 c_3) & c_2 c_3
\end{array}
\right)\, ,
\label{matrixR}
\end{equation}
with the notation $s_i \equiv \sin{\alpha_i}$,
$c_i \equiv \cos{\alpha_i}$ ($i = 1, 2, 3$),
in the ranges
\begin{equation}
- \pi/2 < \alpha_1 \leq \pi/2,
\hspace{5ex}
- \pi/2 < \alpha_2 \leq \pi/2,
\hspace{5ex}
- \pi/2 < \alpha_3 \leq \pi/2.
\label{range_alpha}
\end{equation}
The model contains three neutral particles without definite CP quantum numbers,
$H_1$, $H_2$ and $H_3$, and two charged scalars $H^\pm$. The neutral Higgs boson masses are ordered as $m_{H_1} \le m_{H_2}$ $ \le m_{H_3}$. The set of independent parameters of the potential sector may be chosen as 
\begin{eqnarray}
\tan \beta,\, m_{H^\pm},\,
\alpha_1,\, \alpha_2,\, \alpha_3,\, m_{H_1},\, m_{H_2}, \, \textrm{Re}(m_{12}^2).
\label{eq:c2hdminput}
\end{eqnarray}
Following this choice, the mass of the heaviest neutral scalar is a derived quantity,
obeying
\begin{equation}
m_{H_3}^2 = \frac{m_{H_1}^2\, R_{13} (R_{12} \tan{\beta} - R_{11})
+ m_{H_2}^2\ R_{23} (R_{22} \tan{\beta} - R_{21})}{R_{33} (R_{31} - R_{32} \tan{\beta})}.
\label{m3_derived}
\end{equation}
Here, $m_{H_3}^2$ has to be a positive quantity.\footnote{ This is implemented in the optimization algorithm as a constraint that must be satisfied~\cite{deSouza:2025uxb,deSouza:2025bpl,Boto:2025ovp}, cf.~Sec.~\ref{sec:resonant_diHiggs_production}.} The $\mathbb{Z}_2$ symmetry is  extended to the Yukawa sector in order to forbid flavor-changing neutral currents (FCNCs) at tree-level, implying four different Yukawa types of the C2HDM, identical to the R2HDM. 

\subsection{The Aligned 2-Higgs Doublet Model (A2HDM)}
\label{sec:model_a2hdm}
\textit{Authors: A. Conaci, S. De Curtis, L. Delle Rose, A. Dey, A. Karan, S. Moretti and M. Razzaq \s}

Another interesting scenario with two scalar doublets is the Aligned 2-Higgs Doublet Model (A2HDM)~\cite{Pich:2009sp}. Unlike the R2HDM, the A2HDM suppresses tree-level FCNCs by postulating alignment between the Yukawa matrices in flavor space rather than imposing a $\mathbb{Z}_2$-symmetry. Although loop-induced misalignment generates small FCNCs, these remain safely below experimental limits~\cite{Penuelas:2017ikk, Braeuninger:2010td}. The A2HDM also offers a generic framework to study all different cases of R2HDM and C2HDM {together}, i.e., type I, II, X, Y, {definied above, and  additionally the inert case, which will be defined in Eq.~\eqref{eq:THDM_types_a2hdm}. Note, that the cases type X and type Y are also namend Lepton-Specific and Flipped, respectivly.} \s


Because no preferred interaction basis exists, the A2HDM is naturally formulated in the Higgs basis, where scalar doublets are defined as
\begin{equation}
\label{eq:doublet_a2hdm}
	{\cal H}_1 =  \frac{1}{\sqrt{2}} \left( \begin{array}{c} \sqrt 2\,G^\pm \\ v + H^0
		+ i G^0 \end{array} \right) \quad \mbox{and} \qquad
	{\cal H}_2 = \frac{1}{\sqrt{2}} \left( \begin{array}{c} \sqrt 2\,H^\pm \\ R_2
		+ i I_2 \end{array} \right) \,,
\end{equation}
with $G^\pm$ and $G^0$ being the Goldstone bosons corresponding to $W^\pm$ and $Z$, respectively. The scalar potential is given by
\begin{align}
	\label{eq:pot_a2hdm}
	V&=\mu_1^2\,\mathcal H_1^\dagger \mathcal H_1+\mu_2^2\,\mathcal H_2^\dagger \mathcal H_2+ \Big[\mu_3^2\,\mathcal H_1^\dagger \mathcal H_2+\mathrm{h.c.}\Big]+\frac{\lambda_1}{2}\,(\mathcal H_1^\dagger \mathcal H_1)^2+\frac{\lambda_2}{2}\,(\mathcal H_2^\dagger \mathcal H_2)^2 \nonumber \\
    &+\lambda_3\,(\mathcal H_1^\dagger \mathcal H_1)(\mathcal H_2^\dagger \mathcal H_2)
	+\lambda_4\,(\mathcal H_1^\dagger \mathcal H_2)(\mathcal H_2^\dagger \mathcal H_1) \nonumber \\
    &+\Big[\Big(\frac{\lambda_5}{2}\,\mathcal H_1^\dagger \mathcal H_2+\lambda_6 \,\mathcal H_1^\dagger \mathcal H_1 +\lambda_7 \,\mathcal H_2^\dagger \mathcal H_2\Big)(\mathcal H_1^\dagger \mathcal H_2)+ \mathrm{h.c.}\Big] \,,
\end{align}
where all parameters are real in the CP-conserving limit. Minimization conditions of the potential enforce 
	\begin{equation}
    \label{eq:min_a2hdm}
	v^2=-\frac{\mu_1^2}{\lambda_1}=-\frac{\mu_3^2}{\lambda_6} \,.
\end{equation} 
The neutral CP-even states ($H^0, R_2$) mix via the angle $\tilde\alpha$ to form the physical mass eigenstates ($H_1, H_2$), while $I_2 \equiv A$ and $H^\pm$ denote the physical pseudoscalar and charged Higgs states, respectively. The parameters $\mu_2^2$ and $\lambda_{1,4,5,6}$ can be expressed in terms of physical masses and the mixing angle $\tilde\alpha$ as
\begin{align}
\label{eq:relation_a2hdm}
	\nonumber  \mu_2^2=M_{H^\pm}^2-\,&\frac{\lambda_3}{2}v^2\, ,\;\; \lambda_1=\frac{m_{H_1}^2+m_{H_2}^2\tan^2{\tilde{\alpha}}}{v^2(1+\tan^2{\tilde{\alpha}})}\, ,\;\;  \lambda_4=\frac{1}{v^2}\left( m_{H_1}^2+M_A^2-2M_{H^\pm}^2+\frac{m_{H_2}^2-m_{H_1}^2}{1+\tan^2{\tilde{\alpha}}}\right),\\
	&\lambda_5=\frac{1}{v^2}\left( \frac{m_{H_2}^2+m_{H_1}^2\tan^2{\tilde{\alpha}}}{1+\tan^2{\tilde{\alpha}}}-M_A^2\right)\, ,\;\;\; \lambda_6=\frac{(m_{H_1}^2-m_{H_2}^2)\tan{\tilde{\alpha}}}{v^2(1+\tan^2{\tilde{\alpha}})}\,.
\end{align}
Thus, by fixing $v = 246.22\text{ GeV}$ and $m_{H_1} = 125.09\text{ GeV}$, the scalar sector is completely specified by seven independent parameters: the masses of three BSM (pseudo)scalars, the mixing angle $\tilde\alpha$ and three quartic couplings $\lambda_{2,3,7}$. The neutral scalar couplings to vector bosons ($VV \equiv WW, ZZ$) scale as 
\begin{equation}
\label{eq:hvv_a2hdm}
g_{H_1VV} = \cos\tilde{\alpha} \, g_{H_1VV}^{\text{SM}}, \qquad g_{H_2VV} = -\sin\tilde{\alpha} \, g_{H_1VV}^{\text{SM}}, \qquad g_{AVV} = 0 \,.
\end{equation}
If $Y_j^f$ denote the generic Yukawa matrices for the  scalar doublets $\mathcal H_j$ ( $j\in\{1,2\}$ and $f\in\{u,d,l\}$), the A2HDM assumes these two matrices to be proportional to each other:
\begin{equation}
\label{eq:align_a2hdm}
	Y_2^f=\varsigma_f Y_1^f \,,
\end{equation}
with $\varsigma_f$ being real in the CP-conserving scenario. Thus both the Yukawa matrices can be diagonalized simultaneously eliminating the tree-level FCNCs. In the mass basis for both scalars and fermions, the Yukawa Lagrangian thus reads 
	\begin{align}
	-\mathcal L_Y = \; \sum_{f} & \bar f M_f \mathcal P_L f + \sum_{f,\,\varphi_{i}}\;\bigg(\frac{y_f^{\varphi_{i}}}{v}\bigg)\,\varphi_{i}\,\Big[\bar f M_f \mathcal{P}_R f\Big] \nonumber \\ 
	&+ \bigg(\frac{\sqrt 2}{v}\bigg) H^+\,\Big[\bar u\,\big\{\varsigma_d V_{CKM} M_d \mathcal{P}_R-\varsigma_u M_u^\dagger V_{CKM}\mathcal{P}_L\big\}\, d+\varsigma_l\, \bar \nu M_l \mathcal P_R l\Big] + \mathrm{h.c.} \, ,
	\label{eq:lag_a2hdm}
\end{align}
where $M_f$ are the diagonal mass matrices for fermions, $V_{CKM}$ 
is the Cabibbo-Kobayashi-Masakawa (CKM) matrix, $\mathcal P_{L,R}=(1\mp\gamma^5)/2$ and $\varphi_i \in \{H_1,\, H_2,\, A\}$. Here, the neutral scalar couplings $y_f^{\varphi_{i}}$ are,
\begin{align}
y_{f}^{H_1}=\cos\tilde\alpha+\varsigma_{f}\,\sin \tilde\alpha\, ,  \quad\quad y_{f}^{H_2}=-\sin\tilde\alpha+\varsigma_{f}\,\cos \tilde\alpha\, , \quad\quad 
	y_{u}^A= -i\varsigma_{u}\, , \quad\quad\;  
	y_{d,l}^A= i\varsigma_{d,l}\, .
	\label{eq:Higgs_yuk_a2hdm}
\end{align}
The Yukawa sector is thus parameterized by 3 real alignment parameters. This brings the total count for independent parameters in the CP-conserving A2HDM to ten:
\begin{equation}
\label{eq:param_a2hdm}
	m_{H_2},\; m_A,\; m_{H^\pm},\; \tilde\alpha,\; \lambda_2,\; \lambda_3,\; \lambda_7,\; \varsigma_{u},\; \varsigma_d,\; \varsigma_l.
\end{equation}
Different scenarios in the R2HDM emerge as special cases of the A2HDM under the identification $\tilde\alpha \to [\pi/2 - (\beta - \alpha)]$ and vanishing couplings $\lambda_{6,7}$ in the interaction basis along with the alignment parameters specified as	
	\begin{align}
		\label{eq:THDM_types_a2hdm}
		&\hskip -.1cm\text{Type I:\;\,} \varsigma_{u}=\varsigma_d=\varsigma_l=\cot\beta,\;\;
		\text{Type II:\;\,} \varsigma_{u}=-\frac{1}{\varsigma_d}=-\frac{1}{\varsigma_l}=\cot\beta\, ,\;\;	\text{Inert:\;\,}\varsigma_{u}=\varsigma_d=\varsigma_l=0\, ,
		\nonumber\\
		&\quad\text{Type X:\;\;} \varsigma_{u}=\varsigma_d=-\frac{1}{\varsigma_l}=\cot\beta,
		\qquad \text{and}\qquad
		\text{Type Y:\;\;} \varsigma_{u}=-\frac{1}{\varsigma_d}=\varsigma_l=\cot\beta \, .
	\end{align}

It is worth mentioning that although we have focused on the CP-conserving scenario here, the CP-violating A2HDM introduces a very rich phenomenology~\cite{Davila:2025goc, Enomoto:2021dkl} governed by five additional CP-violating phases across the potential and Yukawa sectors.

\subsection{The Next-to-2-Higgs Doublet Model (N2HDM)}

\textit{Authors:  R.~Boto, K.~Elyaouti, M.~M\"uhlleitner, R.~Santos \s}

The Next-to-2HDM (N2HDM)~\cite{He:2008qm,Grzadkowski:2009iz,Logan:2010nw,Boucenna:2011hy,He:2011gc,Bai:2012nv,He:2013suk,Cai:2013zga,Chen:2013jvg,Guo:2014bha,Wang:2014elb,Drozd:2014yla,Campbell:2015fra,Drozd:2015gda,vonBuddenbrock:2016rmr,Muhlleitner:2016mzt,Krause:2017mal,vonBuddenbrock:2018xar,Biekotter:2019kde,Engeln:2020fld} is obtained from the {R2HDM} potential
by adding a real singlet field $\Phi_S$.
We follow closely the description of the model presented in Ref.~\cite{Muhlleitner:2016mzt}.
In terms of the two $SU(2)_L$ Higgs doublets $\Phi_1$ and $\Phi_2$,
defined in  Eq.~(\ref{eq:2hdmparam}), and the singlet field, defined as
\beq
\Phi_S=v_S+ \rho_S \;,
\eeq
the symmetry imposed corresponds to two $\mathbb{Z}_2$ symmetries,
\begin{eqnarray}
 && \Phi_1 \to \Phi_1\;, \quad \Phi_2 \to - \Phi_2\;, \quad \Phi_S \to
    \Phi_S \quad \mbox{and} \nonumber\\
 && \Phi_1 \to \Phi_1\;, \quad \Phi_2 \to \Phi_2\;, \quad \Phi_S \to -\Phi_S \;,
\label{eq:Z2SYM}
\end{eqnarray}
resulting in the N2HDM scalar potential given by
\beq
V_{\text{N2HDM}} &=&  V_{\text{R2HDM}}+ \frac{1}{2} m_S^2 \Phi_S^2 + \frac{\lambda_6}{8} \Phi_S^4 +
\frac{\lambda_7}{2} (\Phi_1^\dagger \Phi_1) \Phi_S^2 +
\frac{\lambda_8}{2} (\Phi_2^\dagger \Phi_2) \Phi_S^2 \;.
\label{eq:n2hdmpot}
\eeq
The first (softly-broken) $\mathbb{Z}_2$ symmetry corresponds to the extension of the usual 2HDM
$\mathbb{Z}_2$ symmetry to the N2HDM which, once extended to the Yukawa sector,
will forbid FCNCs at tree-level, leading to four different Yukawa types in the N2HDM, as in the 2HDM.
The second $\mathbb{Z}_2$ symmetry is exact but spontaneously
broken by the singlet VEV, and therefore does not produce a 
DM candidate. Other versions of the model choose parameters such that $v_S = 0$, yielding very interesting DM phenomenology~\cite{Engeln:2020fld, Azevedo:2021ylf}, but these scenarios are not considered in the present analysis.\s

After EWSB, we have three neutral CP-even Higgs bosons $H_{1,2,3}$
with masses ordered as 
$m_{H_1}<m_{H_2}<m_{H_3}$, one neutral CP-odd boson $A$ and a pair of charged
Higgs bosons $H^\pm$. The physical states $H_{1,2,3}$ are obtained
from the weak basis $(\rho_1, \rho_2, \rho_S)$ by an orthogonal
transformation $R$ which is defined by three mixing angles
$\alpha_{1,2,3}$ that are in the same range as in the C2HDM.
After exploiting the minimization conditions, we are left with twelve
independent input parameters for the N2HDM. For the scan, we will replace
the three mixing angles $\alpha_{1,2,3}$ by the squared $H_1$
couplings to massive gauge bosons $V$ and the top quark $t$,
$c_{H_1VV}^2$ and $c_{H_1tt}^2$, respectively{, using the expressions given in Ref.~\cite{Muhlleitner:2016mzt},} and the 
neutral mixing matrix element $R_{23}$, so that our input parameters read
\beq
\tan\beta \ , \ c_{H_1 VV}^2 \ , \ c_{H_1 tt}^2 \ , \ R_{23} \ , \
m_{H_1}\ ,\  m_{H_2}\ ,\  m_{H_3}\ ,  \ m_A \ , \  m_{H^\pm}\ , \ v , \ v_S\ ,   \
\text{and} \ m_{12}^2 \;.
\label{eq:n2hdminput}
\eeq
Like in the 2HDM, we fix sg($R_{13}$) to either $+1$ or $-1$ in order to lift the
introduced degeneracy through the squared values of
the $H_1$ couplings. This is because the relative sign between the coupling to fermions and the coupling to gauge bosons is fixed but the sign of one of the couplings is arbitrary.
The limit of the real 2HDM with an added decoupled singlet field is
obtained from the N2HDM spectrum by letting
$\alpha_{2,3} \to 0$ and $\alpha_1 \to \alpha + \pi/2$.
The shift by $\pi/2$ in this limit is necessary to match the
usual 2HDM convention.

\subsection{The 2HDM with Complex Singlet Dark Matter (S2HDM)}
\label{sec:model_S2HDM}
\textit{Authors: Henning Bahl, Johannes Braathen, Martin Gabelmann, Kateryna Radchenko Serdula, Georg Weiglein \s}


The 2HDM extended by a complex singlet has been studied in, e.g.,~\cite{Biekotter:2021ovi,Biekotter:2022bxp}, where the public tool \texttt{s2hdmTools} was developed for exploring the model and its phenomenological constraints. 
The scalar sector consists of two $SU(2)_L$ Higgs doublets, $\Phi_1$ and $\Phi_2$, and a complex scalar singlet $S$. The singlet is charged under a global $U(1)$ symmetry, which is spontaneously broken by its vacuum expectation value. The scalar potential is invariant under this global symmetry apart from a soft symmetry-breaking term that gives a mass to the corresponding pseudo-Nambu-Goldstone boson. The scalar potential reads
\begin{align}
V_{\text{S2HDM}} &=
m_{11}^2 \Phi_1^\dagger \Phi_1 + m_{22}^2 \Phi_2^\dagger \Phi_2 
+ \frac{1}{2} m_S^2 \left| S \right|^2
+ \frac{1}{2} \lambda_1 ( \Phi_1^\dagger \Phi_1)^2
+ \frac{1}{2} \lambda_2 ( \Phi_2^\dagger \Phi_2)^2  \\
& + \lambda_3 ( \Phi_1^\dagger \Phi_1 )( \Phi_2^\dagger \Phi_2 )
+ \lambda_4 ( \Phi_1^\dagger \Phi_2 )( \Phi_2^\dagger \Phi_1 )
+ \frac{1}{2} \lambda_6 |S|^4 
+ \lambda_7 | S |^2 \Phi_1^\dagger \Phi_1 
 \\
&
+ \lambda_8 | S |^2 \Phi_2^\dagger \Phi_2
+ \left( - m_{12}^2 \Phi_1^\dagger \Phi_2
+ \frac{1}{2} \lambda_5 (\Phi_1^\dagger \Phi_2)^2
- \frac{1}{4} m_\chi^2  S^2 + \text{h.c.}\right)
\ .
\label{eqscalpot}
\end{align}
Here, the $m_{12}^2$ term softly breaks the $\mathbb{Z}_2$ symmetry of the two-doublet sector, while the term proportional to $m_\chi^2$ constitutes the soft breaking of the global $U(1)$ symmetry in the singlet sector. The latter explicitly breaks the symmetry responsible for the Goldstone mode and renders the corresponding CP-odd scalar massive, such that it can serve as a pseudo-Nambu-Goldstone Dark Matter candidate. In the limit $m_\chi^2\to0$, the global $U(1)$ symmetry is restored and the mass of $\chi$ vanishes. \s

After electroweak symmetry breaking, only the electrically neutral CP-even components are assumed to acquire VEVs,
\begin{equation}
    \Phi_1 =
    \left(
    \begin{array}{c}
        \phi_1^+ \\
        \dfrac{1}{\sqrt{2}}\left(v_1+\rho_1+i\eta_1\right)
    \end{array}
    \right),
    \quad
    \Phi_2 =
    \left(
    \begin{array}{c}
        \phi_2^+ \\
        \dfrac{1}{\sqrt{2}}\left(v_2+\rho_2+i\eta_2\right)
    \end{array}
    \right),
    \quad
    S =
    \frac{1}{\sqrt{2}}
    \left(v_S+\rho_S+i\chi\right),
\end{equation}
where  $\phi_{1,2}^+$ are the charged fields, $\rho_{1,2,S}$ the neutral CP-even and $\eta_{1,2}$ and $\chi$ are the CP-odd fields. Additionally, the relations between the VEVs are
\begin{align}
v^2 &= v_1^2+v_2^2 \simeq (246~\mathrm{GeV})^2,
\qquad
\tan\beta = \frac{v_2}{v_1}.
\end{align}
The singlet VEV is chosen to be real without loss of generality. The scalar spectrum in the mass eigenstate basis consists of three CP-even neutral scalars $h_{1,2,3}$, one CP-odd doublet-like scalar $A$, the CP-odd singlet-like state $\chi$, and a pair of charged Higgs bosons $H^\pm$. The three CP-even states arise from the mixing of the neutral CP-even components of the two doublets and the singlet,
\begin{equation}
    \left(
    \begin{array}{c}
        h_1 \\ h_2 \\ h_3
    \end{array}
    \right)
    =
    R
    \left(
    \begin{array}{c}
        \rho_1 \\ \rho_2 \\ \rho_S
    \end{array}
    \right)
    \equiv
    \left(
    \begin{array}{ccc}
        c_{\alpha_1} c_{\alpha_2}
        &
        s_{\alpha_1} c_{\alpha_2}
        &
        s_{\alpha_2}
        \\[1mm]
        -\left(c_{\alpha_1}s_{\alpha_2}s_{\alpha_3}
        +s_{\alpha_1}c_{\alpha_3}\right)
        &
        c_{\alpha_1}c_{\alpha_3}
        -s_{\alpha_1}s_{\alpha_2}s_{\alpha_3}
        &
        c_{\alpha_2}s_{\alpha_3}
        \\[1mm]
        -c_{\alpha_1}s_{\alpha_2}c_{\alpha_3}
        +s_{\alpha_1}s_{\alpha_3}
        &
        -\left(c_{\alpha_1}s_{\alpha_3}
        +s_{\alpha_1}s_{\alpha_2}c_{\alpha_3}\right)
        &
        c_{\alpha_2}c_{\alpha_3}
    \end{array}
    \right)
    \left(
    \begin{array}{c}
        \rho_1 \\ \rho_2 \\ \rho_S
    \end{array}
    \right) ,
\end{equation}
where $-\pi/2 \leq \alpha_{1,2,3} \leq \pi/2$ are the three mixing angles and $c_\theta \equiv \cos\theta,\,s_\theta \equiv \sin\theta$. \s

The CP-odd states do not mix with the CP-even sector. After removing the neutral Goldstone boson associated with electroweak symmetry breaking, the remaining CP-odd doublet state is identified with $A$, while the CP-odd component of the singlet is $\chi$. Consequently, $\chi$ is stable and constitutes a viable DM candidate. \s

The model can conveniently be parameterized in terms of physical masses and mixing parameters. A commonly used set of independent input parameters is
\begin{align}
&m_{h_1},m_{h_2},m_{h_3},
m_A,m_{H^\pm},m_\chi,
\alpha_1,\alpha_2,\alpha_3,
\tan\beta,M,v_S,
\end{align}
where the parameter $M$ is related to the soft $\mathbb{Z}_2$-breaking parameter according to
\begin{align}
M^2 = \frac{m_{12}^2}{\sin\beta \cos\beta}.
\end{align}
The remaining parameters of the scalar potential can then be traded for these physical quantities using the minimization conditions and the diagonalization of the scalar mass matrices. \s

An important feature of the model is that the DM candidate $\chi$ is a pseudo-Nambu-Goldstone boson. Its interactions with the CP-even scalars are therefore constrained by the approximate global $U(1)$ symmetry, leading to the characteristic momentum suppression of the spin-independent DM--nucleon scattering amplitude. At the same time, the explicit soft breaking encoded by $m_\chi^2$ allows $\chi$ to have a non-zero mass and to obtain the observed relic abundance through thermal freeze-out. The model thus provides a simultaneous extension of the Higgs sector and a viable scalar DM candidate, while retaining a relatively compact description in terms of the physical scalar masses, mixing angles, VEVs, and soft-breaking parameter.

\subsection{The Two-Real-Singlet Model (TRSM)}\label{sec:trsm}

\textit{Authors:  M.~Ouchemhou, T.~Robens \s} 



The Two-Real-Singlet Model (TRSM) is a model that extends the SM scalar sector by two additional real gauge-singlet scalar fields \cite{Robens:2019kga,Robens:2022nnw,Robens:2025tew} and an additional $\mathbb{Z}_2^S\,\otimes\,\mathbb{Z}_2^X$ symmetry that reduces the number of free parameters in the potential. Each field acquires a VEV such that the additional symmetry is {spontaneously} broken. 
The discrete $\mathbb{Z}_2^S \otimes \mathbb{Z}_2^X$ symmetry,
$ S \rightarrow -S \,, X \rightarrow -X \,$
is imposed to forbid linear and cubic terms in the singlet fields. This leads to the following potential 
\begin{align}
V(\Phi,S,X) =\;&
-\mu_\Phi^2\, \Phi^\dagger \Phi
+ \lambda_\Phi (\Phi^\dagger \Phi)^2
+ \frac{1}{2}\mu_{S}^2 S^2
+ \frac{1}{2}\mu_X^2 X^2 \nonumber \\
&+ \frac{1}{4}\lambda_{S} S^4
+ \frac{1}{4}\lambda_X X^4
+ \frac{1}{2}\lambda_{S X} S^2 X^2 \nonumber \\
&+ \frac{1}{2}\lambda_{\Phi S} (\Phi^\dagger \Phi) S^2
+ \frac{1}{2}\lambda_{\Phi X} (\Phi^\dagger \Phi) X^2 \, .
\end{align}
It has nine real parameters,
\[
\mu_\Phi^2,\ \lambda_\Phi,\ \mu_S^2,\ \mu_X^2,\ \lambda_S,\ \lambda_X,\ \lambda_{S X},\ 
\lambda_{\Phi S},\ \lambda_{\Phi X}.
\]
The gauge eigenstates $\phi_h$, $\phi_S$, and $\phi_X$ are given by
\begin{equation}
\Phi =
\begin{pmatrix}
0 \\
\dfrac{v + \phi_h}{\sqrt{2}}
\end{pmatrix}, \qquad
S = \frac{v_S + \phi_S}{\sqrt{2}}, \qquad
X = \frac{v_X + \phi_X}{\sqrt{2}} \, .
\end{equation}
As the singlets do not couple to electroweak gauge bosons in the gauge eigenstates, they do not contribute to EWSB. Therefore, the VEV of the doublet is fixed by electroweak precision measurements to be  $v_\Phi = v_{\text{SM}}\,\sim\,246$ GeV. The VEVs of the singlet fields break the above symmetry,  resulting in a mixing of scalar fields into the physical states according to
\begin{equation}
(h_1, h_2, h_3)^T = \mathcal{R} \, (\phi_h, \phi_S, \phi_X)^T,
\end{equation}
where $\mathcal{R}$ is a  standard unitary rotation matrix parametrized according to \cite{Robens:2019kga},
\begin{equation}
    \mathcal{R} = \begin{pmatrix}
        c_1 c_2             & -s_1 c_2             & -s_2     \\
        s_1 c_3-c_1 s_2 s_3 & c_1 c_3+ s_1 s_2 s_3 & -c_2 s_3 \\
        c_1 s_2 c_3+s_1 s_3 & c_1 s_3-s_1 s_2 c_3  & c_2 c_3
    \end{pmatrix}
\end{equation}
We introduce three mixing angles, $\theta_{hS}$, $\theta_{hX}$, and $\theta_{SX}$, and we use the shorthand notation
$s_1\equiv\sin\theta_{hX}$,
$s_2\equiv\sin\theta_{hS}$,
$s_3\equiv\sin\theta_{SX}$,
$c_1\equiv\cos\theta_{hX}$,
$c_2\equiv\cos\theta_{hS}$, and
$c_3\equiv\cos\theta_{SX}$.
One of the three scalar mass eigenstates $h_i$ ($i = 1,2,3$) needs to be identified with the observed SM-like Higgs boson with mass $m_h \simeq 125~\text{GeV}$. The model is then described by the remaining seven independent real parameters, which we choose to be
\begin{equation}
    M_i, M_j, \theta_{hS}, \theta_{hX}, \theta_{SX}, v_S, v_X,
\end{equation}
where $M_i$ denotes the mass of the scalar $h_i$.  Note that we also apply a mass hierarchy such that
\begin{\eqn*}
M_1\,\leq\,M_2\,\leq\,M_3.
\end{\eqn*}
The couplings of the scalar mass eigenstates $h_i$ to SM fermions and gauge bosons are rescaled relative to the corresponding SM Higgs couplings by the corresponding elements of the rotation matrix $\mathcal{R}$ with $\kappa_i \,\equiv\,\mathcal{R}_{i 1}$. \s

The parameter space of the TRSM discussed above is subject to several theoretical and experimental constraints. Theoretical constraints include perturbative unitarity and the requirement that the scalar
potential be bounded from below. Experimental constraints arise from Higgs signal strength measurements, direct searches for
additional scalar resonances, electroweak precision observables ($S$, $T$, and $U$~\cite{Altarelli:1990zd, Peskin:1990zt, Peskin:1991sw}), as well as limits on non-standard and invisible Higgs decays. These constraints are implemented using the \texttt{ScannerS} framework~\cite{Coimbra:2013qq,Muhlleitner:2020wwk} and the \texttt{HiggsTools}~\cite{Bahl:2022igd,Bahl:2026yal} packages\footnote{{We used the \texttt{ScannerS} and \texttt{HiggsTools} versions available in August 2026.}}. 
We refer the reader to \cite{Robens:2019kga,Robens:2022nnw,Robens:2025tew} for a more detailed discussion of the parameter scan.

\subsection{The Composite 2-Higgs Doublet Model (Composite 2HDM)}
\textit{Authors: S. De Curtis, L. Delle Rose, A. Dey, F. Egle, S. Moretti and M. M{\"u}hlleitner \s}

\noindent
\label{sec:composite2hdm-model}
%
%
%
The Composite 2HDM model is a concrete realization of a composite
Higgs scenario in which the global symmetry of the strong sector is spontaneously broken according to
$SO(6)$ $\to$ $SO(4)\times SO(2)$ at the compositeness scale $f$ \cite{DeCurtis:2018zvh,DeCurtis:2018iqd,DeCurtis:2019jwg,DeCurtis:2023ucs}. 

The eight Nambu-Goldstone-Bosons (NGBs) associated to the broken generators  can be arranged into two electroweak complex scalar doublets,
\begin{equation}
 \Phi_i=\frac{1}{\sqrt{2}}
 \begin{pmatrix}
  \phi_i^{\hat 2}+i\phi_i^{\hat 1}\\
  \phi_i^{\hat 4}-i\phi_i^{\hat 3}
 \end{pmatrix},\qquad i=1,2.
\end{equation}
The underlying global symmetry is also explicitly broken by gauge and Yukawa interactions.  A potential is generated at loop level and the CP-even neutral scalars $\phi_i^{\hat 4}$  acquire a VEV.
Writing $\langle\phi_i^{\hat 4}\rangle=v_i$, one defines $v^2=v_1^2+v_2^2$ and
$\tan\beta=v_2/v_1$. Owing to the non-linear pseudo Nambu- Goldstone-Boson (pNGB) dynamics, $v$ differs from the SM electroweak
VEV $v_{\text{SM}}$ and is related to it by
\begin{equation}
 v_{\rm SM}^2=f^2\sin^2\!\left(\frac{v}{f}\right),\qquad
 \xi\equiv\frac{v_{\rm SM}^2}{f^2},
\end{equation}
so that the SM limit is approached for $f\to\infty$ (or $\xi\to0$). It is clear that  the deviations from the SM predictions due to compositeness are parametrized by $\xi$. 

The Higgs potential is generated radiatively after explicit breaking of $SO(6)$ by the gauge and
fermion sectors. In the partial-compositeness construction used in Refs.~\cite{DeCurtis:2018zvh,DeCurtis:2018iqd,DeCurtis:2019jwg,DeCurtis:2023ucs}, the elementary
third-generation quarks mix linearly with composite fermionic resonances. The minimal setup that
renders the one-loop Coleman--Weinberg potential ultraviolet finite contains two $SO(6)$ sextuplets
$\Psi^I$ ($I=1,2$). The relevant fermionic Lagrangian can be written as
\begin{align}
 {\cal L}_{\rm ferm}={}&\bar\Psi^I i\!\not\!D\,\Psi^I
 -\bar\Psi_L^I M_\Psi^{IJ}\Psi_R^J
 -\bar\Psi_L^I\left(Y_1^{IJ}\Sigma+Y_2^{IJ}\Sigma^2\right)\Psi_R^J \nonumber\\
 &+\left(\Delta_L^I\bar q_L^{\bf 6}\Psi_R^I
 +\Delta_R^I\bar t_R^{\bf 6}\Psi_L^I+\text{h.c.}\right),
\end{align}
where $\Sigma$ is constructed in terms of the eight broken generators of $SO(6)$ and contains the pNGB fields (see \cite{DeCurtis:2018zvh} for the explicit realization of the model).  In the CP-conserving implementation used for
the di-Higgs study, all parameters are real (see  \cite{DeCurtis:2021uqx}  for an extension of the Composite 2HDM  including CP violation eﬀects). {The UV-finiteness conditions render the mass matrix $M_\Psi$ a derived quantity, namely a function of the compositeness scale $f$, the strong coupling $g_\rho$, the $\Delta^I_{L,R}$ mixings (between the elementary and composite fermions) plus the Yukawa matrices $Y^{IJ}_{1,2}$, which are then the fundamental scan parameters \cite{DeCurtis:2023pus}.}
Only the top sector is taken to be composite in the analysis, yielding eight heavy charge-$2/3$ top
partners in addition to the SM top quark. \s

The low-energy scalar potential has the same operator
structure as a CP-conserving flavor-aligned elementary 2HDM, but its coefficients are not free:
they are correlated functions of the strong-sector parameters through the contributions of the heavy resonances in the Coleman--Weinberg
potential. Tree-level flavor-changing neutral currents are avoided by imposing flavor alignment.
The physical scalar spectrum therefore consists of two CP-even states $h,H$, one CP-odd state $A$
and a charged pair $H^\pm$, with $h$ identified with the observed 125~GeV Higgs boson. In contrast
to an elementary 2HDM, the scalar masses, mixing angle and Higgs self-couplings are predictions of
the underlying strong dynamics once the fundamental parameters are fixed \cite{DeCurtis:2018zvh,DeCurtis:2018iqd,DeCurtis:2019jwg,DeCurtis:2023ucs,DeCurtis:2023pus}. This correlation,
together with modified Higgs--top couplings, loops of the heavy top partners and genuine quartic
$hh\bar T_iT_j$ interactions ($i, j = 1 \ldots 9$, with $T_9$ identified with the SM top quark), give rise to characteristic effects in Higgs-pair production \cite{DeCurtis:2023pus}, {as discussed in Sec.~\ref{sec:composite2hdm-benchmarks}}. 


\subsection{The Next-to-Minimal Supersymmetric Standard Model (NMSSM)}
\label{sec:model_nMSSM}
\textit{Authors:  S. Moretti, S. Semlali, C. Shepherd-Themistocleous\s}

The Next-to-Minimal Supersymmetric Standard Model (NMSSM)~\cite{Ellwanger:2009dp,Maniatis:2009re} extends the Minimal Supersymmetric Standard Model (MSSM) by introducing an additional gauge-singlet
chiral superfield, $\hat S$. One of the main motivations for this
extension is to address the $\mu$-problem of the MSSM~\textcolor{blue}{\cite{Kim:1983dt, Ellwanger:2009dp}}, where the
supersymmetric Higgs mass parameter $\mu$ is required to lie close to
the electroweak scale despite being unrelated to supersymmetry (SUSY) breaking.
In this work, we consider the scale-invariant, $\mathbb{Z}_3$-symmetric
realization of the NMSSM, in which the $\mathbb{Z}_3$ symmetry forbids an
explicit $\mu$ term. The superpotential is then given by
\begin{equation}
W_{\rm NMSSM}
=
\left. W_{\rm MSSM}\right|_{\mu=0}
+
\lambda\,\hat{S}\,\hat{H}_u\cdot\hat{H}_d
+
\frac{\kappa}{3}\hat{S}^{3},
\label{eq:nmssm_superpotential}
\end{equation}
where the MSSM contribution in the absence of the $\mu$ term is
\begin{equation}
\left. W_{\rm MSSM}\right|_{\mu=0}
=
y_d\,\hat{H}_d\cdot\hat{Q}\,\hat{D}^{c}
+
y_u\,\hat{Q}\cdot\hat{H}_u\,\hat{U}^{c}
+
y_e\,\hat{H}_d\cdot\hat{L}\,\hat{E}^{c}.
\label{eq:mssm_superpotential_mu0}
\end{equation}
Here, $\hat{H}_u$ and $\hat{H}_d$ denote the two Higgs-doublet
superfields, while $\hat{S}$ is a singlet under the SM 
gauge group. The superfields $\hat{Q}$ and $\hat{L}$ contain the
left-handed quark and lepton $SU(2)_L$ doublets, respectively, whereas
$\hat{U}^{c}$, $\hat{D}^{c}$ and $\hat{E}^{c}$ denote the corresponding
right-handed singlet superfields. The parameters $y_u$, $y_d$ and
$y_e$ are the Yukawa couplings, while $\lambda$ and $\kappa$ are
dimensionless couplings associated with the extended Higgs sector.
The dot denotes the antisymmetric $SU(2)_L$ contraction of the
doublet fields. \s

In addition to the supersymmetric interactions, the Higgs sector contains the corresponding soft supersymmetry-breaking terms. The terms involving the singlet field can be written as
\begin{equation}
-\mathcal{L}_{\rm soft}
\supset
m_S^2 |S|^2
+
\left(
\lambda A_\lambda S H_u\cdot H_d
+
\frac{\kappa}{3}A_\kappa S^3
+\mathrm{h.c.}
\right),
\label{eq:nmssm_soft}
\end{equation}
together with the usual MSSM soft SUSY-breaking terms. Here, $m_S^2$ denotes the soft mass-squared parameter of the singlet scalar, while $A_\lambda$ and $A_\kappa$ are the soft trilinear parameters associated with the couplings $\lambda$ and $\kappa$, respectively. The tree-level Higgs scalar potential is then obtained from the $F$- and $D$-term contributions together with the soft SUSY-breaking terms,
\begin{equation}
V_{\rm Higgs}=V_F+V_D+V_{\rm soft}.
\label{eq:nmssm_scalar_potential}
\end{equation}
Following electroweak symmetry breaking, the neutral components of the two Higgs doublets and the singlet acquire vacuum expectation values $v_u$, $v_d$ and $s=\langle S\rangle$, respectively. As usual, the ratio of the doublet vacuum expectation values is defined as
\begin{equation}
\tan\beta=\frac{v_u}{v_d}.
\end{equation}
The singlet vacuum expectation value dynamically generates an effective Higgsino mass parameter,
\begin{equation}
\mu_{\rm eff}=\lambda s,
\label{eq:mueff}
\end{equation}
thereby providing a solution to the $\mu$-problem {\cite{Kim:1983dt}} when $s$ is of the order of the supersymmetry-breaking scale. \s

The presence of the additional complex singlet field enlarges the physical Higgs spectrum compared with that of the MSSM. Assuming CP conservation, the NMSSM Higgs sector contains three neutral CP-even states, $h_{1,2,3}$, two neutral CP-odd states, $a_{1,2}$, and a pair of charged Higgs bosons, $H^\pm$. The neutral mass eigenstates are, in general, mixtures of the doublet and singlet interaction eigenstates. Consequently, one of the additional neutral Higgs bosons can be predominantly singlet-like, resulting in suppressed couplings to SM particles and allowing relatively light states to remain compatible with existing experimental constraints.

\subsection{The New Minimal Supersymmetric Standard Model (nMSSM)}
\label{sec:model_nMSSM_2}
\textit{Authors:  S. Moretti, S. Semlali, C. Shepherd-Themistocleous\s}

The new Minimal Supersymmetric Standard Model (nMSSM)~\cite{Dedes:2000jp,Moretti:2019ulc}
has the same field content as the $\mathbb{Z}_3$-invariant NMSSM, with
the MSSM Higgs sector extended by a gauge-singlet chiral superfield
$\hat S$. The two models differ in the structure of the singlet sector.
In the nMSSM, a global discrete $R$-symmetry forbids the cubic singlet
interaction $\kappa\hat S^3/3$ present in the $\mathbb{Z}_3$-invariant
NMSSM, while singlet tadpole terms are allowed. {The relevant terms in the nMSSM soft SUSY-breaking scalar potential are given by}
\begin{equation}
V_{\rm soft}^{\rm nMSSM}
\supset
m_S^2 |S|^2
+
\left(
\lambda A_\lambda H_u\!\cdot\!H_d S
+ \xi_S S
+ {\rm h.c.}
\right),
\end{equation}
where $\xi_F$ and $\xi_S$ denote the singlet tadpole parameters in the
superpotential and the soft SUSY-breaking potential, respectively.
In contrast to the $\mathbb{Z}_3$-invariant NMSSM, both the
$\kappa\hat S^3/3$ interaction and the corresponding soft term
$\kappa A_\kappa S^3/3$ are absent in the nMSSM. \s

The parameter space is explored using \texttt{NMSSMTools}~\cite{Ellwanger:2004xm,Ellwanger:2005dv}, scanning over the following set of input parameters:
\begin{equation}
m_0,\quad M_{1/2},\quad A_0,\quad \mu,\quad \tan\beta,\quad
\lambda,\quad \xi_F,\quad \xi_S,\quad A_\lambda .
\label{eq:scan_parameters}
\end{equation}
All parameters are defined at the grand unified theory (GUT) scale, with the exception of $\tan\beta$, which is defined at $M_Z$, while $\lambda$ and $\mu$ are specified at the SUSY scale, with \texttt{NMSSMTools} performing the running across scales.
At the GUT scale, we impose universal boundary conditions on the soft SUSY-breaking parameters:
\begin{equation}
\left\{
\begin{aligned}
m_Q &= m_U = m_D = m_L = m_E \equiv m_0,\\
A_u &= A_d = A_e \equiv A_0,\\
M_1 &= M_2 = M_3 \equiv M_{1/2}.
\end{aligned}
\right.
\label{eq:gut_boundary_conditions}
\end{equation}

\section{Resonant Di-Higgs Production in the R2HDM, C2HDM, and the N2HDM}
\label{sec:resonant_diHiggs_production}
\textit{Authors: R.~Boto, K~Elyaouti, M.~M\"uhlleitner, R.~Santos \s}

In this section, we will present benchmark points for the resonant production of SM-like Higgs pairs in the R2HDM, the C2HDM, and the N2HDM. The models are simple extensions of the SM Higgs sector based on discrete symmetries. They incorporate various typical BSM properties leading to distinctive signatures resulting from additional doublet or singlet admixtures or CP violation. Compared to supersymmetric models they allow for more freedom in the coupling choice and therefore a larger variety of BSM di-Higgs effects. Moreover, in non-minimal Higgs extensions, cascade Higgs-to-Higgs decays with multiple Higgs final states are possible. \s

\subsection{Sampling Strategy}
For the investigated models we employ the machine-learning (ML)-based scan strategy that was first described in Ref.~\cite{deSouza:2022uhk}. This method allows us to explore the viable parameter space of a given model both efficiently and rapidly, as demonstrated in Refs.~\cite{Romao:2024gjx,deSouza:2025uxb,deSouza:2025bpl,Boto:2025mmn,Boto:2025ovp,Boto:2026gzj}. The observables are calculated with a call to the public software {\tt ScannerS}
\cite{Coimbra:2013qq,Muhlleitner:2020wwk} for the check of the relevant theoretical and experimental constraints and are then introduced into the ML pipeline. They are checked with the constraint function 
$C$, defined as
\begin{equation}\label{eq:Cfunc}
	C(\mathcal{O}) = \max(0, -\mathcal{O} + \mathcal{O}_{LB}, \mathcal{O} - \mathcal{O}_{UB})\,,
\end{equation}
where $\mathcal{O}$ denotes the value of an observable or constrained quantity, $\mathcal{O}_{LB}$ is its lower bound, and $\mathcal{O}_{UB}$ is its upper bound. The constraint function $C(\mathcal{O})$ returns 0 if and only if zero lies within the specified interval. Otherwise, it returns a positive number that quantifies \textit{how far} the value of the observable is away from the specified bounds. Finding points that satisfy a given constraint is equivalent to minimizing the respective function $C(\mathcal{O})$. To account for multiple observables and parameter bounds simultaneously, all the constraints $C(\mathcal{O})$ are summed into a single loss function, $L$, as
\begin{equation} \label{eq:lossf}
	L(\hat{\theta}) = \sum_{i=1}^{N_c} C(\mathcal{O}_i(\hat{\theta})),
\end{equation}
where $\hat{\theta}$ is the input vector in the parameter space and $N_c$ is the number of constraints considered. The sampling algorithm chosen to optimize the loss function in Eq.~\eqref{eq:lossf} is the Covariant Matrix Adaptation Evolutionary Strategy optimizer (CMA-ES)~\cite{CMAES-original,Hansen2001,hansen2023cmaevolutionstrategytutorial,nomura2024cmaessimplepractical}, later augmented with a novelty reward mechanism based on a density estimation, using a Histogram Based Outlier Score (HBOS) \cite{HBOS}, cf.~Ref.~\cite{Romao:2024gjx}.
This procedure enhances the exploration of the chosen parameters and/or observables of interest by adding a penalty to the loss function $L$.
This adjustment encourages CMA-ES to explore novel regions by penalizing the loss function when constraints are satisfied and solutions are already near the found allowed areas, in parameter and/or observable space. 

\subsection{Scan Ranges and Constraints}
The theoretical bounds that are checked are the constraints from boundedness-from-below and the requirement that the global minimum is given by the electroweak VEV $v=246$~GeV, as described in Refs.~\cite{Branco:2011iw,Barroso:2013awa,Ivanov:2015nea}. Perturbative unitarity is considered following Ref.~\cite{Kanemura:2015ska}. 
As for the experimental constraints, 
accordance with the oblique parameters $S,T,U$ from the global electroweak fit~\cite{Baak:2014ora} is checked  by calculating the numerical predictions using the formulas in Ref.~\cite{Grimus:2008nb}. The flavor constraints are tested by 
comparison with the global fit
of Ref.~\cite{Haller:2018nnx} in the
$m_{H^{\pm}}-\tan\beta$ plane of 2HDMs, which considers meson oscillations and decays~\cite{Haber:1999zh, Deschamps:2009rh,Mahmoudi:2009zx,Hermann:2012fc,Misiak:2015xwa, Misiak:2017bgg,Misiak:2020vlo,Misiak:2026sqy,HFLAV:2016hnz,CMS:2014xfa,LHCb:2017rmj}. 
For the type II versions of the models, we impose a lower bound of $m_{H^\pm} \ge 670$~GeV~\cite{Deschamps:2009rh,Mahmoudi:2009zx,Hermann:2012fc,Misiak:2015xwa,Misiak:2017bgg,Misiak:2020vlo,Misiak:2026sqy} for all values of $\tan\beta$. In the type I models, this bound is much weaker and correlated with $\tan\beta$. In the C2HDM, we additionally consider the bound from the measurement of the electron electric dipole moment (eEDM). We follow the calculation in Ref.~\cite{Altmannshofer:2020shb}, with the inclusion of the kite diagrams, and consider the experimental results for the eEDM reported by the JILA collaboration, which amount to $4.1 \times 10^{-30}\, \textrm{e.cm}$ at the 90\% confidence-level limit \cite{Roussy:2022cmp}, cf.~\cite{Boto:2026gzj} for further details. We require one of the Higgs bosons to have a mass of 125.09~GeV, and use the \texttt{ScannerS} link to  \texttt{HiggsTools-1.2.0}~\cite{Bahl:2022igd} to check for the compatibility with the Higgs constraints. For the SM-like Higgs we require 3$\sigma$ agreement with the $\Delta \chi^2$ test from the \texttt{HiggsSignals-1.1} module. We require 95\% C.L.~exclusion limits on non-observed scalar states using  \texttt{HiggsBounds-1.7}. Note, that we excluded scenarios with additional non-SM-like Higgs masses in a window of $\pm 5$~GeV around 125.09~GeV to avoid interference effects. \s

Accordance with non-resonant di-Higgs searches was checked by comparing the computed cross section for SM-like Higgs pair production with the experimental results. 
Here, ATLAS puts, at the 95\% C.L., an upper limit of 2.9 times the inclusive Higgs boson pair production cross section $\sigma_{\text{ggF +VBF}}^{\text{SM}}  = 32.8^{+2.1}_{-7.1}$~fb~\cite{ATLAS:2024ish}. 
%
For CMS, the observed limit at 95\%~C.L.~is 3.4 times $\sigma_{\text{ggF +
    VBF}}^{\text{SM}} = 32.76^{+1.95}_{-6.83}$~fb~\cite{CMS:2022dwd}.\footnote{We compare directly with these values and do not subtract the vector boson fusion (VBF) cross section, which is about a factor 10 smaller than gluon fusion (ggF). Since our computed gluon fusion cross sections checked for compatibility with the non-resonant limits are far below the experimental bounds, our results are not affected by this. We use the stricter ATLAS limit, see below. The recent combined limit given in Ref.~\cite{CMS:2026nuu} is even stricter, but again, our results are not affected by this choice.} 
%
For the resonant search limits, we follow the implementation inside \texttt{HiggsTools-1.2.0}~\cite{Bahl:2022igd}, for each individual analysis and the combined searches. 
Independently of the applied experimental constraints, we rejected all parameter
points with $\Gamma_{\text{tot}}(H_i)/m_{H_i} > 50\%$. Below we comment in detail on how the non-resonant and resonant search limits are applied. \s

The boundaries for the scans performed in the parameter spaces of the investigated models are given in Tab.~\ref{tab:r2hdmranges} for the R2HDM, in Tab.~\ref{tab:c2hdmranges} for the C2HDM, and in Tab.~\ref{tab:n2hdmranges} for the N2HDM. Note, that we concentrate on the type I and II versions of the models. In these models, different scenarios for the mass ordering w.r.t.~the SM-like Higgs are possible. It can be the lightest or heaviest of the neutral Higgs bosons. In scenarios with three neutral Higgs bosons, here the C2HDM and the N2HDM, it can also be in between. Since we focus here on resonant production of two SM-like Higgs bosons, we do not choose scenarios in which the SM-like Higgs is the heaviest neutral Higgs boson. 
 
\renewcommand{\arraystretch}{1.2}
\begin{table}[ht]
\begin{center}
\begin{tabular}{|c|c|c|c|c|c|c|}
\hline
$m_{H_1}$ [GeV] & $m_{H_2}$ [GeV] & $m_A$ [GeV] & $m_{H^\pm}$ [GeV] & $\tan\beta$ &
$\alpha$ & $m_{12}^2$ [GeV$^2$] \\ \hline \hline
\multicolumn{7}{|c|}{R2HDM I/II (light)} \\ \hline
125.09 & 130...3000 & 30...3000 & 85/670...3000 & 0.8...30 & -$\tfrac{\pi}{2}$...$\tfrac{\pi}{2}$ &
 $10^{-3}$...$5\cdot 10^5$ \\  \hline
\end{tabular}
\end{center}
\vspace*{-0.4cm}
\caption{Scan ranges of the R2HDM type I and II input parameters, cf.~Eq.~(\ref{eq:2hdminput}), where ~"light" refers
to the set-up where the lighter of the two CP-even neutral Higgs
bosons is the SM-like Higgs $H_{\text{SM}}$, {\it i.e.}~$H_1 \equiv
H_{\text{SM}}$. The VEV has been set to $v=246.22$~GeV.  \label{tab:r2hdmranges} }
\end{table}

\renewcommand{\arraystretch}{1.2}
\begin{table}[ht]
\begin{center}
\begin{tabular}{|c|c|c|c|c|c|}
\hline
$m_{H_1}$ [GeV] & $m_{H_2}$ [GeV] &  $m_{H^\pm}$ [GeV] & $\tan\beta$ &
$\alpha_{1,2,3}$ & $\textrm{Re}(m_{12}^2)$ [GeV$^2$] \\ \hline \hline
\multicolumn{6}{|c|}{C2HDM I/II (light)} \\ \hline
125.09 & 130...3000 & 85/670...3000 &  0.8...30 & -$\tfrac{\pi}{2}...\frac{\pi}{2}$ & 
 $\pm 10^{-1}$...$ \pm  10^7$ \\ \hline \hline
\multicolumn{6}{|c|}{C2HDM I/II (medium)} \\ \hline
 15...120 & 125.09 & 85/670...3000 &  0.8...30 & -$\tfrac{\pi}{2}...\frac{\pi}{2}$ &
 $\pm 10^{-1}$...$ \pm  10^7$ \\ \hline 
\end{tabular}
\end{center}
\vspace*{-0.4cm}
\caption{Scan ranges of the C2HDM type I and II input parameters, cf.~Eq.~(\ref{eq:c2hdminput}),  where "light" ("medium") refers
to the set-up where the lightest (next-to-lightest) of the three CP-mixed neutral Higgs
bosons is the SM-like Higgs $H_{\text{SM}}$, {\it i.e.}~$H_1 (H_2) \equiv
H_{\text{SM}}$. The VEV has been set to $v=246.22$~GeV. \label{tab:c2hdmranges} }
\end{table}
\renewcommand{\arraystretch}{1}
\renewcommand{\arraystretch}{1.2}
\begin{table}[ht]
\begin{center}
\begin{tabular}{|c|c|c|c|c|c|}
\hline
$m_{H_1}$& $m_{H_2}$ & $m_{H_3}$ & $m_A$ & $m_{H^\pm}$ & $m_{12}^2$ \\
$\mbox{[GeV]}$ & [GeV] & [GeV] & [GeV] & [GeV] & [GeV$^2$] \\\hline
$\tan\beta$ & $\alpha_1$ & $\alpha_2$ & $\alpha_3$ & $v$ [GeV]   & $v_S$ [GeV] \\ \hline \hline
\multicolumn{6}{|c|}{N2HDM I/II (light)} \\ \hline
125.09 & 130...3000 & 130...3000 & 30...3000 & 85/670...3000 & 10$^{-3}$...10$^7$
  \\ \hline
0.8...30 & -$\tfrac{\pi}{2}...\frac{\pi}{2}$ & -$\tfrac{\pi}{2}...\frac{\pi}{2}$ & -$\tfrac{\pi}{2}...\frac{\pi}{2}$  & 246.22 & 0...10000  \\ \hline \hline
\multicolumn{6}{|c|}{N2HDM I/II (medium)} \\ \hline
30...120 & 125.09 & 130...3000 & 30...3000 & 85/670...3000 & 10$^{-3}$...$5
\, \cdot \,\, 10^5$
  \\ \hline
0.8...30 & -$\tfrac{\pi}{2}...\frac{\pi}{2}$ & -$\tfrac{\pi}{2}...\frac{\pi}{2}$ & -$\tfrac{\pi}{2}...\frac{\pi}{2}$ & 246.22 & 0...10000  \\ \hline
\end{tabular}
\end{center}
\vspace*{-0.4cm}
\caption{Scan ranges of the N2HDM type I and II input parameters, cf.~Eq.~(\ref{eq:n2hdminput}), where light (medium) refers
to the set-up where the lightest (next-to-lightest) of the three CP-even neutral Higgs
bosons is the SM-like Higgs $H_{\text{SM}}$, {\it i.e.}~$H_1(H_2) \equiv
H_{\text{SM}}$.  \label{tab:n2hdmranges} }
\end{table}
\renewcommand{\arraystretch}{1}

\vfill
\newpage

\subsection{Di-Higgs Searches}
The limits published by the LHC experiments ATLAS and CMS on the production of a pair of SM-like Higgs bosons focus on the two extremes of non-resonant and resonant di-Higgs production. The total production process for a pair of SM-like Higgs bosons in BSM scenarios with additional non-SM-like Higgs bosons, however, is obtained from the squared sum of all diagrams contributing to Higgs pair production. This includes in particular also interferences between the SM-like contribution, called non-resonant production, and non-SM-like contributions that include the possibility of resonant production. These interference effects are not yet taken consistently into account across all available experimental results. If we want to apply the experimental limits on di-Higgs production to check for compatibility of our parameter samples, we have to decide if the non-resonant or resonant search limits are applied. The choice of the separation between the two extrema is arbitrary. The arbitrariness of the resulting exclusion or non-exclusion of scenarios is reduced the closer an investigated parameter point lies  to the resonant or non-resonant situation. For further details on this discussion, we also refer to Refs.~\cite{Abouabid:2021yvw,Heinemeyer:2024hxa,Feuerstake:2024uxs,Moretti:2023dlx,Moretti:2025dfz,DeCurtis:2023pus}. \s  

For the application of the di-Higgs limits, we proceed as follows. First, we apply the optimization algorithm in \texttt{ScannerS} with the request of maximizing the cross section for the resonant production of a pair of SM-like Higgs bosons $H_{\text{SM}}$ from intermediate heavy Higgs resonances $H_i$, $\sigma_{\text{res}} \equiv \sum_i\sigma(gg\to H_i)_{\text{NNLO}}\times \mbox{BR}(H_i\to H_{\text{SM}}H_{\text{SM}})$, into a specific final state, and verify agreement with \texttt{HiggsTools}.\footnote{We did not include  electroweak corrections to the branching ratios into Higgs pairs. While they can be significant \cite{Kanemura:2002vm,Kanemura:2004mg,Braathen:2019pxr,Braathen:2019zoh,Bahl:2022jnx,Bahl:2023eau}, their computation would have considerably increased our scan time. Our objective was to maximize the cross section for resonant Higgs pair production. The inclusion of the electroweak corrections would have led to the same maximum cross-section values and only changed the relation to the underlying input parameters. As our found benchmark scenarios did not single out a specific phenomenology of the input parameters, the conclusions drawn from our results would not change.} This includes checking this quantity against the resonant searches. The resonant cross section is calculated at next-to-next-to leading-order (NNLO) QCD using \texttt{SuSHi} ~\cite{Harlander:2012pb,Liebler:2015bka,Harlander:2016hcx} and multiplied with the branching ratios $\mbox{BR}(H_i\to H_{\text{SM}}H_{\text{SM}})$ obtained from \texttt{HDECAY} and modified versions thereof for the investigated BSM models~\cite{Djouadi:1997yw,Djouadi:2018xqq,Djouadi:2006bz,Muhlleitner:2016mzt,Fontes:2017zfn,Krause:2018wmo,Krause:2019oar}. We then take all the valid points and feed them into \texttt{HPAIR}. The program  \texttt{HPAIR} calculates the total cross section for $H_{\text{SM}}$ pair production, including resonant and non-resonant diagrams and their interference effects. We then compare the cross section from resonant production, $\sigma_{\text{res}}$, with the total cross section obtained from \texttt{HPAIR}. If the resonant production amounts only to maximally 10\% of the total \texttt{HPAIR} di-Higgs cross section, the non-resonant search limits are applied, more specifically the 
{most stringent non-resonant search limits are applied \cite{CMS:2026nuu}.}
We note that the di-Higgs and single-Higgs cross sections are not exactly the same for several reasons. The \texttt{SuSHi} results for the single-Higgs production are computed at NNLO QCD and $\sqrt{s} = 13$~TeV whereas \texttt{HPAIR} for the complete di-Higgs production process is run at $\sqrt{s} = 14$~TeV for leading-order (LO) QCD and multiplies the result afterward by a factor of two, to approximate the next-to-leading order (NLO) QCD corrections in the heavy top-quark limit. 
Furthermore, different PDFs were used in the computation. 
So there is some mismatch in comparing the results, which, however, in view of the larger uncertainty resulting from the arbitrariness in the separation of resonant and non-resonant production is negligible. \s 

\begin{center}
\begin{figure}[htb!]
\begin{center}
\includegraphics[width=0.45\textwidth]{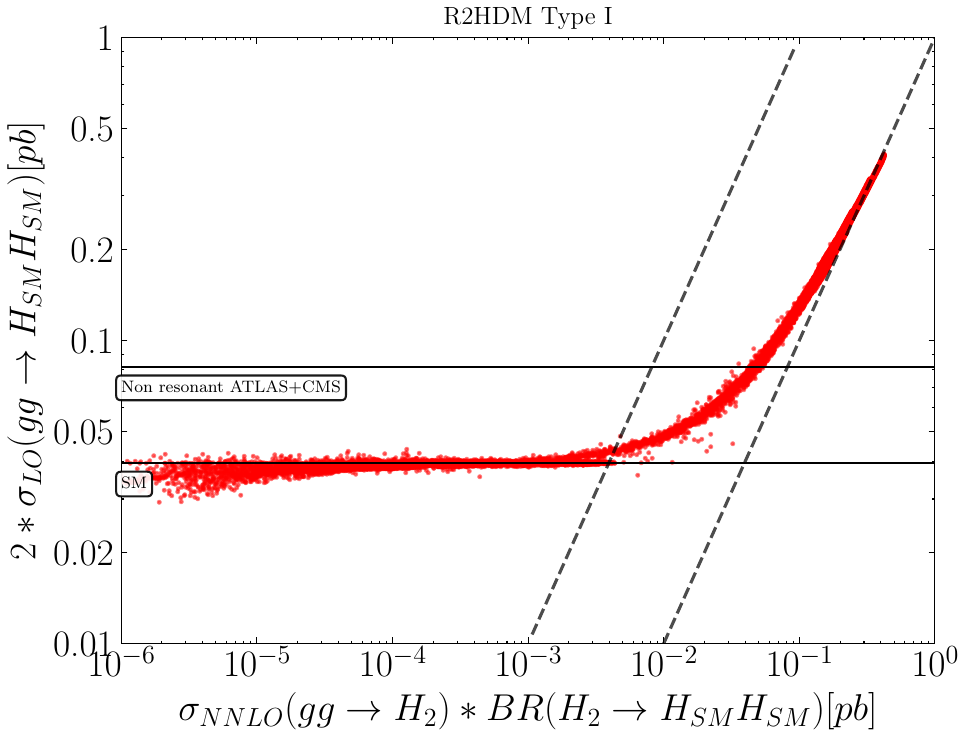}
\includegraphics[width=0.45\textwidth]{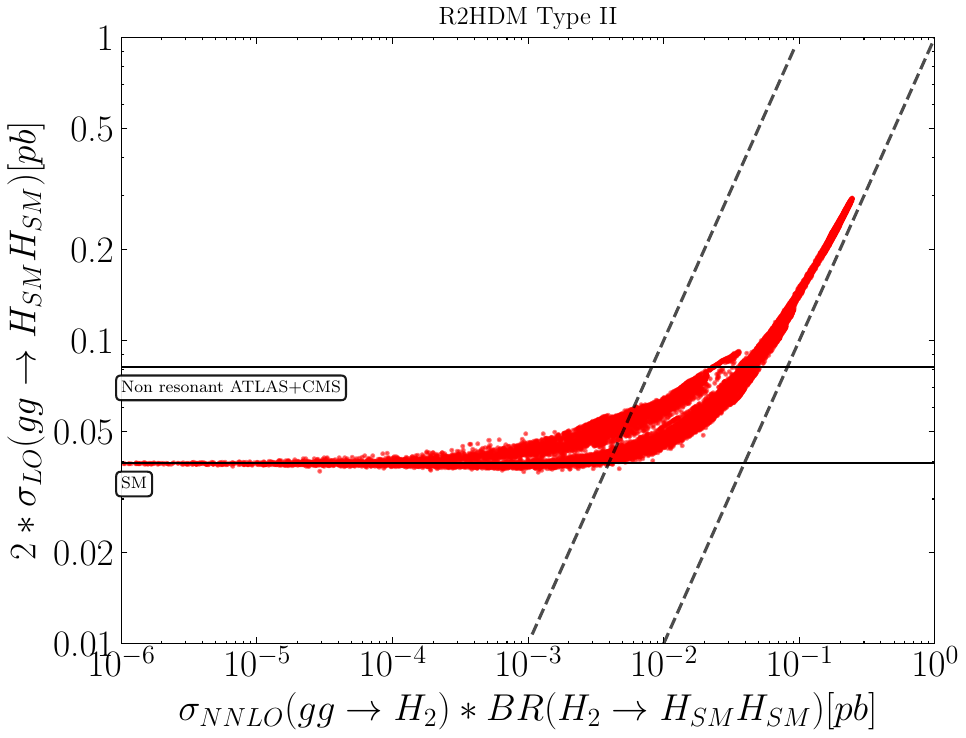} \\
\end{center}
\caption{R2HDM type I (left) and type II (right) with $H_{\text{SM}}\equiv H_1$: Scatter points from \texttt{ScannerS} after applying the resonant limits and before applying the non-resonant limits in the plane of the total SM-like di-Higgs cross section obtained at LO from \texttt{HPAIR} multiplied by a factor 2 to approximate the NLO QCD result, against the resonant cross section (cf.~text) at NNLO QCD. For points right of the left dashed line, the resonant contribution makes up for more than 10\% of the total di-Higgs cross section. The upper horizontal line marks the non-resonant ATLAS limit, the lower horizontal line is the SM result.}
\label{fig:DiHiggs_R2HDM}
\end{figure}
\end{center}

\begin{center}
\begin{figure}[htb!]
\begin{center}
\includegraphics[width=0.45\textwidth]{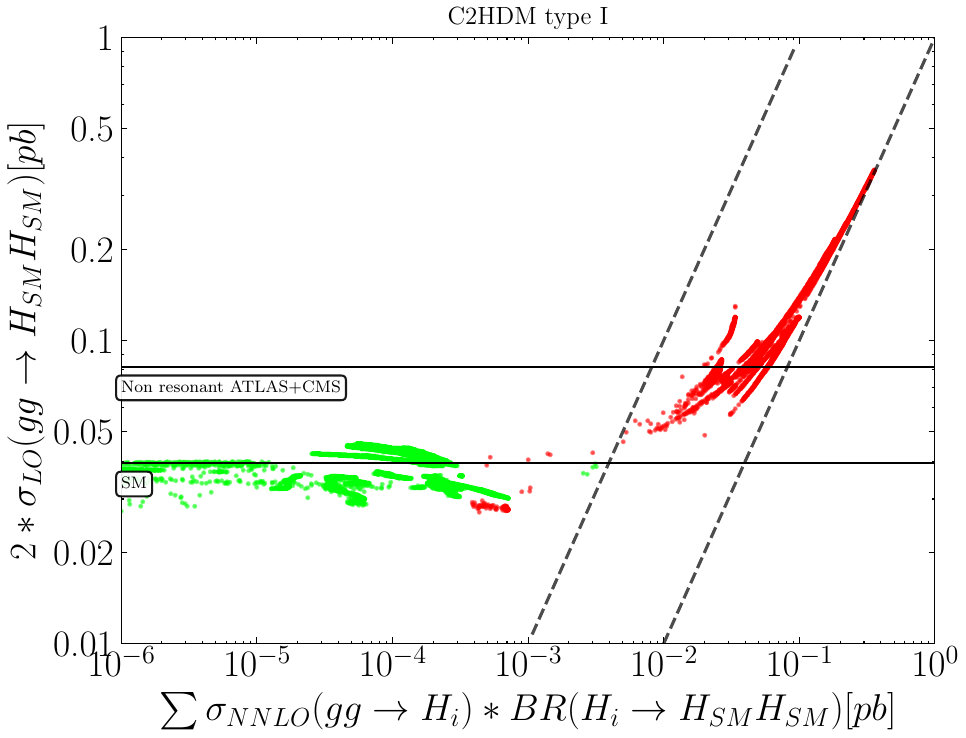} 
\includegraphics[width=0.45\textwidth]{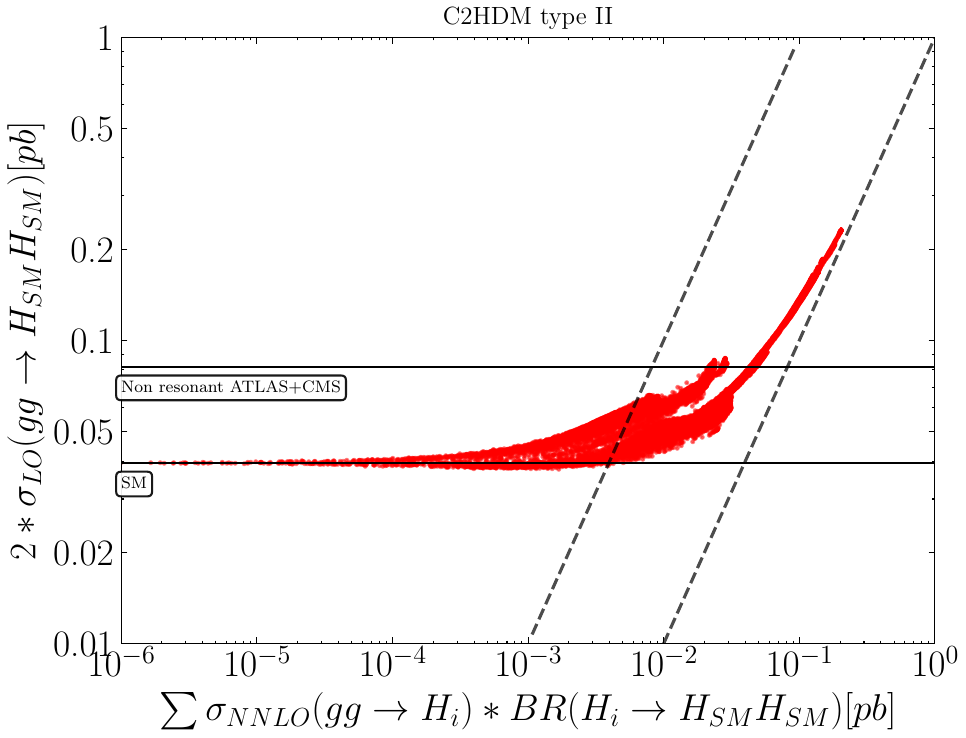} \\
\end{center}
\caption{Same as Fig.~\ref{fig:DiHiggs_R2HDM} but for the C2HDM type I (left) and type II (right). The additional green points are for the scenarios with $H_{\text{SM}} \equiv H_2$. \label{fig:DiHiggs_C2HDM}}
\end{figure}
\end{center}

\begin{center}
\begin{figure}[htb!]
\begin{center}
\includegraphics[width=0.45\textwidth]{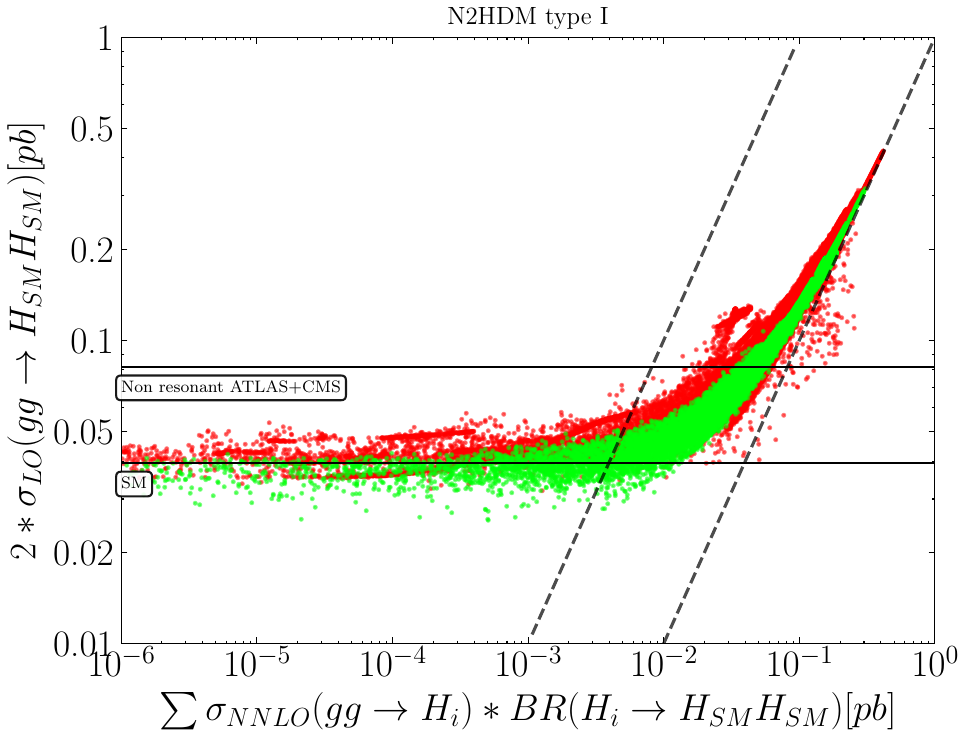}
\includegraphics[width=0.45\textwidth]{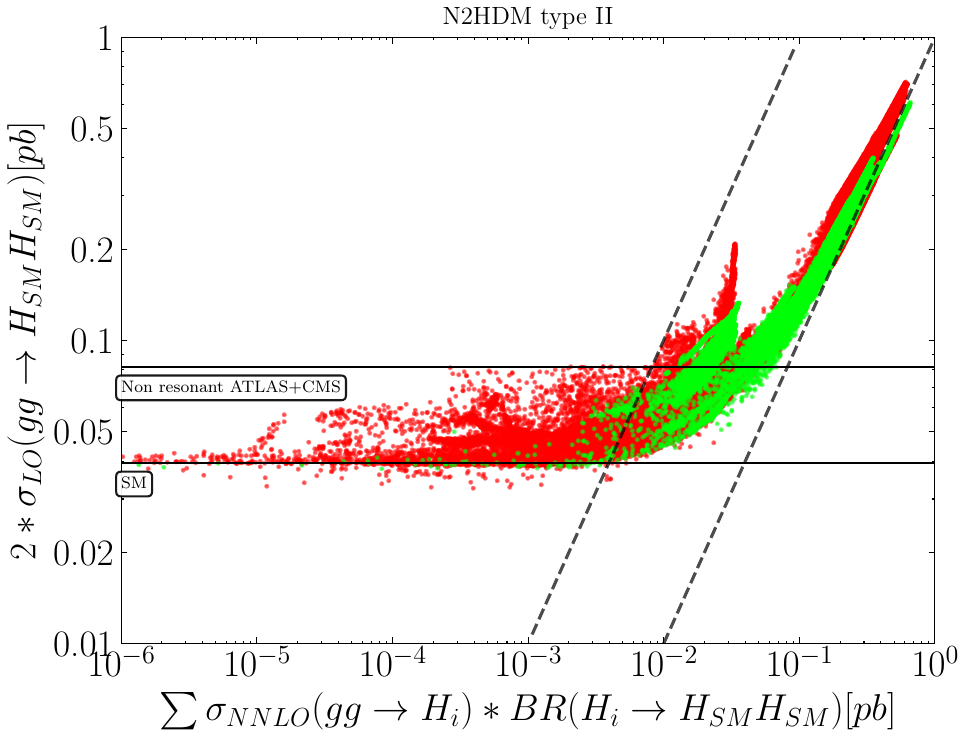} \\
\end{center}
\caption{Same as Fig.~\ref{fig:DiHiggs_R2HDM} but for the N2HDM type I (left) and type II (right). The additional green points are for the scenarios with $H_{\text{SM}} \equiv H_2$.}
\label{fig:DiHiggs_N2HDM}
\end{figure}
\end{center}

In Figs.~\ref{fig:DiHiggs_R2HDM}, \ref{fig:DiHiggs_C2HDM} and \ref{fig:DiHiggs_N2HDM}, we show for the R2HDM, the C2HDM and the N2HDM, respectively, the obtained scatter points, which are 
checked against all constraints but those from the experimental searches for non-resonant di-Higgs production. The red points are for the scenarios with $H_1$ being SM-like, the green points are for the scenarios with $H_2$ being SM-like which only applies to the C2HDM and N2HDM, however. Plotted are the total di-Higgs cross section obtained from \texttt{HPAIR} against the resonant result. 
The dashed lines mark the region, where the resonant cross section makes up for more than 10\% of the total result. All points left of the leftmost dashed line are hence classified as non-resonant and checked against the non-resonant ATLAS limits indicated by the upper horizontal line. The lower horizontal line is the SM result\footnote{\label{foot:kfactor} It is computed by \text{HPAIR} at LO QCD in the heavy top-limit and multiplied by a factor 2, {which approximates the NLO QCD corrections in the heavy top-limit quite well \cite{Dawson:1998py},} resulting in $\sigma_{\text{SM}}(gg\to HH)= 39.53$~fb. {Also in the extended Higgs sector models discussed here, this factor 2 approximates the NLO QCD corrections in the heavy-top limit to SM-like Higgs pair production quite well \cite{Abouabid:2021yvw}.}}, given for comparison. The points further to the left correspond to the more the non-resonant situation. For points that are lying on the right dashed line, the total di-Higgs cross section is uniquely given by the resonant contribution. In between the two dashed lines, however, interference effects play a role and the application of either the resonant or the non-resonant limits is questionable.  As can be inferred from the plots, all points classified as non-resonant lie below the ATLAS limit. In the transition region between non-resonant and resonant scenarios, i.e.~right from the left dashed line and away from the purely resonant situation, points would be excluded in the C2HDM and N2HDM if the non-resonant limits were applied.
Our benchmark points are chosen as the ones that maximize the resonant production. They are given by the highest points in the plots along the right oblique line, where the application of the resonant limits is justified.\footnote{Note, that the gap between the right branches of the scatter points and the right dashed lines, that can be seen in the plots, results from the different way the resonant and non-resonant cross sections are calculated.}

\subsection{Trilinear Higgs Self-Coupling}


In Tab.~\ref{tab:trillimits}, we summarize the allowed ranges of the top-Yukawa coupling and the LO trilinear Higgs self-couplings obtained from the sampling methodology employed for the models considered. As can be inferred from the table, across all models, the top-Yukawa coupling is constrained by the Higgs measurements to values close to its SM value. The allowed range extends to at most $-11$ to $+8$\% around the SM value. \s

As for the trilinear Higgs self-coupling, the upper limit exceeds the SM value by at most 21\%. The lower limit can deviate substantially from the SM value and even become negative in some cases. When comparing the allowed ranges with those found in \cite{Abouabid:2021yvw}, one sees that the ranges are different. The reasons are on the one hand updated Higgs data results. On the other hand, the sampling strategy applied here aimed at optimizing the value of the cross section for resonant production of a SM-like Higgs pair, so that deviations are expected. 

\begin{table}[htb!]
\begin{center}
\begin{tabular}{|c|c|c|c|}
\hline
 & $\lambda_{3H_{\text{SM}}}^{\text{R2HDM}}/\lambda_{3H}$& 
$\lambda_{3H_{\text{SM}}}^{\text{C2HDM}}/\lambda_{3H}$ 
& 
$\lambda_{3H_{\text{SM}}}^{\text{N2HDM}}/\lambda_{3H}$  \\
\hline
light I  & 0.44 ... 1.10 &   -1.24 ...  1.00 &  -0.99 ... 1.03   \\
medium I  & n.a. & 0.77 ... 1.21  & 0.20 ... 1.11    \\ \hline
light II & 0.77 ... 1.00 & -0.98  ... 1.00 & -1.27 ... 1.00
 \\
medium II & n.a. & - & 0.63 ... 1.00\\
 \hline
\noalign{\vskip 10pt}
\hline
  & $y_{t,H_{\text{SM}}}^{\text{R2HDM}}/y_{t,H}$& 
$y_{t,H_{\text{SM}}}^{\text{C2HDM}}/y_{t,H}$ 
& 
$y_{t,H_{\text{SM}}}^{\text{N2HDM}}/y_{t,H}$  \\
\hline
light I &  0.91 ... 1.03 & 0.92 ...  1.01 &  0.89 ... 1.03 \\
medium I &  n.a. & 0.91 ... 1.01 & 0.89 ... 1.08 \\ \hline
light II & 0.97 ... 1.04 & 0.96 ...  1.06 & 0.92 ... 1.04
 \\
medium II & n.a. & - & 0.93 ... 1.04 \\ \hline
\end{tabular}
%
\caption{Allowed ranges for the top-Yukawa and the trilinear Higgs self-coupling
  of the SM-like Higgs boson $H_{\text{SM}}$ for the datasets obtained aimed at maximizing the cross section for resonant $H_{\text{SM}} H_{\text{SM}}$ production, normalized to the
  corresponding SM value,
  for the R2HDM, C2HDM and N2HDM, respectively, for type I and
  type II. The labels light/medium correspond to $H_{1/2}$ being the SM-like
  Higgs boson, respectively. The medium case is not applicable (n.a.) in the R2HDM. In our type-II scans no points with resonant di-Higgs production were found when imposing the current experimental constraints for the C2HDM type II with $H_2 \equiv H_{\text{SM}}$. This is indicated by a dash in the table. 
\label{tab:trillimits} }
\end{center}
\vspace*{-0cm}
\end{table}



\subsection{\texorpdfstring{Benchmarks for Resonant $H_{\text{SM}} H_{\text{SM}}$ production}{Benchmarks for Resonant HSM HSM Production}\label{sec:BPs_HH_n2hdm}}

In the following, we present, for the three investigated models, as benchmark points those which have the largest cross section for the resonant production of a pair of SM-like Higgs bosons. They are selected among the points identified by the optimizer after imposing all relevant constraints, as described above. Their input parameters together with their most relevant branching ratios, the total widths, and the corresponding production cross sections for single- and di-Higgs production are presented in Tabs.~\ref{tab:r2hdm_BPs}, \ref{tab:c2hdm_BPs} and \ref{tab:n2hdm_BPs} for the R2HDM, C2HDM, and N2HDM, respectively. The cross sections are given for a c.m.~energy of $\sqrt{s}=14$~TeV. The single Higgs cross section has been obtained with SuSHi~\cite{Harlander:2012pb,Liebler:2015bka,Harlander:2016hcx} at NNLO QCD. The di-Higgs cross section has been computed with \texttt{HPAIR} versions adapted to the corresponding model. The cross section is computed at NLO QCD in the heavy top-quark limit. We additionally give the respective $K$-factor, i.e.~the ratio between the NLO and LO cross section. The branching ratios and total widths have been obtained from \texttt{HDECAY} versions modified to the investigated models, and include the most relevant higher-order QCD corrections. For the branching ratios of the heavier non-SM-like Higgs bosons, given in the tables, "dominant" refers to the next important channels besides the $H_{\text{SM}} H_\text{SM}$ final state. For the SM-like Higgs we give the branching ratios into the $b\bar{b}$, $W^+ W^-$, and $\tau\bar{\tau}$ final states. As can be inferred from the table, they are all close to their corresponding SM values, as expected. The benchmark points will be discussed in the following one by one. \s


\begin{table}[t]
    \centering
    \renewcommand{\arraystretch}{1}
    \resizebox{0.7\textwidth}{!}{%
    \begin{tabular}{ccc}
        \toprule
        Parameter & \texttt{BPt1h1R} & \texttt{BPt2h1R} \\
        \midrule		
        $m_{H_1}$ [GeV] & 125.09 & 125.09  \\
        $m_{H_2}$ [GeV] & 252 &  357  \\
        $m_{A}$ [GeV] & 385 &  769  \\
        $m_{H^\pm}$ [GeV] & 421 &  763  \\
        $m_{12}^2$ [$\text{GeV}^2$] &  8100 & 39803 \\
        $\tan\beta$ & 7.28  & 2.799 \\
        $\alpha$ & -0.264  & -0.312 \\
\midrule
 $\Gamma_{H_1}$ [GeV] & $3.9\times 10^{-3}$  & $3.6\times 10^{-3}$ \\
 $\Gamma_{H_2}$ [GeV] & 0.13  & 0.18 \\
  $\Gamma_{A}$ [GeV] & 1.73  &  70.96 \\
 $\Gamma_{H^\pm}$ [GeV] & 4.79   & 69.51
 \\\hline
        $\sigma(gg \to H_1)_{\text{NNLO}}$ [pb] & 46.77  & 50.54
\\ 
        $\sigma(gg \to H_2)_{\text{NNLO}}$ [pb] & 1.01 & 1.45 \\  \hline
        BR($H_2 \to H_{\text{SM}} H_{\text{SM}}$) & 0.48  & 0.19 \\
        BR($H_{\text{2}} \to$ dominant) & $W^+W^-$: 0.36
   & $tt$: 0.42    \\  \hline
        \multirow{3}{*}{BR($H_{\text{SM}} \to$ dominant)}
          & $b\bar{b}$: 0.59
  & $b\bar{b}$: 0.55
 \\
          & $W^+W^-$: 0.21
 & $W^+W^-$: 0.23
 \\
          & $\tau\tau$: 0.063
 & $\tau\bar\tau$: 0.059
   \\        \hline
$\sigma(gg \to H_{\text{SM}} H_{\text{SM}})_{\text{NLO}}$ [fb] & 423 & 294
 \\ 
$K$-factor & 2.07 & 2.00
   \\ 
        \bottomrule
    \end{tabular}%
    }
    \caption{\label{tab:r2hdm_BPs} Input parameters for the chosen benchmark points \texttt{BPt1h1R} and \texttt{BPt2h1R} in the R2HDM. Also shown are the total widths of the Higgs bosons, the cross sections for single and di-Higgs production and relevant branching ratios, as well as the $K$-factor for the NLO QCD corrections to SM-like Higgs pair production obtained from \texttt{HPAIR}. }
\end{table}

\begin{table}[h]
    \centering
    \renewcommand{\arraystretch}{1}
    \resizebox{0.7\textwidth}{!}{
    \begin{tabular}{cccc}
        \toprule
        Parameter & \texttt{BPt1h1C}   & \texttt{BPt2h1C} \\
        \midrule	
        $m_{H_1}$ [GeV] & 125.09 &  125.09 \\
        $m_{H_2}$ [GeV] & 252  &  362  \\
        $m_{H^\pm}$ [GeV] & 596 &  678 \\
    $\textrm{Re}(m_{12}^2)$  [$\text{GeV}^2$] &  4108 &  49074 \\
        $\tan\beta$ & 14.58 &  2.18 \\
        $\alpha_1$ & 1.3620  &   1.1660 \\
        $\alpha_2$ & 0.0066	 &  -0.0004  \\
        $\alpha_3$ & -0.0272  &  0.0005 \\
\midrule
        $m_{H_3}$ [GeV] & 596  & 681 \\
$\textrm{Im}(m_{12}^2)$ [$\text{GeV}^2$] & 562  &  -99 \\ 			
 $\Gamma_{H_1}$ [GeV] & $3.9\times 10^{-3}$  & $3.8 \times 10^{-3}$  \\
 $\Gamma_{H_2}$ [GeV] & 0.23  & 	0.27\\
  $\Gamma_{H_3}$ [GeV] & 34  &  40.06  \\
 $\Gamma_{H^\pm}$ [GeV] & 35  &  39.95 \\ \hline
        $\sigma(gg \to H_1)_{\text{NNLO}}$ [pb] & 47.37 & 50.56
  \\
        $\sigma(gg \to H_2)_{\text{NNLO}}$ [pb] & 0.62  & 2.48	
  \\ 
        $\sigma(gg \to H_3)_{\text{NNLO}}$ [pb] & 0.02  & 0.40
  \\ \hline
        BR($H_2 \to H_{\text{SM}} H_{\text{SM}}$) & 0.66    & 0.095
  \\
        BR($H_3 \to H_{\text{SM}} H_{\text{SM}}$) & $4.9\times 10^{-8}$     &  $ 1.5 \times 10^{-10}$  \\
        BR($H_{\text{2}} \to$ dominant) & $W^+W^-$: 0.24      & $t\bar{t}$: 0.74
  \\
        BR($H_{\text{3}} \to$ dominant) & $Z H_2$: 0.96   &  $Z H_2$: 0.83 
 \\  \hline
        \multirow{3}{*}{BR($H_{\text{SM}} \to$ dominant)}
          & $b\bar{b}$: 0.59   & $b\bar{b}$: 0.56  \\
          & $W^+W^-$: 0.21  & $W^+W^-$: 0.22
  \\
          & $\tau\tau$: 0.063   & $\tau\tau$: 0.061
  \\
          \hline
$\sigma(gg \to H_{\text{SM}} H_{\text{SM}})_{\text{NLO}}$ [fb] & 376  & 230 \\
K-factor & 2.06 & 1.99 \\
        \bottomrule
    \end{tabular}}
    \caption{\label{tab:c2hdm_BPs} 
    Input parameters for the chosen benchmark points \texttt{BPt1h1C} and \texttt{BPt2h1C} in the C2HDM. Also shown are the total widths of the Higgs bosons, the cross sections for single and di-Higgs production and relevant branching ratios, as well as the $K$-factor for the NLO QCD corrections to SM-like Higgs pair production obtained from \texttt{HPAIR}.}
\end{table}

\begin{table}[h]
    \centering
    \renewcommand{\arraystretch}{1.2}
    \resizebox{\textwidth}{!}{%
    \begin{tabular}{ccccccc}
        \toprule
        Parameter & BPt1h1-1N & BPt1h1-2N & BPt1h2N & BPt2h1-1N & BPt2h1-2N & BPt2h2N  \\
        \midrule
        $m_{H_1}$ [GeV] & 125.09 & 125.09 & 76 & 125.09 & 125.09 &  94\\
        $m_{H_2}$ [GeV] & 252 & 162 & 125.09 & 269 & 205 &  125.09\\
        $m_{H_3}$ [GeV] & 1354 & 257 & 266 & 748 & 339  &  261\\
        $m_{A}$ [GeV] & 309 & 263 & 188 &  745 & 671 & 661  \\
        $m_{H^\pm}$ [GeV] & 205 & 243 & 178 & 778 & 675 & 673 \\
        $m_{12}^2$ [$\text{GeV}^2$] & 1669 & 6867 & 2576 & 113086 & 12320 &  0.025\\
        $\tan\beta$ & 2.70 & 3.39 & 2.95 & 1.055 & 1.3411 & 2.58  \\
        $\alpha_1$ & 1.1937 & 1.1548 & -1.1029 & 0.878 & 0.9774 & -0.2989 \\
        $\alpha_2$ & -0.1269 & -0.1496 & -1.3291 & -0.203 & 0.1188 & 0.0391 \\
        $\alpha_3$ & -0.0958 & 0.6776 & -0.6298 & -1.020 & 1.0406 &  -0.3228 \\
        $v_S$ [GeV] & 7519 & 8164 & 2603 & 4218 & 7320 & 75.74 \\ 
\midrule
 $\Gamma_{H_1}$ [GeV] & $4.0\times 10^{-3}$ & $3.7\times 10^{-3}$ & $9.8\times 10^{-5}$ & $3.6\times 10^{-3}$ &  $3.7\times 10^{-3}$ & $1.5\times 10^{-2}$\\
 $\Gamma_{H_2}$ [GeV] & $2.8\times 10^{-3}$  & $5.4\times 10^{-3}$ & $3.6\times 10^{-3}$ &  0.63 & $2.7\times 10^{-2}$ & $3.0\times 10^{-3}$ \\
        $\Gamma_{H_3}$ [GeV] & 64  & $2.4\times 10^{-2}$ & 0.52 & 25 & 0.56 & 1.22 \\ \hline
        $\sigma(gg \to H_1)_{\text{NNLO}}$ [pb] & 47.64 & 43.82
 & 6.12 & 53.41  & 52.17
 &  22.94 \\ 
        $\sigma(gg \to H_2)_{\text{NNLO}}$ [pb] & 2.07 & 5.40
 & 42.03 &  1.10 & 1.43
 &  46.49 \\ 
        $\sigma(gg \to H_3)_{\text{NNLO}}$ [pb] & $5.95\times 10^{-3}$  & 0.33
 & 2.80 & 0.58  & 5.04
 & 1.57 \\ \hline
        BR($H_2 \to H_{\text{SM}} H_{\text{SM}}$) & 0.23   & 0 & - & 0.64  & - & - \\
        BR($H_3 \to H_{\text{SM}} H_{\text{SM}}$) & 0.097  & 0.77
 & 0.13 & 0.016 &  0.061 & 0.51  \\
        BR($H_{\text{2}} \to$ dominant)  & $b\bar{b}$: 0.22
 & $W^+W^-$: 0.84
 & - & $W^+W^-$: 0.25
  & $W^+W^-$: 0.66
 & -
  \\
        BR($H_{\text{3}} \to$ dominant)  & $W^+H^-$: 0.20
 &  $W^+W^-$: 0.15
 & $H_1 H_2$: 0.43
&  $t\bar{t}$: 0.87
 & $H_1 H_2$: 0.90
& $W^+W^-$: 0.26
 \\ \hline
        \multirow{3}{*}{BR($H_{\text{SM}} \to$ dominant)}
          & $b\bar{b}$: 0.59  & $b\bar{b}$: 0.58
 & $b\bar{b}$: 0.57 & $b\bar{b}$:  0.55 & $b\bar{b}$: 0.559 
 & $b\bar{b}$: 0.52 \\
          & $W^+W^-$: 0.21  &  $W^+W^-$: 0.22
 & $W^+W^-$: 0.23 & $W^+W^-$: 0.23 & $W^+W^-$: 0.23
 & $W^+W^-$: 0.25 \\
          & $\tau\tau$: 0.063  & $\tau\tau$: 0.062
 & $\tau\tau$: 0.062 & $\tau\tau$: 0.059 & $\tau\tau$: 0.060
 & $\tau\tau$: 0.056   \\
          \hline
$\sigma(gg \to H_{\text{SM}} H_{\text{SM}})_{\text{NLO}}$ [fb] & 432  & 239
 & 323 &  717 & 298
  &  661 \\ 
K-factor &  2.06 & 2.06
 & 2.05 &  2.05 &  2.01
  &  2.07\\ 
        \bottomrule
    \end{tabular}%
    }
    \caption{\label{tab:n2hdm_BPs} 
Input parameters for the chosen benchmark points \texttt{BPt1h1-1N}, \texttt{BPt1h1-2N}, \texttt{BPt1h2N}, \texttt{BPt2h1-1N}, \texttt{BPt2h1-2N} and \texttt{BPt2h2N} in the N2HDM. Also shown are the total widths of the Higgs bosons, the cross sections for single and di-Higgs production and relevant branching ratios, as well as the $K$-factor for the NLO QCD corrections to SM-like Higgs pair production obtained from \texttt{HPAIR}.}
\end{table}

The R2HDM benchmarks \texttt{BPt1h1R} and \texttt{BPt2h1R} for type I and II, respectively, exhibit substantial resonant di-Higgs cross sections of 423 and 294~fb, respectively. In the type I scenario the heavy Higgs $H_2$ as a mass just above the di-Higgs threshold. Due to the suppressed couplings to the massive gauge bosons because of the sum rules it still dominantly decays into a SM-like Higgs pair with 48\%. In the type II case, the $H_2$ mass tends to higher mass values and for the benchmark point it is just above the $t\bar{t}$ threshold such that the branching ratio into this final state is dominant. Still, the di-Higgs branching ratio can reach 19\% implying large resonant production. The comparison of the cross section obtained from $H_2$ production times branching ratio in the SM-like Higgs pair with the result obtained from \texttt{HPAIR} underlines the fact that resonant production dominates the di-Higgs cross sections and that non-nresonant contributions and interference effects can be neglected. We also note, that the total width of $H_2$ is very small compared to its mass value, such that the narrow width approximation in the computation of the resonant cross section is justified. \s 

For the C2HDM type I and II, we present the parameter points \texttt{BPt1h1C} and \texttt{BPt2h1C}, respectively, for the case where $H_1 \equiv H_{\text{SM}}$. Although in principle there are also points for the C2HDM type I with $H_2 \equiv H_\text{SM}$, they do not exhibit resonance enhancement despite being possible kinematically. For the presented two benchmark points, in principle $H_2$ and $H_3$ can contribute to resonant production. In both cases, however, it is $H_2$ that provides the dominant contribution with the $H_3$ contribution being tiny because of negligible branching ratios BR($H_3 \to H_{\text{SM}} H_{\text{SM}}$). Similar to the R2HDM, for the type I model the dominant $H_2$ branching ratio is into $H_{\text{SM}} H_{\text{SM}}$ with 66\%. In the type II model with an overall heavier particle spectrum, the $H_2$ mass is above the top-pair threshold with the top-pair final state providing the dominant decay channel. Still, the $H_2$ production cross section and branching ratio into a SM-like Higgs pair are large enough to provide a significant di-Higgs cross section. For the \texttt{BPt1h1C} the di-Higgs cross section computed with \texttt{HPAIR} amounts to 376~fb. The cross section computed from $H_2$ production with 623~fb times the branching ratio BR($H_2 \to H_{\text{SM}} H_{\text{SM}}$)=0.66 amounts to 411~fb, so that the two results differ by 9\%. It should be kept in mind though that the single-Higgs result is obtained at NNLO QCD, whereas the di-Higgs results is calculated at NLO QCD, and that different PDFs are used in the two computations, so that interference effects are not the reason for the deviation, as we checked explicitly. For the benchmark point \texttt{BPt2h1C} the resonant di-Higgs result amounts to 236~fb, which has to be compared to the \texttt{HPAIR} result of 230~fb. Also here, the resonant result almost exclusively accounts for the total Higgs pair production so that interference effects can be safely neglected. \s 
%

For the N2HDM, we present for the case $H_1 \equiv H_{\text{SM}}$ the parameter points \texttt{BPt1h1-1N} and \texttt{BPt1h1-2N} for the type I and \texttt{BPt2h1-1N} and \texttt{BPt2h1-2N} for the type II. Since we have a non-minimal Higgs sector here, resonant enhancement can come from resonant $H_2$ and/or $H_3$ production. The found benchmark points are mostly due to either of the two cases. The label \texttt{-1N} refers to the points with dominantly resonant $H_2$ production, whereas the label \texttt{-2N} refers to dominantly resonant $H_3$ production. In the type I model the di-Higgs cross sections amount to 432~fb and 239~fb for dominantly resonant $H_2$ and $H_3$ production, respectively. The corresponding numbers for the type II model are even larger with 717~fb and 298~fb, respectively. The quoted numbers are the \texttt{HPAIR} values for the cross sections. We compare these with the values obtained from $H_2$ ($H_3$) production times BR$(H_2 \to H_{\text{SM}} H_{\text{SM}})$ (BR$(H_3 \to H_{\text{SM}} H_{\text{SM}}$)). The maximum relative difference is 10\%, so that interference effects do not play a role here keeping in mind the differences in the computation. The benchmark points  \texttt{BPt1h2N} and \texttt{BPt2h2N} for $H_2 \equiv H_\text{SM}$ in the N2HDM type I and type II respectively, lead to a resonant di-Higgs cross section of 323~fb and 661~fb, respectively, as obtained with \texttt{HPAIR}. For \texttt{BPt1h2N}, the relative deviation of the purely resonant result compared to the full \texttt{HPAIR} result is 13\%. Interference effects are negligible here as we checked explicitly. On the other hand, for \texttt{BPt2h2N}, the relative difference with respect to the \texttt{HPAIR} result is 21\%, so that interference effects start playing a role here. This parameter point therefore has to be taken with cauion, interference effects should be considered when it is taken for the experimental analysis.
Let us also note that in all benchmark points the mass of the resonantly decaying Higgs ($H_2$ or $H_3$ depending on the benchmark point) does not exceed 303~GeV. 
The benchmark points \texttt{BPt2h1-2N} and \texttt{BPt1h2N} furthermore lead to large $H_1 H_2$ cross sections from resonant $H_3$ production, amounting to 4.54~pb and 1.20~pb, respectively.  

\newpage
\clearpage

\section{Benchmarks for the A2HDM}
\label{sec:a2hdm-benchmarks}

\subsection{Analysis within the A2HDM}
\textit{Authors: A. Conaci, S. De Curtis, L. Delle Rose, A. Dey, A. Karan, S. Moretti and M. Razzaq \s}

The parameter point sampling in the A2HDM, described in \cref{sec:model_a2hdm},
is executed via global fits using the open-source package {\tt HEPfit}~\cite{DeBlas:2019ehy,hepfit} which exploits a Markov chain Monte Carlo (MCMC) algorithm through the {\tt Bayesian Analysis Toolkit}~\cite{Caldwell:2008fw,Beaujean:2015bwl}. 
Starting with flat prior distributions of the model parameters, {\tt HEPfit} constructs the posterior probability distribution using Bayes' theorem by evaluating the likelihood against a large number of theoretical constraints or experimental measurements. The priors or ranges
for sampling the parameter space of the A2HDM are presented in Table~\ref{tab:a2hdm_priors}. Depending on whether the BSM scalars are heavier or lighter than the SM-like Higgs boson, distinct global fits have been performed in Refs.~\cite{Karan:2023kyj, Coutinho:2024zyp,Conaci:2026djb}, which results in different posterior probability distributions.

\subsubsection{Constraints} For the scanning of the A2HDM parameter space, theoretical constraints, as already mentioned, including boundedness from below (BFB), absolute stability of the electroweak (EW) vacuum, LO perturbative unitarity and perturbativity are 
applied first. Experimentally, the likelihood accounts for oblique parameters, loop-induced flavor observables: $\Delta M_{B_s}$, $Br(B\to X_s\gamma)$, $Br (B_s\to \mu^+\mu^-)$, $\mathcal R_b$ and $(g-2)_\mu$, tree-level flavor observables: $Br (B \rightarrow \tau \nu)$, $Br (D_{(s)} \rightarrow \mu \nu)$, $Br(D_{(s)} \rightarrow \tau \nu)$, the ratio of $\Gamma(K \rightarrow \mu \nu)$ to $\Gamma(\pi \rightarrow \mu \nu)$, and the ratio of $\Gamma(\tau \rightarrow K \nu)$ to $\Gamma(\tau \rightarrow \pi \nu)$. Furthermore, the fit integrates Higgs signal strengths,  direct search limits for heavy and light charged and neutral (pseudo)scalars from the Large Electron-Positron Collider (LEP) as well as 8 TeV and 13 TeV ATLAS and CMS data, 
and reinterpreted slepton search bounds from  LEP and the LHC that mimic charged Higgs collider signatures. 
All of these constraints on the A2HDM parameter space are incorporated in the current version of {\tt HEPfit}~\cite{hepfit}, used for our fits, and are described in detail in Refs.~\cite{Karan:2023kyj, Coutinho:2024zyp,Conaci:2026djb}.

\renewcommand{\arraystretch}{1.2}
\begin{table}[h!]
	\begin{center}
\begin{tabular}{|P{0.6cm}|P{0.6cm}|P{0.6cm}|P{0.6cm}|P{0.6cm}|P{0.6cm}|P{0.6cm}|P{0.6cm}|P{0.6cm}|P{0.6cm}|P{0.6cm}|P{0.6cm}|P{0.6cm}|P{0.6cm}|P{0.6cm}|P{0.6cm}|P{0.6cm}|P{0.6cm}|P{0.6cm}|P{0.6cm}|}
	\hline
	\multicolumn{4}{|P{2.4cm}|}{$m_{\phi_{\rm L}}$ [GeV]} & \multicolumn{4}{P{2.4cm}|}{$m_{\phi_{\rm H}}$ [GeV] }&   \multicolumn{4}{P{2.4cm}|}{$\tilde\alpha$} &
	\multicolumn{4}{P{2.4cm}|}{$\lambda_2$} &
	\multicolumn{4}{P{2.4cm}|}{$\lambda_3$}\\ 
	\hline
	\multicolumn{5}{|P{3.0cm}|}{$\lambda_7$} & \multicolumn{5}{P{3.0cm}|}{$\varsigma_u$} & \multicolumn{5}{P{3.0cm}|}{$\varsigma_d$} & \multicolumn{5}{P{3.0cm}|}{$\varsigma_l$} \\ \hline \hline
	\multicolumn{20}{|P{13.3cm}|}{A2HDM}  \\ \hline
	\multicolumn{4}{|P{2.4cm}|}{10...125.09} & \multicolumn{4}{P{2.4cm}|}{125.09...1000} & \multicolumn{4}{P{2.4cm}|}{-$0.2...0.2$} &  \multicolumn{4}{P{2.4cm}|}{-$4\pi$...$4\pi$} & \multicolumn{4}{P{2.4cm}|}{-$4\pi$...$4\pi$} \\
	\hline
	 \multicolumn{5}{|P{3.0cm}|}{-$4\pi$...$4\pi$} & \multicolumn{5}{P{3.0cm}|}{-$1.5...1.5$} & 
	\multicolumn{5}{P{3.0cm}|}{-$50... 50$} & \multicolumn{5}{P{3.0cm}|}{-$100...100$} \\ \hline 
\end{tabular}
	\end{center}
	\caption{Priors or ranges
    for 
    the global fits performed in the A2HDM, categorizing BSM scalars $(H_2,\, A,\, H^\pm)$ as  lighter ($\phi_{L}$) or heavier ($\phi_{H}$) than the SM-like Higgs boson of mass 125.09 GeV~. We perform several fits depending on which scalars belong to the $\phi_H$ or $\phi_L$ categories; the resulting posterior probability distributions are consistent with Refs. ~\cite{Karan:2023kyj, Coutinho:2024zyp,Conaci:2026djb}. }
	\label{tab:a2hdm_priors}
\end{table}
\renewcommand{\arraystretch}{1}

\subsubsection{Di-Higgs Phenomenology and Benchmark Points}

\begin{center}
\begin{figure}[htb!]
    \centering
    \includegraphics[width=0.7\textwidth]{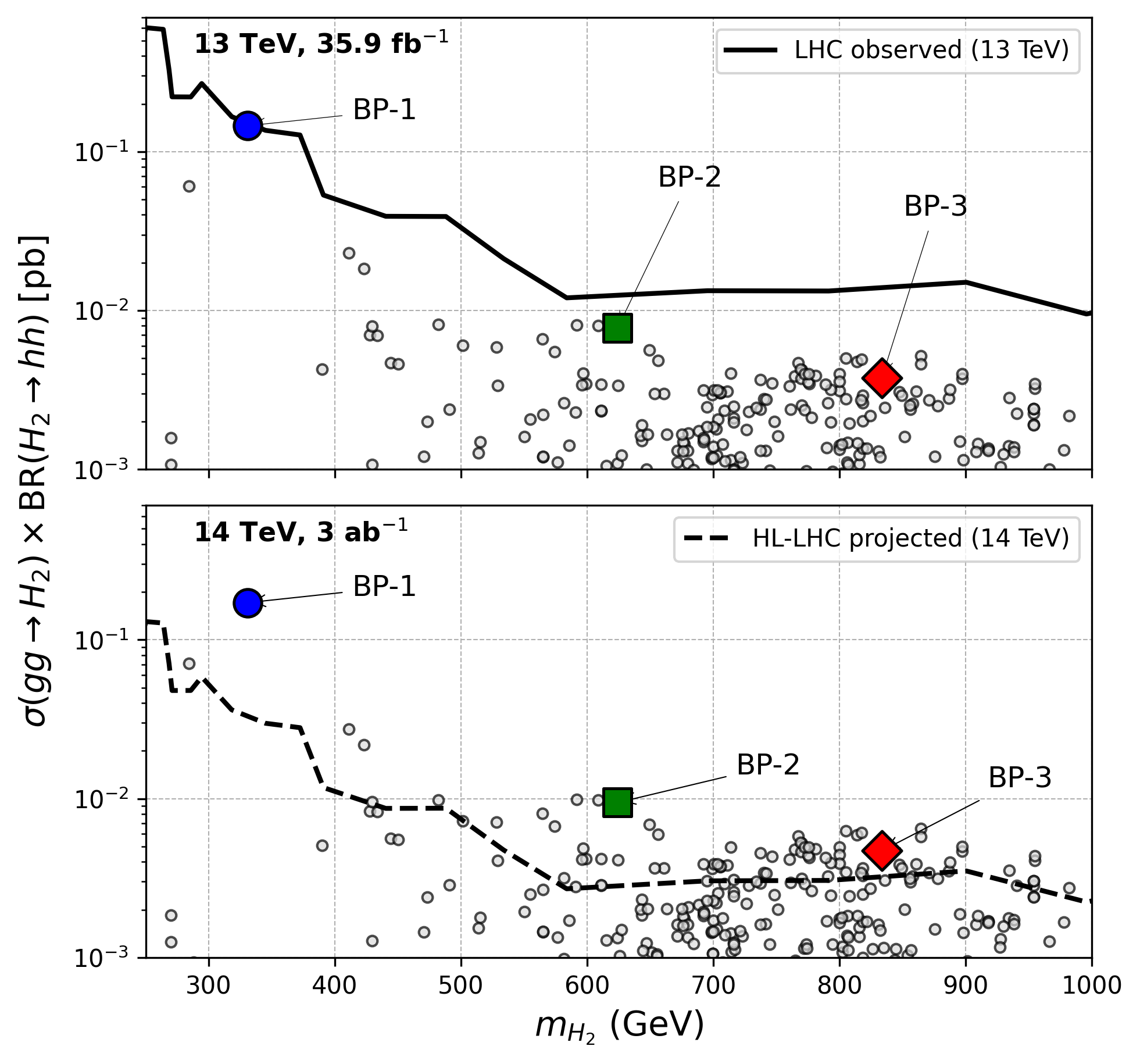}
    \caption{\label{fig:a2hdm_hh} $m_{H_2}$ vs $\sigma \times$ BR for the $g g \to H_2, H_2 \to h h$ channel at $\sqrt{s}=13$ (upper panel) and $\sqrt{s}=14$ TeV (lower panel). The solid black curve denotes the observed $95\%$ CL LHC upper limit, while the dashed black curve denotes the projected HL-LHC sensitivity for an integrated luminosity of $3~\mathrm{ab}^{-1}$, obtained by rescaling the current limit following Ref.~\cite{Conaci:2026djb}. The benchmark points from Table \ref{tab:hh-A2HDM} are shown as colored points. }
\end{figure}

\end{center}

In the A2HDM, di-Higgs production provides direct sensitivity to the extended scalar potential, particularly to the $H_2 - h - h$ coupling. The process can be resonantly enhanced through $gg\to H_2\to hh$ when $m_{H_2}>2m_h$, leading to rates significantly larger than the SM prediction. Figure~\ref{fig:a2hdm_hh} shows $\sigma(gg\to H_2)\times\mathrm{BR}(H_2\to hh)$ as a function of $m_{H_2}$, together with the observed LHC limit at $\sqrt{s}=13~\mathrm{TeV}$~\cite{ATLAS:2024itc, ATLAS:2024zoq, ATLAS:2020tlo, CMS:2018kaz} and the projected HL-LHC sensitivity at $\sqrt{s}=14~\mathrm{TeV}$~\cite{Conaci:2026djb}. The latter is obtained by rescaling the current limit using the ratio of the gluon-gluon parton luminosities at 14 and 13~TeV (described in ~\cite{Conaci:2026djb}) and the statistical luminosity factor $\sqrt{\mathcal{L}_{13}/\mathcal{L}_{14}}$, with $\mathcal{L}_{14}=3~\mathrm{ab}^{-1}$. This procedure assumes unchanged detector acceptance and signal efficiency and statistically dominated uncertainties. Consequently, local features of the current limit are inherited by the projected curve: the latter should therefore be regarded as a phenomenological extrapolation rather than an independent experimental projection.
The projected HL-LHC sensitivity extends over a broad range of $H_2$ masses and probes a substantial fraction of the viable A2HDM parameter points. To illustrate the corresponding di-Higgs phenomenology, we select three representative benchmark points, highlighted in Fig.~\ref{fig:a2hdm_hh}. They cover light, intermediate, and heavy $H_2$ mass regimes and predict resonant di-Higgs rates within the projected HL-LHC sensitivity. Their model parameters, branching ratios (BRs) and production cross sections are summarized in Tab.~\ref{tab:hh-A2HDM}. \s

\begin{table}[htbp!]
    \centering
    \renewcommand{\arraystretch}{1.5}
    \setlength{\tabcolsep}{5pt}
    \begin{tabular}{@{}lccc@{}}
        \toprule
        Parameter & BP-1 & BP-2 & BP-3 \\
        \midrule

        $\varsigma_u$
            & 0.07244 & 0.01348 & 0.15646 \\
        $\varsigma_d$
            & $-0.08819$ & $-0.41283$ & 0.81979 \\
        $\varsigma_\ell$
            & 0.22097 & $-1.19862$ & 1.69765 \\

        \addlinespace
        \midrule
        $m_h$ [GeV]
            & 125.09 & 125.09 & 125.09 \\
        $m_{H_2}$ [GeV]
            & 330.759 & 624.076 & 833.551 \\
        $m_A$ [GeV]
            & 584.442 & 723.729 & 772.143 \\
        $m_{H^\pm}$ [GeV]
            & 593.160 & 560.861 & 826.007 \\

        \addlinespace
        \midrule
        $\cos\tilde{\alpha}$
            & 0.99459 & 0.99300 & 0.99688 \\
        $\lambda_2$
            & 4.55058 & 1.72630 & 1.33543 \\
        $\lambda_3$
            & 8.29492 & 2.83100 & 9.04447 \\
        $\lambda_7$
            & $-0.48410$ & $-0.39970$ & 1.44564 \\

        \addlinespace
        \midrule
        $\sigma_{\mathrm{LO}}(gg\to H_2)$ [pb]
            & 0.131 & 0.014336 & 0.010167 \\
        $\Gamma_{H_2}/m_{H_2}$
            & 0.12\% & 0.44\% & 0.57\% \\
        $\mathrm{BR}(H_2\to W^+W^-)$
            & 0.22504 & 0.37086 & 0.23438 \\
        $\mathrm{BR}(H_2\to ZZ)$
            & 0.10155 & 0.17998 & 0.11524 \\
        $\mathrm{BR}(H_2\to hh)$
            & 0.67320 & 0.31352 & 0.21974 \\
        $\mathrm{BR}(H_2\to t \bar{t})$
            & - & 0.134 & 0.4234 \\
        $\mathrm{BR}(H_2\to \tau \tau)$
            & 0.0002 & 0.0005 & 0.001 \\

        \addlinespace
        \midrule
        \shortstack[l]{
            $\sigma_{\mathrm{NLO}}(gg\to H_2)$\\
            $\quad\times\mathrm{BR}(H_2\to hh)$ [pb]}
            & 0.19309 & 0.009888 & 0.004915 \\
        $\sigma_{\mathrm{NLO}}(gg\to hh)$ [pb]
            & 0.2260 & 0.0643 & 0.0561 \\

        \bottomrule
    \end{tabular}

    \caption{Parameters and relevant collider observables for the
    selected A2HDM benchmark points. The neutral scalar states are
    denoted by $H_1=h$, $H_2$, and $A$. All cross sections are
    evaluated at $\sqrt{s}=14$~TeV. The NLO resonant di-Higgs rates
    are obtained using a common $K$-factor of 2.2. The benchmark
    points correspond to those highlighted in
    Fig.~\ref{fig:a2hdm_hh}.}
    \label{tab:hh-A2HDM}
\end{table}

The production cross sections were calculated at LO using \texttt{MadGraph5\_aMC@NLO}~\cite{Alwall:2014hca,Frederix:2018nkq}, with the MMHT2014lo68cl PDF set implemented through \texttt{LHAPDF6}~\cite{Buckley:2014ana} and the default dynamical choice of the renormalization and factorization scales. To approximately account for higher-order QCD corrections, the LO rates were rescaled by a common $\kappa$-factor of $~2.2$, following the setup adopted in Ref.~\cite{Conaci:2026djb}.
BP-1 yields the largest enhancement because of its relatively light $H_2$, sizable gluon-fusion production cross section and large $\mathrm{BR}(H_2\to hh)$ of around $67\%$. The resulting resonant contribution is approximately $193~\mathrm{fb}$, while the inclusive NLO di-Higgs cross-section reaches $226~\mathrm{fb}$. For BP-2 and BP-3, the suppression of the gluon-fusion production cross section at larger $m_{H_2}$ reduces the resonant contributions to approximately 9.89 and $4.92~\mathrm{fb}$, respectively. Nevertheless, their inclusive NLO di-Higgs cross-sections remain $64.3$ and $56.1~\mathrm{fb}$. {The differences between the resonant and the inclusive NLO cross wrsections show that the non-resonant contributions are small in BP1 but significant in BP2 and BP3.} Compared with the SM NLO prediction of approximately $40~\mathrm{fb}$ at $14~\mathrm{TeV}$, the total rates are therefore enhanced by factors of about $5.7$, $1.6$ and $1.4$ for BP-1, BP-2 and BP-3, respectively. Moreover, the small values of $\Gamma_{H_2}/m_{H_2}$, ranging from $0.12\%$ to $0.57\%$, show that $H_2$ remains a narrow resonance for all three benchmarks. These results demonstrate that di-Higgs production can provide sensitivity to the A2HDM even when the resonant contribution becomes small in the higher-mass region.

\subsection{Di-Higgs Benchmarks in the Decoupling Limit of the A2HDM}
\textit{Authors: G.~Coloretti, A. Crivellin and H.E.~Haber \s}

The di-Higgs final state for the production of a pair of SM-like Higgs bosons, $hh$, has emerged as an important channel for constraining heavy neutral scalars. In particular, current limits from $hh$ searches~\cite{ATLAS:2019qdc} can be more stringent than those from searches in the $ZZ$ final state~\cite{ATLAS:2020tlo,CMS:2026xbb}. In the A2HDM~\cite{Pich:2009sp}, a relevant subset of parameter space yields dominant $hh$ production that is potentially observable at current and future hadron colliders and is consistent with current LHC searches. \s

\begin{figure}[ht!]
    \centering
    \includegraphics[width=.7\linewidth]{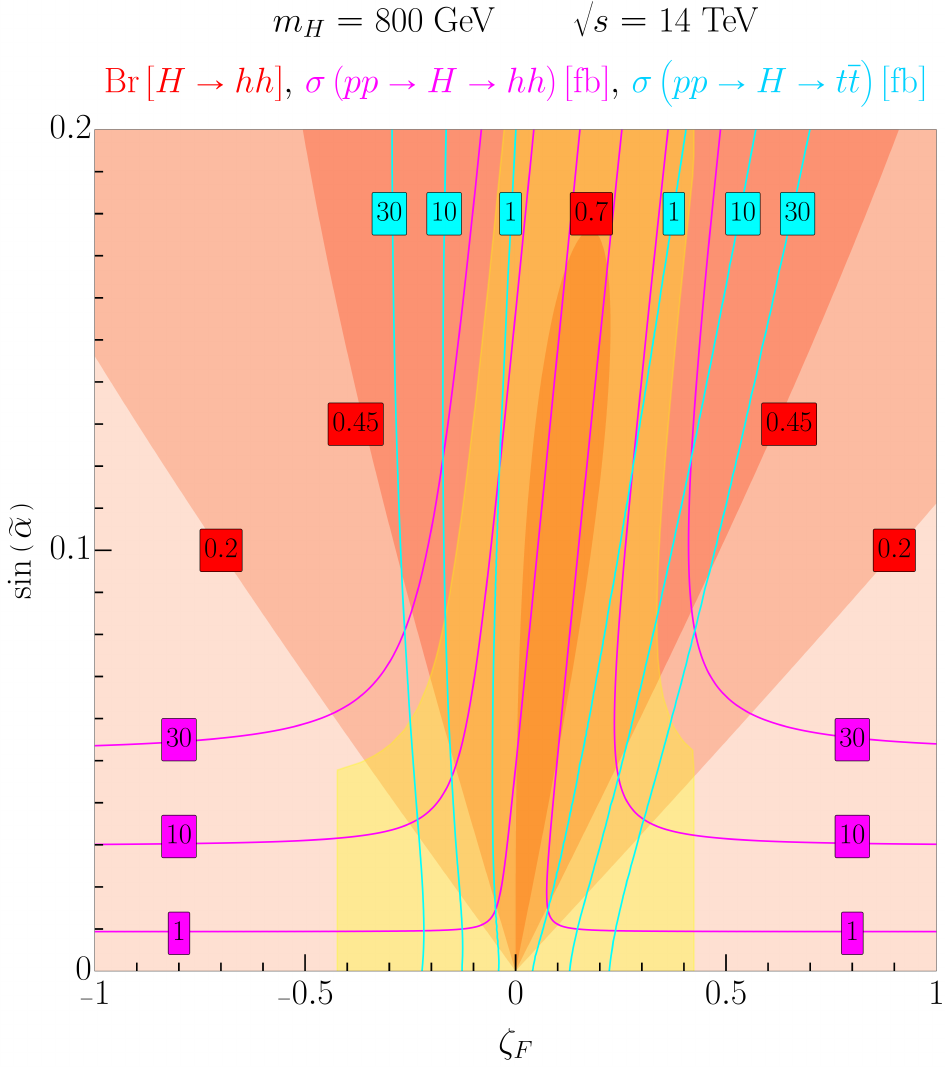}
    \caption{The branching ratio of $H \to hh$ in the $\zeta_{F}$ vs.~$\sin\tilde\alpha$ plane for $m_H= m_A= m_{H^\pm}=800$\,GeV, where $\zeta_F\equiv \zeta_u=\zeta_d=\zeta_l$. Contour lines in red corresponding to a branching ratio of 0.2, 0.45, and 0.7 are exhibited. The contour lines in magenta [cyan] correspond to $\sigma(pp\to H\to hh)$ [$\sigma(pp\to H\to t\bar t)$] in units of fb at the HL-LHC. The region in yellow is allowed by current LHC measurements, with $hh$ and $t\bar t$ resonant searches setting the tightest bounds.}
    \label{fig:pheno}
\end{figure}

Following the notation of Ref.~\cite{Karan:2023kyj} for the CP-conserving A2HDM,\footnote{Our analysis can be readily extended to a CP-violating scalar potential~\cite{Coloretti:2025mgf}. {Our notation for the lighter and heavier CP-even scalar, $h$ and $H$, respectively, corresponds to $H_1$ and $H_2$, respectively, in the notation of Sec.~\ref{sec:model_a2hdm}.}} we consider the \textit{decoupling limit}~\cite{Gunion:2002zf}, in which $m_H \sim m_A \sim m_{H^\pm} \gg m_h$. In this limit, interesting correlations between the $hh$ mode and other $H$ decay modes emerge, 
\begin{align} 
    \label{eq:vv} \frac{\Gamma(H\to hh)}{\Gamma(H\to VV)}&\simeq \frac{9}{2c_V}\left[1+\frac{2(3m_V^2-m_h^2)}{m_H^2}\right] \quad \text{where }c_V=1\;(1/2) \text{ for } V=W\;(Z),  \\[.3cm]
     \label{eq:hhh} \frac{\Gamma(H\to hhh)}{\Gamma(H\to hh)} &\simeq \frac{m_H^2}{96\pi^2 v^2}\left\{1-\frac{4m_h^2}{m_H^2}\left[1-3\ln\left(\frac{2m_h}{m_H}\right)\right]\right\}\simeq 0.0112\left(\frac{m_H^2}{800~{\rm GeV}}\right),\\[.3cm]
        \label{eq:tt} \frac{\Gamma(H\to hh)}{\Gamma(H\to t\bar{t})} &\simeq \frac{3 m_H^2 \sin^2\tilde\alpha}{4 m_H^2 m_t^2 [\zeta_u-\sin\tilde\alpha]^2}\left[1+\frac{2(3m_t^2-2m_h^2)}{m_H^2}\right], 
\end{align}
where $\sin\tilde\alpha\sim \mathcal{O}\bigl(v^2/m_H^2\bigr)$.
We show the relevant phenomenological consequences of the decoupling limit of the A2HDM in Fig.~\ref{fig:pheno}, choosing $m_H=800$\,GeV as a representative case~\cite{Coloretti:2025mgf}. The parameter-space region where $hh$ is the dominant decay mode is sizeable and corresponds to potentially observable LHC rates, reaching approximately $\mathcal{O}(10)$~fb at the HL-LHC.

\section{Benchmarks for Multi-Scalar Production {in the TRSM} \label{sec:trsmbenchmarks}}
\textit{M.~Ouchemhou, S.~Parashar, T.~Robens \s}

We here discuss rate predictions for several production and decay processes in the TRSM. Note that all numbers listed in this section stem from \texttt{ScannerS} which employs a factorized approach for production and decay rates, i.e. rates are calculated using 
\begin{\eqn*}
\sigma\,\lb  p\,p\,\rightarrow\,X\,\rightarrow\,Y\,Z\rb\,\equiv\,\sigma\,\lb  p\,p\,\rightarrow\,X\rb\,\times\,\text{BR}\lb X\,\rightarrow\,Y\,Z\rb.
\end{\eqn*}

None of the predictions below include other processes leading to the same final states or interference effects. On the other hand, $K$-factors as defined in \cite{LHCHiggsCrossSectionWorkingGroup:2016ypw} are included. {The parameters used in this section are defined in section \ref{sec:trsm}.}

\subsection{Updated Benchmark Planes}

In this section, we venture away from the diHiggs searches discussed above and consider processes of the form 
\begin{\eqn*}
h_x\,\rightarrow\,h_y\,h_y,
\end{\eqn*}
where $h_i$ denotes other neutral scalars that do not correspond to the SM-like scalar at 125 \GeV. Such processes have been introduced in the TRSM in \cite{Robens:2019kga} with more recent updates in \cite{Robens:2022nnw,Robens:2023oyz,Robens:2025tew}.
We here rescanned {these} parameter planes with the newest version of \texttt{HiggsTools} ~\cite{Bahl:2022igd,Bahl:2026yal}\footnote{Downloaded  on 17.8.2026.} and determined the available parameter spaces. In fact, with respect to the results presented in \cite{Robens:2023oyz,Robens:2025tew}, there are only minimal changes in the allowed parameter regions. We therefore propose to the experiments to investigate the above channel in current and upcoming runs of the LHC. {Similar decay chains have been discussed in \cite{Lane:2024vur}.}

\begin{center}
\begin{figure}[tbh!]
\begin{center}
\includegraphics[width=0.45\textwidth]{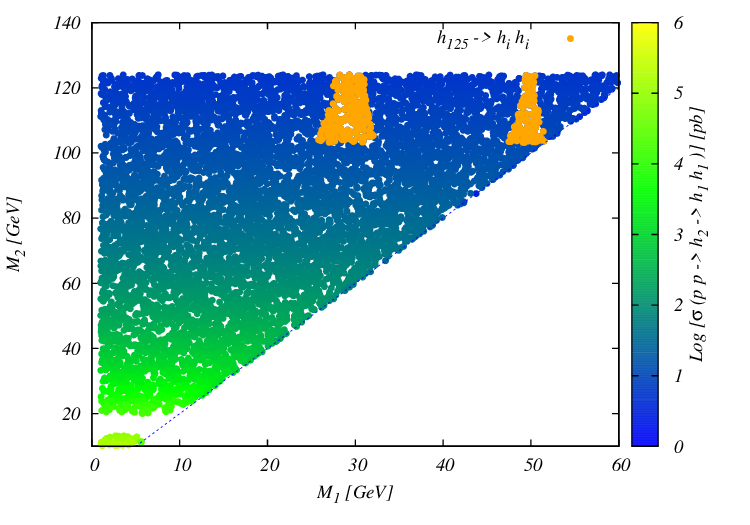}
\includegraphics[width=0.41\textwidth]{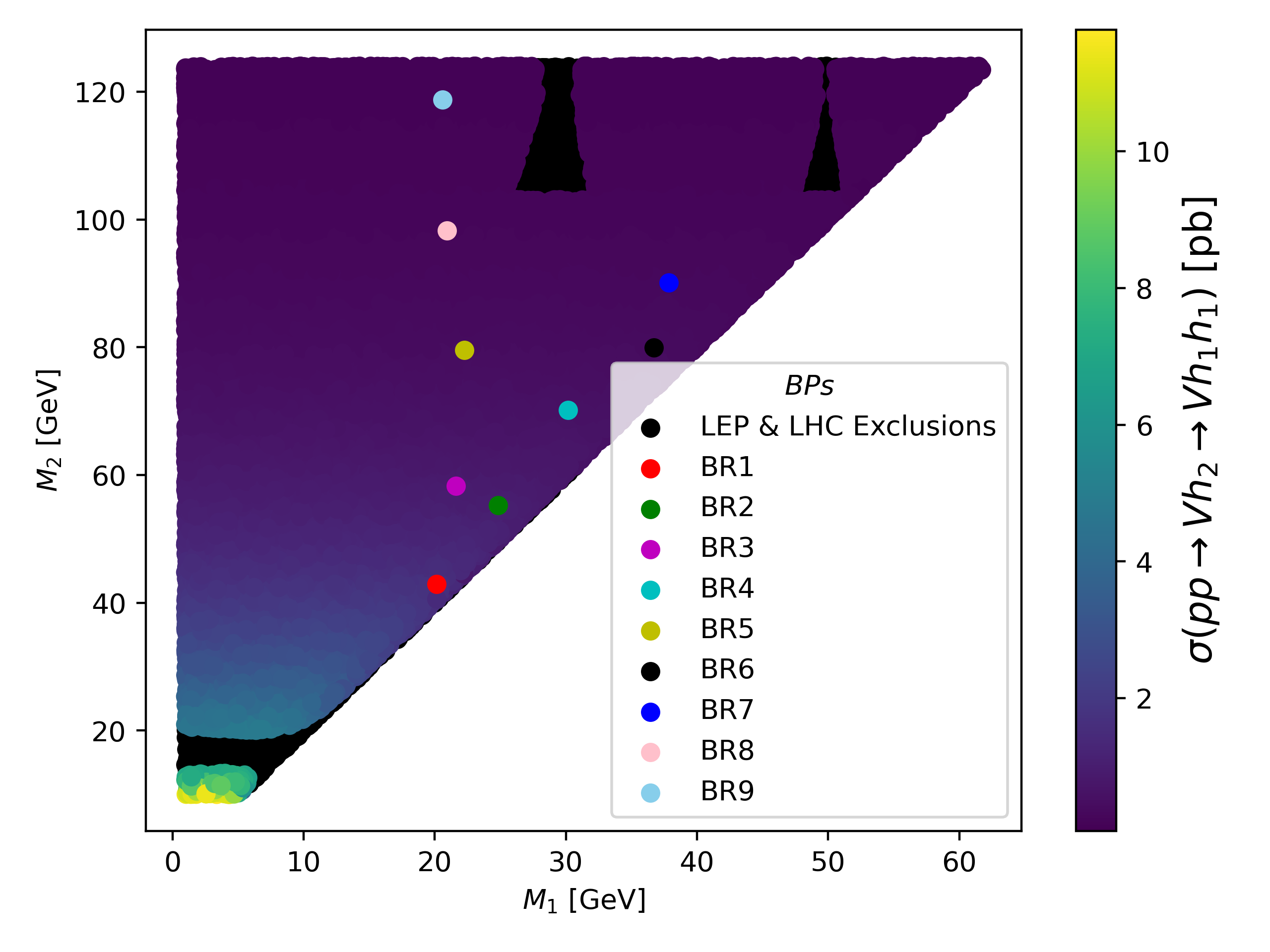}
\\
\includegraphics[width=0.45\textwidth]{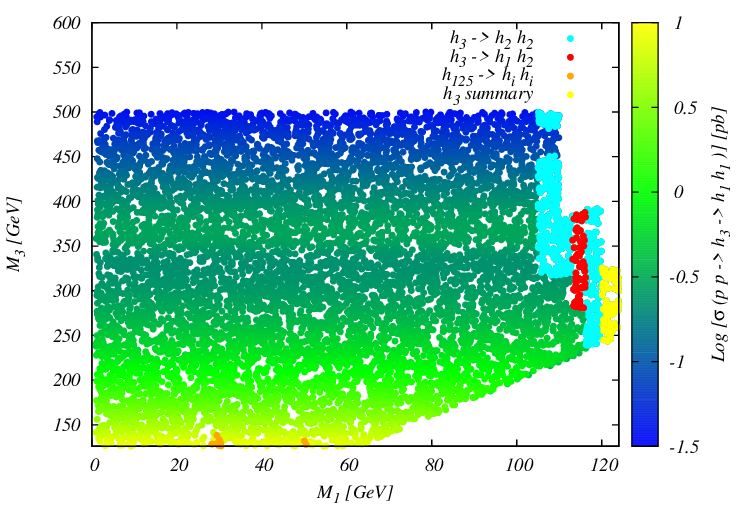}
\includegraphics[width=0.45\textwidth]{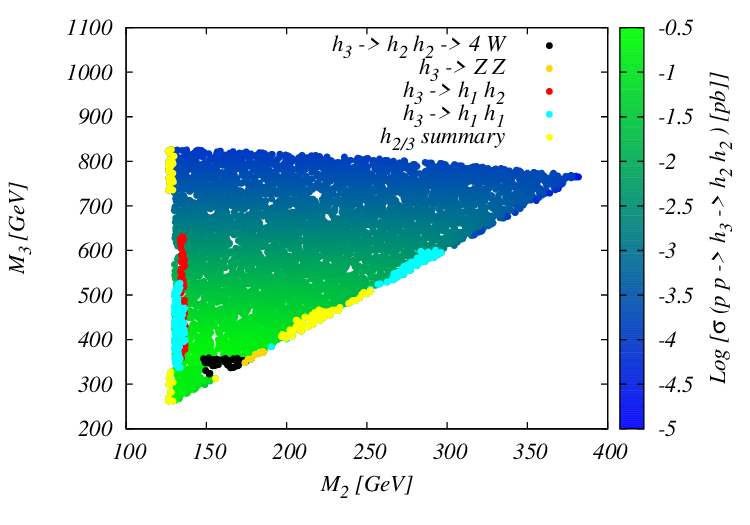}\\
\end{center}
\caption{\label{fig:trsmplanes} Updated benchmark planes of the TRSM for BP 4  {\sl (upper {row})} and BPs 5 {\sl (bottom left)} and 6 {\sl (bottom right)}, first introduced in \cite{Robens:2019kga}. Shown are gluon-induced production cross sections in gluon-gluon fusion at the LHC for a total center-of-mass energy of 13 \TeV, as available from \texttt{ScannerS}. {On the top left, the white region to the left of the black line is excluded by LEP searches.} On the top right, we also display production rates in vector boson associated production. That figure is taken from \cite{Desai:2026uyd}. This plot also contains benchmark points that are currently investigated in that work. See text for details. 
}
\end{figure}
\end{center}

Figure \ref{fig:trsmplanes} shows the corresponding benchmark planes from \cite{Robens:2019kga} after all constraints included in the current official \texttt{HiggsTools} version were taken into account. As discussed in section \ref{sec:trsm}, the model has 7 free parameters after one scalar mass and the doublet VEV are fixed according to current measurements. The three planes differ in the assignment of the 125 \GeV scalar candidate, which is assigned to be {$h_3$} for BP4, {$h_2$} for BP5, and {$h_1$} for BP6. While we allow the {masses of the} other two {scalars} to float according to the mass hierarchy discussed above, the other parameters in these planes are fixed. For completeness we also display the rescaling parameters $\kappa_i$ {that are introduced in \cref{sec:trsm} and show the coupling of the scalar $h_i$ to the SM fermions and vector bosons relative to the respective coupling of the SM-like Higgs boson}. All values are given in \cref{tab:trsmbps}.

\begin{center}
\begin{table}[ht!]
\begin{center}
\begin{tabular}{c||c|c|c|c|c|c||c|c|c}
BP&{$h_{125}$}&$v_s [\GeV]$&$v_x [\GeV]$&$\theta_{hs}$&$\theta_{hx}$&$\theta_{xs}$&$\kappa_1$&$\kappa_2$&$\kappa_3$\\ \hline
4&{$h_3$}&990&310&-1.284&1.309&-1.519&0.073&0.223&0.972\\
5&{$h_2$}&50&720&-1.498&0.251&0.271&0.070&-0.966&-0.250\\
6&{$h_1$}&220&150&0.207&0.146&0.782&0.968&0.045&0.246
\end{tabular}
\caption{\label{tab:trsmbps} Benchmark plane parameter definitions from \cite{Robens:2019kga}, {displaying vevs $\nu$ as well as mixing angles $\theta$ as defined in section \ref{sec:trsm}}. Shown are also the rescaling parameters $\kappa_i$, {as well as the scalar that identifies with the $h_{125}$ resonance in the respective scenario}.}
\end{center}
\end{table}
\end{center}


Note BP6 in principle also allows for double resonance enhancement of a four scalar final state according to the decay chain
\begin{\eqn*}
p\,p\,\rightarrow\,h_3\,\rightarrow\,h_2\,h_2\,\rightarrow\,h_1\,h_1\,h_1\,h_1,
\end{\eqn*}
where $h_1\,\equiv\,h_{125}$ in this benchmark plane. While the SM prediction for this final state is of the order of $10^{-4}\,\fb$, see e.g. \cite{Papaefstathiou:2026sfv}, in the TRSM, this cross section can be enhanced to roughly 14 \fb \cite{Robens:2019kga}. In \cite{Papaefstathiou:2026sfv} some proposals were made to study this final state in a BSM scenario at the High-Luminosity LHC (HL-LHC) (see also \cite{Roy:2026kud}). 

\begin{center}
\begin{figure}[htb!]
    \begin{center}
    \includegraphics[width=0.45\textwidth]{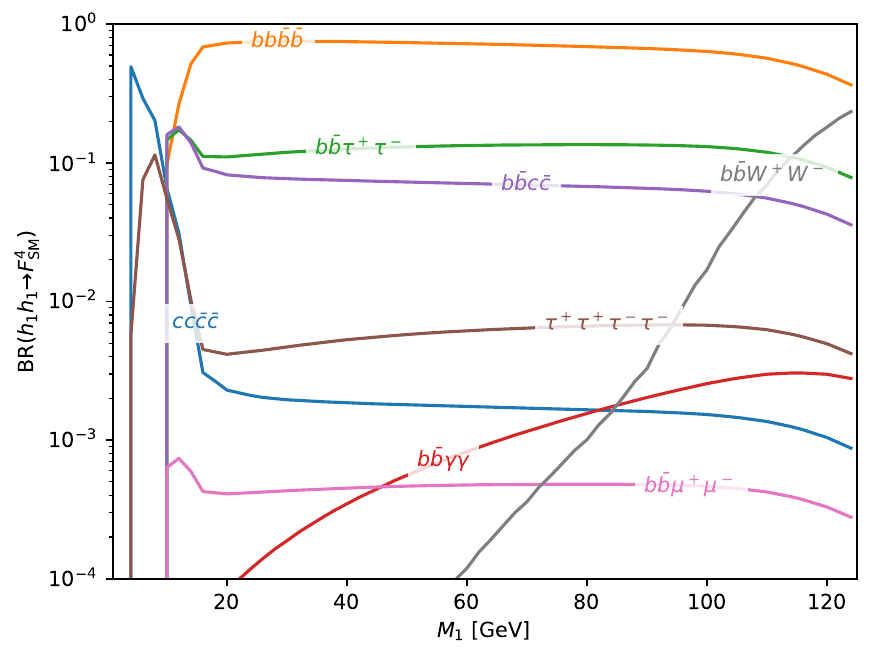}
    \includegraphics[width=0.45\textwidth]{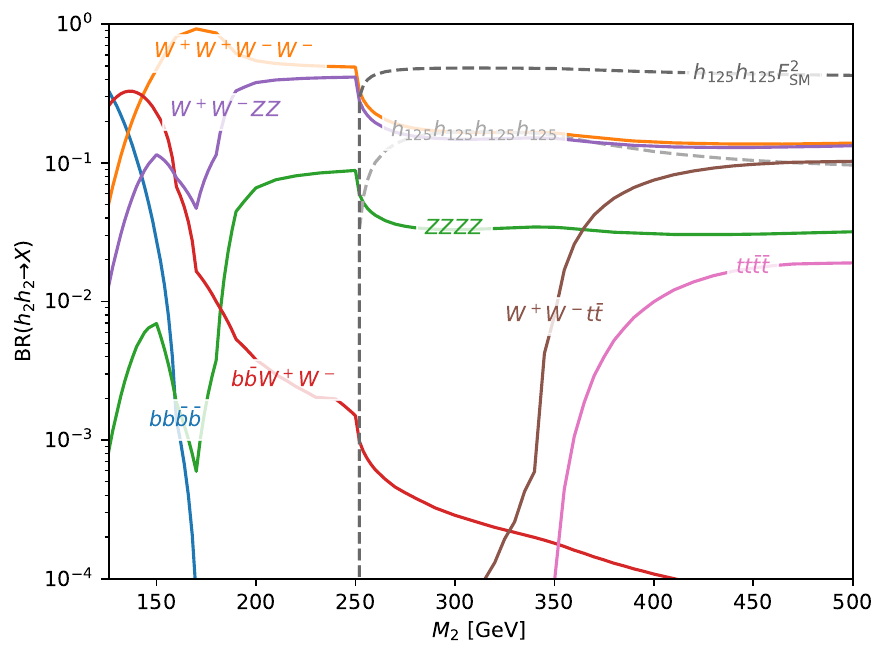}
    \caption{Dominant final states for the above benchmark planes, for BPs 4 and 5 {\sl (left)} and BP6 {\sl (right)}, respectively, taken from \cite{Robens:2019kga}. For BPs 4 and 5, final states with $b$ jets dominate; for BP6, final states are typically multi-boson dominated.
    \label{fig:bpsbrs}}
    \end{center}
\end{figure}
\end{center}

As discussed above, these planes are basically untouched by current collider searches. In the above color coding, $h_{125}\,\rightarrow\,h_i\,h_i$ {\sl (orange)} is excluded by \cite{CMS:2024uru}, $h_3\,\rightarrow\,h_{1/2} h_{1/2}$ {\sl (cyan)} by \cite{CMS:2017hea,CMS:2018qmt,ATLAS:2022xzm,ATLAS:2023vdy}, $h_3\,\rightarrow\,h_1\,h_2$ {\sl (red)} by \cite{CMS:2024uru}, $h_3\,\rightarrow\,h_2\,h_2\,\rightarrow\,4\,W$  {\sl (black)} by \cite{ATLAS:2018ili}, $h_3\,\rightarrow\,Z\,Z$ {\sl (golden)} by \cite{ATLAS:2020tlo}, and $h_3$ summary refers to the combination of CMS for heavy scalars going to di-scalar final states \cite{CMS:2024phk}.  Therefore, we strongly advise the experimental collaborations to search for points in the above planes. For reference, we include the dominant decay chains already presented in \cite{Robens:2019kga}. These are shown in Fig.~\ref{fig:bpsbrs}. In \cite{Desai:2026uyd} we make suggestions for a dedicated search in BP4 for light scalar associated production, where in that work {it is shown that} significances {of} around 5 and 15 sigma can {be} reached for the LHC and HL-LHC, respectively.
The corresponding benchmark points are shown in Fig.~\ref{fig:trsmplanes} on the top right.

Note that BP6 can also lead to $h_2\,h_1\,h_1$ final states and further decays into e.g. $b\,\bar{b}\,b\,\bar{b}\,V\,V$ or $b\,\bar{b}\,V\,V\,V\,V$ final states of around 10 $\%$ ($V\,\equiv\,W^{\pm},\,Z$); see \cite{Robens:2019kga} for more details. 

Finally, we want to stress that a MadGraph Model file for this model is available at \cite{andreas_code}.
 
\subsection{Optimized Cross Sections for Specific Final States}
\textit{S.~Parashar, T.~Robens \s}

We now slightly change our strategy. In the last section, we discussed benchmark planes where all but two mass input parameters were fixed. While this approach allows to easier understand the underlying physics of a certain process, it does not necessarily render the highest available cross sections for a certain process. In this subsection, we allow for all but the mass parameters to float and determine the highest available rate for a certain process. As before, we apply all current experimental and theoretical constraints on the parameter space. In particular, we are using the latest \texttt{HiggsTools} version\footnote{Downloaded on 18.8.2026.}. \s

Maximizing cross sections is not an easy task. First results using a manual approach were given in \cite{CMS:2022suh,CMS-PAS-HIG-21-011} (see also \cite{bsmwgtwiki}), but this approach proved extremely time consuming. In \cite{Robens:2026dwz} we therefore introduced \texttt{TRSMScans}, a tool publicly available at \cite{trsmscans}, which allows to produce such maximized cross sections for a variety of production modes and final states\footnote{The tool has recently been used in an ATLAS search \cite{ATLAS:2026ugi}.}. We here focus on several processes which to our understanding are currently not investigated by the LHC experiments. All cross section values are given for a 13 \TeV center of mass energy. \s

Note that in this section we slightly change notation, the mass eigenstates are now labeled $X,\,S,\,H$, respectively, where $H$ denotes the SM-like scalar and $X$ the heavy resonance. We only consider gluon fusion. For each process, we present a 2-dimensional plane where maximal values for rates are given. Note that the additional input parameters are {\sl not} fixed in this setup. We also give details on several selected benchmark points spread across the plane, with dominant decay rates for $S$. The SM-like scalar $H$ decays as in the SM. \s

We also {want to note} that the above tool allows to specify a cutoff for rate improvement. This means that{,} if in a next iteration the rates do not improve by more than $x\%${,} the run is stopped. We currently use $x\,=\,5$ for all points below. This is motivated by uncertainties stemming from PDFs which can be on a similar level. {For the benchmark mass combinations, we have kept a lower cut-off on the $\sigma \times BR$ {prediction} for each final state to be $\gtrsim 0.003$ fb, so that at least $\sim 10$ events can be observed at the HL-LHC with 3000 fb$^{-1}$ of luminosity.} \s



{For this benchmark grid scan, on an Intel Core Ultra 9 185H laptop, using 18 CPUs with 16 GB available RAM, 10000-point prescans took $\approx$3m25s per mass point on average, and the medium precision (5\%) zoom scans with 1000 initial points took $\approx$1m50s per mass point per channel.} \s

{In the following we briefly present results for individual decay channels of $S$ and $H$, where we focus on channels which to our knowledge have not yet been investigated by the LHC experiments. {All rates are given for the final states mentioned without additional decay modes and branching ratios.}}

\begin{itemize}
\item{$X\to S\,(W^+W^-)\,H\,(\tau^+\tau^-)$}

The maximal rates taking current constraints into account are given in \cref{fig:swwhtata}. We exemplarily choose six benchmark points for this process that are  given in \cref{tab:swwhtata}. Rates reach around maximally 12~\fb at 13~\TeV.
\begin{center}
\begin{figure}[htb!]
    \centering
    \includegraphics[width=0.6\textwidth]{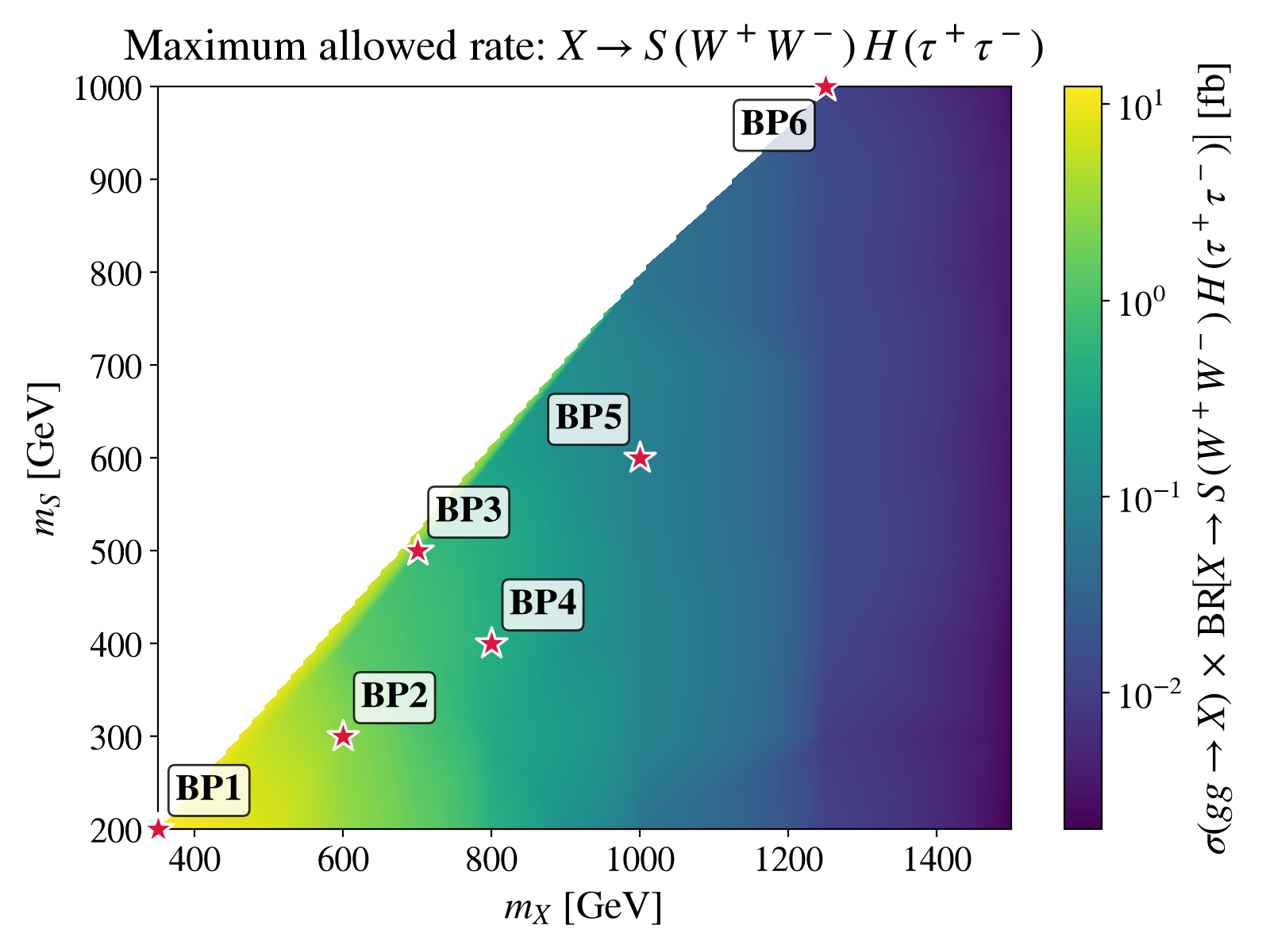}
    \caption{\label{fig:swwhtata} Maximum allowed $\sigma \times$ BR for the $g g \to X\to S\,(W^+W^-)\,H\,(\tau^+\tau^-)$ channel at $\sqrt{s}=13$ TeV. The benchmark points from \cref{tab:swwhtata} are shown as red stars. 
    }
\end{figure}
\end{center}

\begin{table}[htb!]
    \centering
    \renewcommand{\arraystretch}{1.2}
    \resizebox{\textwidth}{!}{%
    \begin{tabular}{ccccccc}
        \toprule
        \multicolumn{7}{c}{\bf $g g \to X\to S\,(W^+W^-)\,H\,(\tau^+\tau^-)$} \\
        \midrule
        Parameter & BP1 & BP2 & BP3 & BP4 & BP5 & BP6 \\
        \midrule
        $m_X$ [GeV] & 350 & 600 & 700 & 800 & 1000 & 1250 \\
        $m_S$ [GeV] & 200 & 300 & 500 & 400 & 600 & 1000 \\
        $\theta_{HS}$ & 0.074 & $-0.247$ & 0.169 & $-0.261$ & 0.130 & 0.148 \\
        $\theta_{HX}$ & 0.274 & 0.095 & $-0.237$ & 0.149 & $-0.270$ & $-0.254$ \\
        $\theta_{SX}$ & 0.868 & $-0.828$ & $-0.921$ & $-0.794$ & $-0.825$ & $-0.839$ \\
        $v_S$ [GeV] & 436.4 & 121.7 & 215.2 & 196.3 & 339.6 & 399.9 \\
        $v_X$ [GeV] & 65.5 & 194.6 & 163.5 & 192.7 & 217.6 & 295.5 \\
        \midrule
        $\Gamma_X$ [GeV] & 3.769 & 15.40 & 24.02 & 39.25 & 62.29 & 108.4 \\
        $\Gamma_S$ [GeV] & 0.03433 & 0.07840 & 0.4400 & 0.1734 & 1.322 & 3.985 \\ \hline
        $\kappa_H$ & 0.960 & 0.965 & 0.958 & 0.955 & 0.956 & 0.957 \\
        $\kappa_S$ & $-0.158$ & $-0.098$ & $-0.083$ & $-0.078$ & $-0.106$ & $-0.087$ \\
        $\kappa_X$ & 0.231 & 0.243 & $-0.274$ & 0.285 & $-0.274$ & $-0.276$ \\ \hline
        $\sigma(gg \to X)$ [fb] & 545.0 & 118.1 & 69.36 & 36.37 & 9.274 & 2.319 \\
        BR($X \to SH$) & 0.482 & 0.512 & 0.314 & 0.342 & 0.271 & 0.134 \\ \hline
        \multirow{3}{*}{BR($S \to$ dominant)}
          & $W^+W^-$: 0.739 & $W^+W^-$: 0.691 & $W^+W^-$: 0.539 & $W^+W^-$: 0.576 & $W^+W^-$: 0.538 & $W^+W^-$: 0.586 \\
          & $ZZ$: 0.257 & $ZZ$: 0.307 & $ZZ$: 0.258 & $ZZ$: 0.268 & $ZZ$: 0.261 & $ZZ$: 0.290 \\
          & $b\bar{b}$: 0.00257 & $gg$: 0.000686 & $t\bar{t}$: 0.199 & $t\bar{t}$: 0.153 & $t\bar{t}$: 0.171 & $t\bar{t}$: 0.0783 \\ \hline
        $\sigma \times \text{BR}_{S\,(W^+W^-)\,H\,(\tau^+\tau^-)}$ [fb] & 12.29 & 2.650 & 0.7432 & 0.4528 & 0.08577 & 0.01154 \\

        \bottomrule

    \end{tabular}%
    }
    \caption{\label{tab:swwhtata} Parameters for the chosen benchmarks in the $g g \to X\to S\,(W^+W^-)\,H\,(\tau^+\tau^-)$ channel. Shown are the given input parameters, as well as derived quantities: the widths of the new scalars, the rescaling factors $\kappa_{H,S,X}$, the production cross section for $X$ and total rate for the target process at 13 \TeV. We also display the relevant branching ratios.}
\end{table}
\clearpage
\item{$X\to S\,(ZZ)\,H\,(\tau^+\tau^-)$ }

The maximal rates taking current constraints into account are given in \cref{fig:szzhtata}. We exemplarily choose six benchmark points for this process that are  given in \cref{tab:szzhtata}. Rates reach around maximally 4 \fb at 13 \TeV.
\begin{center}
\begin{figure}[htb!]
    \centering
    \includegraphics[width=0.6\textwidth]{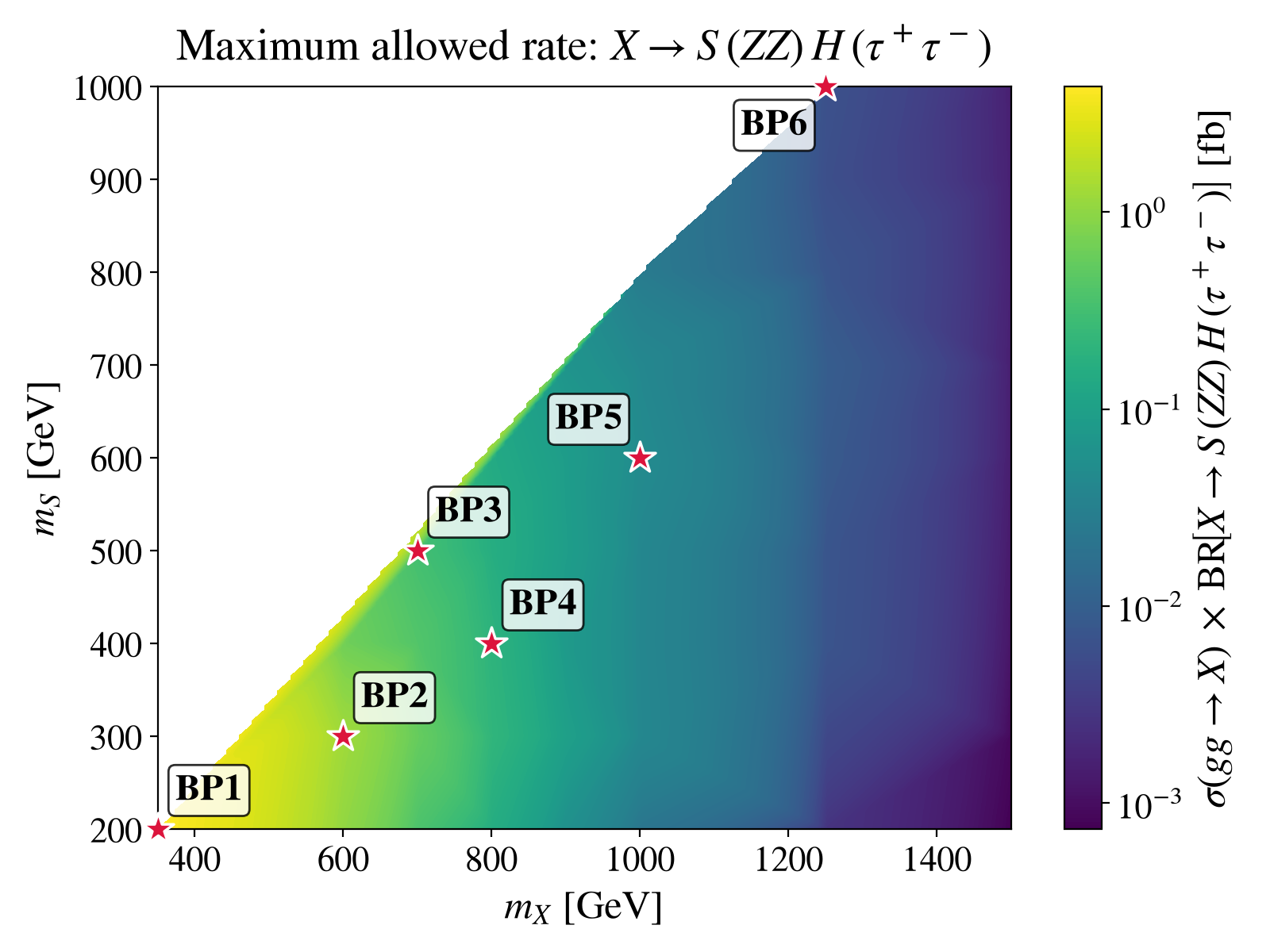}
    \caption{\label{fig:szzhtata} Maximum allowed $\sigma \times$ BR for the $g g \to X\to S\,(ZZ)\,H\,(\tau^+\tau^-)$ channel at $\sqrt{s}=13$ TeV. The benchmark points from \cref{tab:szzhtata} are shown as red stars.}
\end{figure}
\end{center}

\begin{table}[htb!]
    \centering
    \renewcommand{\arraystretch}{1.2}
    \resizebox{\textwidth}{!}{%
    \begin{tabular}{ccccccc}
        \toprule
        \multicolumn{7}{c}{\bf $g g \to X\to S\,(ZZ)\,H\,(\tau^+\tau^-)$} \\
        \midrule
        Parameter & BP1 & BP2 & BP3 & BP4 & BP5 & BP6 \\
        \midrule
        $m_X$ [GeV] & 350 & 600 & 700 & 800 & 1000 & 1250 \\
        $m_S$ [GeV] & 200 & 300 & 500 & 400 & 600 & 1000 \\
        $\theta_{HS}$ & 0.077 & $-0.251$ & 0.138 & $-0.224$ & $-0.260$ & 0.173 \\
        $\theta_{HX}$ & 0.273 & 0.106 & $-0.263$ & 0.177 & 0.160 & $-0.237$ \\
        $\theta_{SX}$ & 0.859 & $-0.719$ & $-0.953$ & $-0.573$ & $-0.741$ & $-0.862$ \\
        $v_S$ [GeV] & 434.6 & 111.6 & 206.9 & 152.5 & 204.7 & 315.6 \\
        $v_X$ [GeV] & 65.6 & 210.1 & 187.6 & 195.6 & 319.5 & 297.4 \\
        \midrule
        $\Gamma_X$ [GeV] & 3.804 & 16.61 & 21.59 & 37.36 & 69.20 & 115.5 \\
        $\Gamma_S$ [GeV] & 0.03234 & 0.1168 & 1.114 & 0.2453 & 0.8316 & 2.071 \\ \hline
        $\kappa_H$ & 0.960 & 0.963 & 0.956 & 0.960 & 0.954 & 0.957 \\
        $\kappa_S$ & $-0.154$ & $-0.119$ & $-0.130$ & $-0.093$ & $-0.086$ & $-0.064$ \\
        $\kappa_X$ & 0.234 & 0.240 & $-0.262$ & 0.264 & 0.287 & $-0.282$ \\ \hline
        $\sigma(gg \to X)$ [fb] & 560.1 & 115.9 & 63.32 & 31.41 & 10.12 & 2.410 \\
        BR($X \to SH$) & 0.475 & 0.555 & 0.314 & 0.373 & 0.271 & 0.138 \\ \hline
        \multirow{3}{*}{BR($S \to$ dominant)}
          & $W^+W^-$: 0.739 & $W^+W^-$: 0.691 & $W^+W^-$: 0.526 & $W^+W^-$: 0.577 & $W^+W^-$: 0.553 & $W^+W^-$: 0.609 \\
          & $ZZ$: 0.257 & $ZZ$: 0.307 & $ZZ$: 0.252 & $ZZ$: 0.269 & $ZZ$: 0.268 & $ZZ$: 0.302 \\
          & $b\bar{b}$: 0.00257 & $gg$: 0.000686 & $t\bar{t}$: 0.195 & $t\bar{t}$: 0.153 & $t\bar{t}$: 0.175 & $t\bar{t}$: 0.0813 \\ \hline
        $\sigma \times \text{BR}_{S\,(ZZ)\,H\,(\tau^+\tau^-)}$ [fb] & 4.330 & 1.251 & 0.3174 & 0.1994 & 0.04665 & 0.006353 \\

        \bottomrule

    \end{tabular}%
    }
    \caption{\label{tab:szzhtata} Parameters for the chosen benchmarks in the $g g \to X\to S\,(ZZ)\,H\,(\tau^+\tau^-)$ channel. Shown are the given input parameters, as well as derived quantities: the widths of the new scalars, the rescaling factors $\kappa_{H,S,X}$, the production cross section for $X$ and total rate for the target process at 13 \TeV. We also display the relevant branching ratios. }
\end{table}
\item{$X\to S\,(W^+W^-)\,H\,(b\,\bar{b})$}

The maximal rates taking current constraints into account are given in \cref{fig:swwhbb}. We exemplarily choose six benchmark points for this process that are  given in \cref{tab:swwhbb}. Rates reach around maximally 115 \fb at 13 \TeV. 

\begin{center}
\begin{figure}[htb!]
    \centering
    \includegraphics[width=0.6\textwidth]{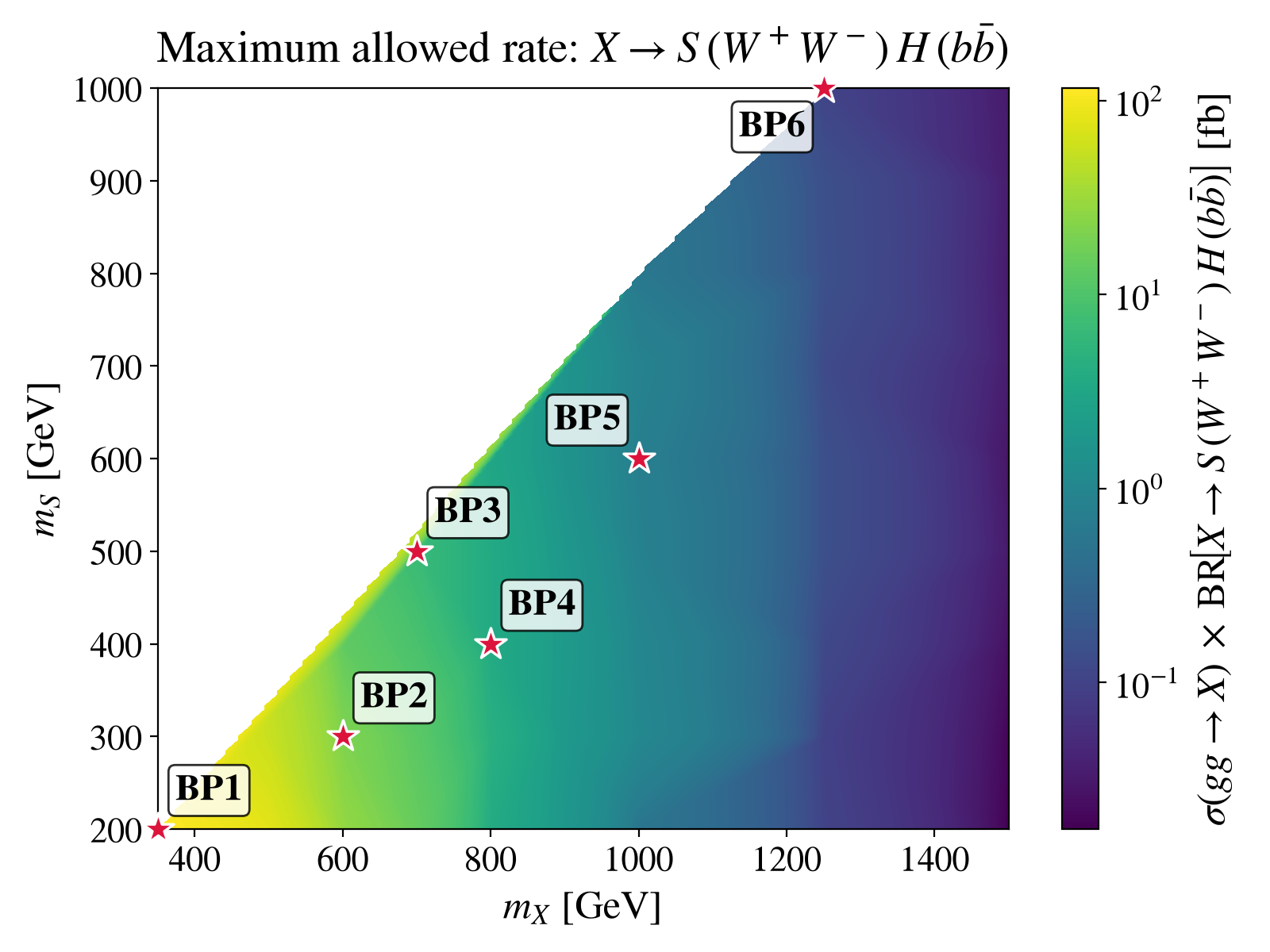}
    \caption{\label{fig:swwhbb} Maximum allowed $\sigma \times$ BR for the $g g \to X\to S\,(W^+\,W^-)\,H\,(b\bar{b})$ channel at $\sqrt{s}=13$ TeV. The benchmark points from \cref{tab:swwhbb} are shown as red stars.}
\end{figure}
\end{center}

\begin{table}[htb!]
    \centering
    \renewcommand{\arraystretch}{1.2}
    \resizebox{\textwidth}{!}{%
    \begin{tabular}{ccccccc}
        \toprule
        \multicolumn{7}{c}{\bf $g g \to X\to S\,(W^+W^-)\,H\,(b\bar{b})$} \\
        \midrule
        Parameter & BP1 & BP2 & BP3 & BP4 & BP5 & BP6 \\
        \midrule
        $m_X$ [GeV] & 350 & 600 & 700 & 800 & 1000 & 1250 \\
        $m_S$ [GeV] & 200 & 300 & 500 & 400 & 600 & 1000 \\
        $\theta_{HS}$ & 0.075 & 0.125 & $-0.245$ & $-0.241$ & 0.151 & 0.161 \\
        $\theta_{HX}$ & 0.273 & $-0.219$ & 0.153 & 0.134 & $-0.266$ & $-0.246$ \\
        $\theta_{SX}$ & 0.862 & $-0.823$ & $-0.747$ & $-0.772$ & $-0.843$ & $-0.854$ \\
        $v_S$ [GeV] & 430.6 & 244.6 & 175.3 & 175.8 & 360.3 & 309.7 \\
        $v_X$ [GeV] & 65.1 & 124.3 & 208.2 & 242.5 & 234.7 & 351.9 \\
        \midrule
        $\Gamma_X$ [GeV] & 3.811 & 13.90 & 23.30 & 32.62 & 64.89 & 111.7 \\
        $\Gamma_S$ [GeV] & 0.03308 & 0.04415 & 0.3840 & 0.1826 & 1.016 & 3.022 \\ \hline
        $\kappa_H$ & 0.960 & 0.968 & 0.959 & 0.963 & 0.954 & 0.957 \\
        $\kappa_S$ & $-0.155$ & $-0.073$ & $-0.077$ & $-0.080$ & $-0.094$ & $-0.076$ \\
        $\kappa_X$ & 0.232 & $-0.238$ & 0.273 & 0.259 & $-0.285$ & $-0.279$ \\ \hline
        $\sigma(gg \to X)$ [fb] & 552.7 & 113.8 & 68.68 & 30.14 & 10.01 & 2.365 \\
        BR($X \to SH$) & 0.480 & 0.457 & 0.305 & 0.347 & 0.235 & 0.124 \\ \hline
        \multirow{3}{*}{BR($S \to$ dominant)}
          & $W^+W^-$: 0.739 & $W^+W^-$: 0.686 & $W^+W^-$: 0.539 & $W^+W^-$: 0.576 & $W^+W^-$: 0.543 & $W^+W^-$: 0.591 \\
          & $ZZ$: 0.257 & $ZZ$: 0.305 & $ZZ$: 0.258 & $ZZ$: 0.268 & $ZZ$: 0.263 & $ZZ$: 0.293 \\
          & $b\bar{b}$: 0.00257 & $HH$: 0.00791 & $t\bar{t}$: 0.199 & $t\bar{t}$: 0.153 & $t\bar{t}$: 0.172 & $t\bar{t}$: 0.0789 \\ \hline
        $\sigma \times \text{BR}_{S\,(W^+W^-)\,H\,(b\bar{b})}$ [fb] & 115.6 & 21.04 & 6.660 & 3.550 & 0.7531 & 0.1024 \\

        \bottomrule

    \end{tabular}%
    }
    \caption{\label{tab:swwhbb} Parameters for the chosen benchmarks in the $g g \to X\to S\,(W^+W^-)\,H\,(b\bar{b})$ channel. Shown are the given input parameters, as well as derived quantities: the widths of the new scalars, the rescaling factors $\kappa_{H,S,X}$, the production cross section for $X$ and total rate for the target  process at 13 TeV. We also display the relevant branching ratios.}
\end{table}

\clearpage
\item{$X\to S\,(ZZ)\,H\,(b\,\bar{b})$}

The maximal rates taking current constraints into account are given in \cref{fig:szzhbb}. We exemplarily choose six benchmark points for this process that are  given in \cref{tab:szzhbb}. Rates reach around maximally 44 \fb at 13 \TeV.

\begin{center}
\begin{figure}[htb!]
    \centering
    \includegraphics[width=0.6\textwidth]{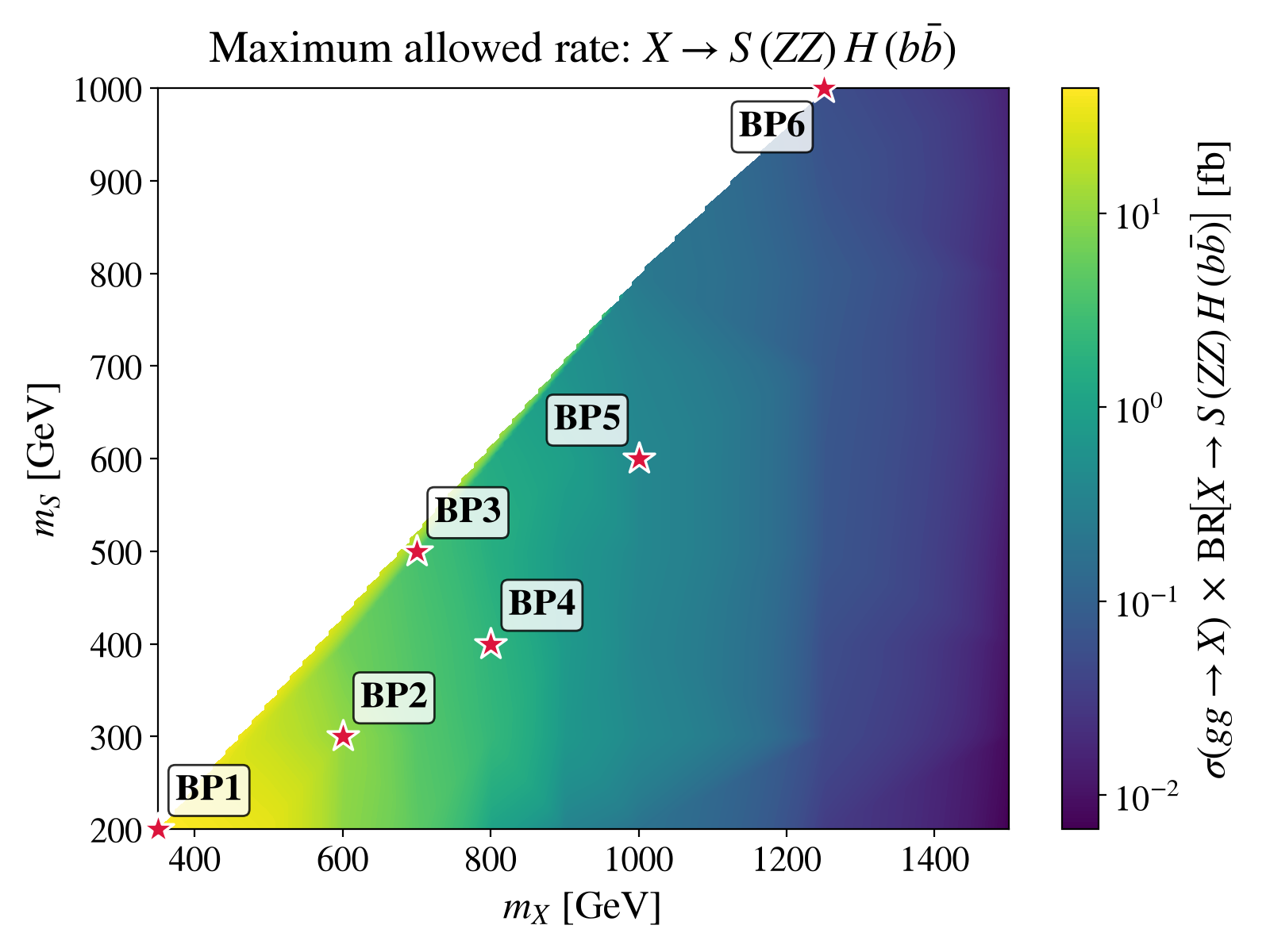}
    \caption{\label{fig:szzhbb} Maximum allowed $\sigma \times$ BR for the $g g \to X\to S\,(ZZ)\,H\,(b\bar{b})$ channel at $\sqrt{s}=13$ TeV. The benchmark points from \cref{tab:szzhbb} are shown as red stars.}
\end{figure}
\end{center}

\vspace{-0.5cm}
    
\begin{table}[htb!]
    \centering
    \renewcommand{\arraystretch}{1.2}
    \resizebox{\textwidth}{!}{%
    \begin{tabular}{ccccccc}
        \toprule
        \multicolumn{7}{c}{\bf $g g \to X\to S\,(ZZ)\,H\,(b\bar{b})$} \\
        \midrule
        Parameter & BP1 & BP2 & BP3 & BP4 & BP5 & BP6 \\
        \midrule
        $m_X$ [GeV] & 350 & 600 & 700 & 800 & 1000 & 1250 \\
        $m_S$ [GeV] & 200 & 300 & 500 & 400 & 600 & 1000 \\
        $\theta_{HS}$ & $-0.261$ & 0.107 & $-0.256$ & $-0.266$ & 0.175 & 0.151 \\
        $\theta_{HX}$ & $-0.025$ & $-0.242$ & 0.129 & 0.167 & $-0.229$ & $-0.252$ \\
        $\theta_{SX}$ & $-0.923$ & $-0.810$ & $-0.838$ & $-0.746$ & $-0.895$ & $-0.800$ \\
        $v_S$ [GeV] & 73.3 & 258.5 & 179.7 & 161.7 & 278.3 & 337.3 \\
        $v_X$ [GeV] & 744.9 & 120.0 & 178.6 & 336.9 & 206.0 & 308.2 \\
        \midrule
        $\Gamma_X$ [GeV] & 2.423 & 14.85 & 23.01 & 40.84 & 65.27 & 111.7 \\
        $\Gamma_S$ [GeV] & 0.04206 & 0.08026 & 0.3780 & 0.2020 & 0.4806 & 2.726 \\ \hline
        $\kappa_H$ & 0.966 & 0.965 & 0.959 & 0.951 & 0.959 & 0.957 \\
        $\kappa_S$ & $-0.175$ & $-0.099$ & $-0.077$ & $-0.084$ & $-0.065$ & $-0.072$ \\
        $\kappa_X$ & 0.192 & $-0.242$ & 0.272 & 0.296 & $-0.276$ & $-0.280$ \\ \hline
        $\sigma(gg \to X)$ [fb] & 376.4 & 117.0 & 68.13 & 39.38 & 9.361 & 2.384 \\
        BR($X \to SH$) & 0.773 & 0.495 & 0.317 & 0.330 & 0.266 & 0.132 \\ \hline
        \multirow{3}{*}{BR($S \to$ dominant)}
          & $W^+W^-$: 0.739 & $W^+W^-$: 0.691 & $W^+W^-$: 0.540 & $W^+W^-$: 0.571 & $W^+W^-$: 0.554 & $W^+W^-$: 0.598 \\
          & $ZZ$: 0.257 & $ZZ$: 0.307 & $ZZ$: 0.259 & $ZZ$: 0.266 & $ZZ$: 0.269 & $ZZ$: 0.296 \\
          & $b\bar{b}$: 0.00257 & $gg$: 0.000686 & $t\bar{t}$: 0.200 & $t\bar{t}$: 0.152 & $t\bar{t}$: 0.176 & $t\bar{t}$: 0.0798 \\ \hline
        $\sigma \times \text{BR}_{S\,(ZZ)\,H\,(b\bar{b})}$ [fb] & 44.05 & 10.49 & 3.295 & 2.041 & 0.3946 & 0.05499 \\

        \bottomrule

    \end{tabular}%
    }
    \caption{\label{tab:szzhbb} Parameters for the chosen benchmarks in the $g g \to X\to S\,(ZZ)\,H\,(b\bar{b})$ channel. Shown are the given input parameters, as well as derived quantities: the widths of the new scalars, the rescaling factors $\kappa_{H,S,X}$, the production cross section for $X$ and total rate for the target process at 13 TeV. We also display the relevant branching ratios.}
\end{table}
\clearpage
\item{$X\to S\,(t\bar{t})\,H\,(b\,\bar{b})$}

The maximal rates taking current constraints into account are given in \cref{fig:stthbb}. We exemplarily choose six benchmark points for this process that are  given in \cref{tab:stthbb}. Rates reach around maximally 3.5 \fb at 13 \TeV. {The benchmark mass combinations of BP1 and BP2 differ for this channel compared to the previous four. $m_S = 300$ GeV in BP1 allows the off-shell $S \to t\bar{t}^*$ decay to be effective enough to offer a $\sigma \times BR \simeq 0.005$ fb, providing $\sim 15$ events at the HL-LHC. BP2 on the other hand provides the maximal rate, as $m_S = 400$ GeV opens up the on-shell $S \to t\bar{t}$ decay.}

\vspace{1cm}

\begin{center}
\begin{figure}[htb!]
    \centering
    \includegraphics[width=0.6\textwidth]{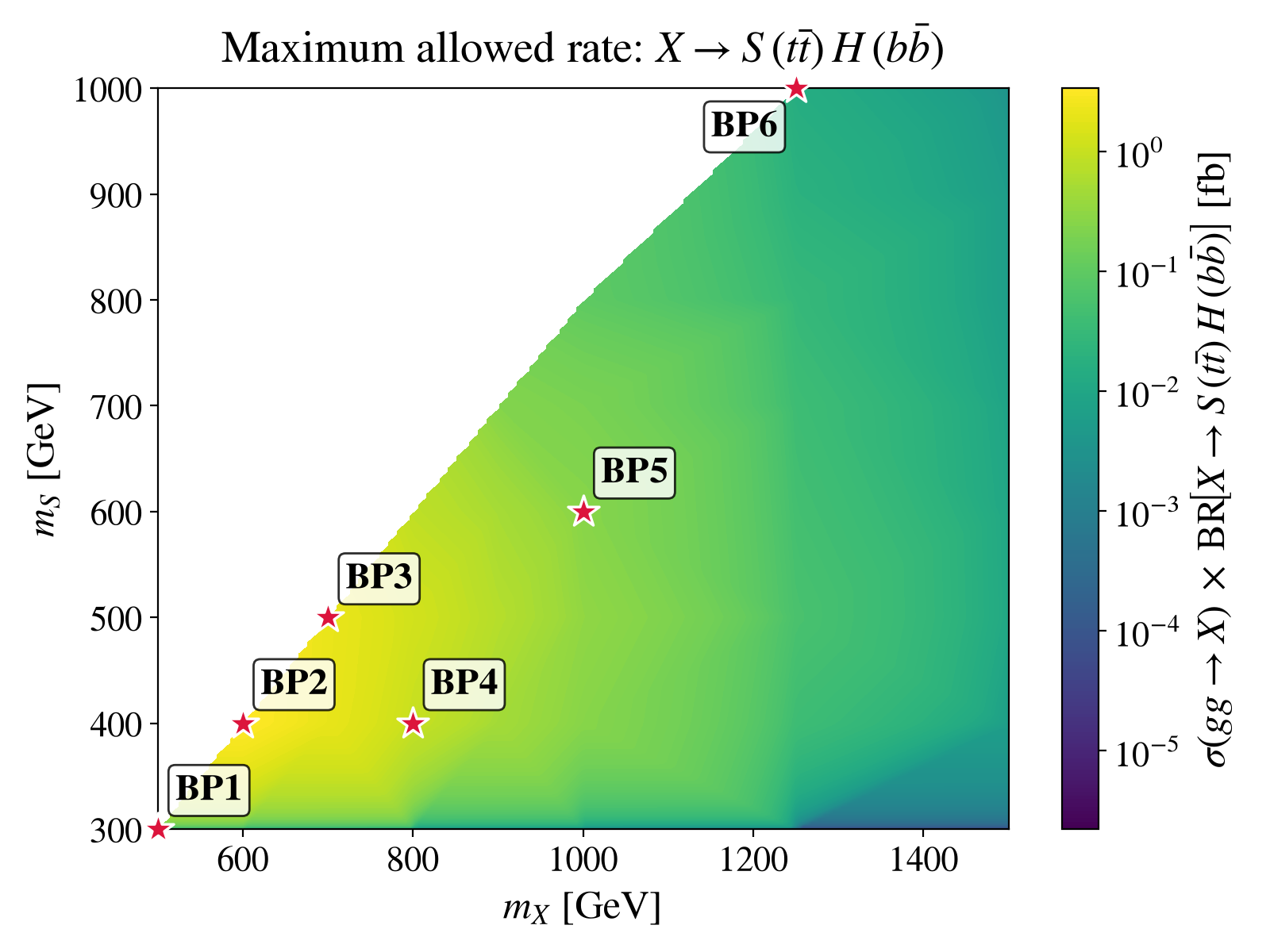}
    \caption{\label{fig:stthbb} Maximum allowed $\sigma \times$ BR for the $g g \to X\to S\,(t\bar{t})\,H\,(b\bar{b})$ channel at $\sqrt{s}=13$ TeV. The benchmark points from \cref{tab:stthbb} are shown as red stars.}
\end{figure}
\end{center}

\begin{table}[htb!]
    \centering
    \renewcommand{\arraystretch}{1.2}
    \resizebox{\textwidth}{!}{%
    \begin{tabular}{ccccccc}
        \toprule
        \multicolumn{7}{c}{\bf $g g \to X\to S\,(t\bar{t})\,H\,(b\bar{b})$} \\
        \midrule
        Parameter & BP1 & BP2 & BP3 & BP4 & BP5 & BP6 \\
        \midrule
        $m_X$ [GeV] & 500 & 600 & 700 & 800 & 1000 & 1250 \\
        $m_S$ [GeV] & 300 & 400 & 500 & 400 & 600 & 1000 \\
        $\theta_{HS}$ & $-0.263$ & -0.237 & 0.144 & $-0.259$ & $-0.234$ & 0.152 \\
        $\theta_{HX}$ & 0.101 & 0.090 & $-0.250$ & 0.130 & 0.172 & $-0.251$ \\
        $\theta_{SX}$ & $-0.657$ & $-0.758$ & $-0.775$ & $-0.901$ & $-0.714$ & $-0.877$ \\
        $v_S$ [GeV] & 118.9 & 145.3 & 255.6 & 184.3 & 193.4 & 307.3 \\
        $v_X$ [GeV] & 586.6 & 271.4 & 188.3 & 221.4 & 333.5 & 322.3 \\
        \midrule
        $\Gamma_X$ [GeV] & 7.480 & 10.86 & 21.85 & 35.55 & 65.21 & 108.7 \\
        $\Gamma_S$ [GeV] & 0.1783 & 0.3543 & 0.3013 & 0.1062 & 0.4897 & 4.496 \\ \hline
        $\kappa_H$ & 0.961 & 0.968 & 0.959 & 0.958 & 0.958 & 0.958 \\
        $\kappa_S$ & $-0.146$ & $-0.110$ & $-0.069$ & $-0.061$ & $-0.066$ & $-0.092$ \\
        $\kappa_X$ & 0.236 & 0.225 & $-0.275$ & 0.279 & 0.278 & $-0.273$ \\ \hline
        $\sigma(gg \to X)$ [fb] & 252.1 & 101.2 & 70.04 & 34.95 & 9.509 & 2.271 \\
        BR($X \to SH$) & 0.463 & 0.390 & 0.258 & 0.319 & 0.261 & 0.142 \\ \hline
        \multirow{3}{*}{BR($S \to$ dominant)}
          & $W^+W^-$: 0.681 & $W^+W^-$: 0.558 & $W^+W^-$: 0.540 & $W^+W^-$: 0.566 & $W^+W^-$: 0.554 & $W^+W^-$: 0.581 \\
          & $ZZ$: 0.303 & $ZZ$: 0.260 & $ZZ$: 0.258 & $ZZ$: 0.264 & $ZZ$: 0.269 & $ZZ$: 0.288 \\
          & $HH$: 0.0148 & $t\bar{t}$: 0.148 & $t\bar{t}$: 0.199 & $t\bar{t}$: 0.150 & $t\bar{t}$: 0.176 & $t\bar{t}$: 0.0776 \\ \hline
        $\sigma \times \text{BR}_{S\,(t\bar{t})\,H\,(b\bar{b})}$ [fb] & 0.004758 & 3.442 & 2.125 & 0.9868 & 0.2569 & 0.01476 \\

        \bottomrule

    \end{tabular}%
    }
    \caption{
  \label{tab:stthbb} Parameters for the chosen benchmarks in the $g g \to X\to S\,(t\bar{t})\,H\,(b\bar{b})$ channel. Shown are the given input parameters, as well as derived quantities: the widths of the new scalars, the rescaling factors $\kappa_{H,S,X}$, the production cross section for $X$ and total rate for the target process at 13 \TeV. We also display the relevant branching ratios.  }
\end{table}


\clearpage
\item{$X\to S\,(HH)\,H$}


This channel is peculiar, in the sense that we have a di-scalar production in TRSM that eventually leads to a tri-Higgs production. This channel is exclusively for mass combinations that keep both $X \to SH$ and $S \to HH$ modes on-shell. The maximal rates taking current constraints into account are given in \cref{fig:shhh}. We exemplarily choose six benchmark points for this process that are  given in \cref{tab:shhh}. Rates reach around maximally 97 \fb at 13 \TeV. The corresponding $6b$ final state rates can be evaluated just by multiplying with the corresponding $({\rm BR}[H\to b\bar{b}])^3$. The benchmark mass combinations are kept the same as the $X\to S\,(t\bar{t})\,H\,(b\,\bar{b})$ channel. 

\begin{figure}[htb!]
    \centering
    \includegraphics[width=0.6\textwidth]{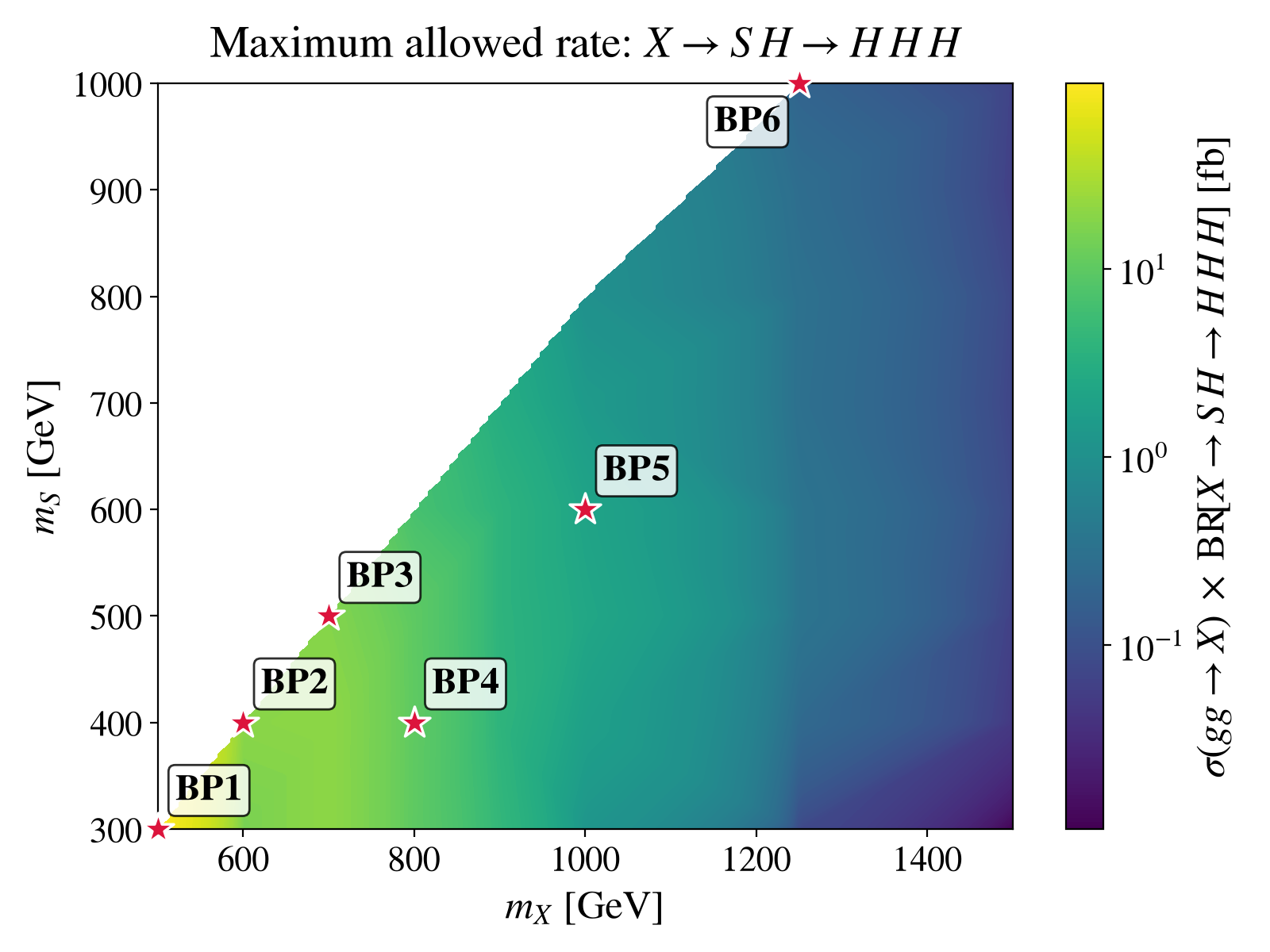}
    \caption{Maximum allowed $\sigma\times\mathrm{BR}$ for the on-shell
    $gg\to X\to S\,H\to HHH$ cascade at $\sqrt{s}=13$ TeV. The six custom
    benchmark points are shown as red stars.}
    \label{fig:shhh}
\end{figure}

\begin{table}[htb!]
    \centering
    \renewcommand{\arraystretch}{1.2}
    \resizebox{\textwidth}{!}{%
    \begin{tabular}{ccccccc}
        \toprule
        \multicolumn{7}{c}{\bf $gg\to X\to S\,H\to HHH$} \\
        \midrule
        Parameter & BP1 & BP2 & BP3 & BP4 & BP5 & BP6 \\
        \midrule
        $m_X$ [GeV] & 500 & 600 & 700 & 800 & 1000 & 1250 \\
        $m_S$ [GeV] & 300 & 400 & 500 & 400 & 600 & 1000 \\
        $\theta_{HS}$ & $-0.165$ & $0.125$ & $0.193$ & $-0.207$ & $0.221$ & $0.199$ \\
        $\theta_{HX}$ & $0.154$ & $-0.140$ & $-0.186$ & $0.175$ & $-0.210$ & $-0.167$ \\
        $\theta_{SX}$ & $-0.826$ & $-0.760$ & $-0.813$ & $-0.849$ & $-0.836$ & $-0.882$ \\
        $v_S$ [GeV] & 139.6 & 210.8 & 163.5 & 175.3 & 265.5 & 327.3 \\
        $v_X$ [GeV] & 134.9 & 160.9 & 200.8 & 195.8 & 250.6 & 329.9 \\
        \midrule
        $\Gamma_X$ [GeV] & 7.282 & 7.125 & 22.46 & 34.95 & 71.97 & 95.22 \\
        $\Gamma_S$ [GeV] & 0.01787 & 0.01024 & 0.1019 & 0.04342 & 0.1236 & 0.1913 \\ \hline
        $\kappa_H$ & 0.975 & 0.982 & 0.965 & 0.964 & 0.954 & 0.967 \\
        $\kappa_S$ & $2.6\times\,10^{-4}$ & $-0.005$ & $10^{-5}$ & $-0.008$ & $-0.004$ & $-0.001$ \\
        $\kappa_X$ & 0.223 & $-0.186$ & $-0.264$ & 0.267 & $-0.299$ & $-0.256$ \\ \hline
        $\sigma(gg\to X)$ [fb] & 226.5 & 69.61 & 64.29 & 31.96 & 10.99 & 1.994 \\
        BR($X\to SH$) & 0.427 & 0.294 & 0.274 & 0.328 & 0.195 & 0.0954 \\ \hline
        \multirow{3}{*}{BR($S\to$ dominant)}
          & $HH$: 1.000 & $HH$: 0.931 & $HH$: 1.000 & $HH$: 0.961 & $HH$: 0.986 & $HH$: 0.999 \\
          & $W^+W^-$: $2.1\!\times\!10^{-5}$ & $W^+W^-$: 0.04 & $W^+W^-$: $3.4\!\times\!10^{-8}$ & $W^+W^-$: 0.022 & $W^+W^-$: 0.008 & $W^+W^-$: 0.0007 \\
          & $ZZ$: $9.3\!\times\!10^{-6}$ & $ZZ$: 0.019 & $ZZ$: $1.6\!\times\!10^{-8}$ & $ZZ$: 0.01 & $ZZ$: 0.004 & $ZZ$: 0.0003 \\ \hline
        $\sigma_{\mathrm{SHHH}}$ [fb] & 96.75 & 19.07 & 17.63 & 10.06 & 2.115 & 0.1899 \\
        \bottomrule
    \end{tabular}%
    }
    \caption{Parameters for the six custom benchmarks in the on-shell
    $gg\to X\to S\,H\to HHH$ channel. Shown are the given input parameters, as well as derived quantities: the widths of the new scalars, the rescaling factors $\kappa_{H,S,X}$, the production cross section for $X$ and total rate for the target process at 13 \TeV. We also display relevant branching ratios.}
    \label{tab:shhh}
\end{table}

\end{itemize}

These points were also run through a recast presented in \cite{Procter:2026rlk} using the ATLAS search presented in \cite{ATLAS:2024xcs}. We found that none of the above benchmark points are currently excluded by that search\footnote{We thank K. Rolbiecki for a quick cross-check.}.



\clearpage

\section{Benchmark Points for the Composite 2HDM}
\label{sec:composite2hdm-benchmarks}
\textit{Authors: S. De Curtis, L. Delle Rose, A. Dey, F. Egle, S. Moretti and M. M{\"u}hlleitner \s}

\noindent
The setup adopted here follows the published di-Higgs analysis of Ref.~\cite{DeCurtis:2023pus}. 
The parameter space is explored by varying the compositeness scale, the strong-sector gauge coupling
and the fermion-sector mixings and Yukawa couplings. The ranges used in Ref.~\cite{DeCurtis:2023pus} are collected in
Tab.~\ref{tab:comp2hdm-scan}. The mass parameter $M_\Psi^{IJ}$ is fixed by the one-loop finiteness conditions and is not an independent scan input.
The heavy scalar masses $m_H$, $m_A$ and $m_{H^\pm}$, the CP-even mixing angle, the trilinear Higgs
couplings and the couplings to fermions and gauge bosons are subsequently obtained from the strong
sector.

\begin{table}[htbp]
\centering
\begin{tabular}{lll}
\hline
Parameter & Range & Comment\\
\hline
$f$ & $700\ldots3000$~GeV & compositeness scale\\
$g_\rho$ & $2\ldots10$ & strong-sector gauge coupling\\
$\Delta_L^I,\Delta_R^I$ & $(-10\ldots10)f$ & $I=1,2$\\
$Y_1^{IJ},Y_2^{IJ}$ & $(-10\ldots10)f$ & $I,J=1,2$\\
\hline
\end{tabular}
\caption{Scan ranges of the fundamental Composite 2HDM parameters used in Ref.~\cite{DeCurtis:2023pus}.}
\label{tab:comp2hdm-scan}
\end{table}

\subsection{Constraints and Di-Higgs Classification}

The scalar potential is required to reproduce the electroweak (EW) vacuum as the global minimum and to
satisfy perturbativity, implemented through $|\lambda_i|<\sqrt{4\pi}$. The two tadpole
conditions are imposed together with the measured electroweak VEV, top-quark mass and the mass of
the SM-like Higgs boson $h$. Electroweak precision constraints are applied as described in Ref.~\cite{DeCurtis:2018zvh}.
Compatibility with direct searches for additional Higgs bosons and with the measured properties of
the 125~GeV state is checked with the tools \texttt{HiggsBounds} 5.10 \cite{Bechtle:2020pkv} and \texttt{HiggsSignals} 2.6 \cite{Bechtle:2020uwn}. Higgs coupling measurements imply,
within the scan, a lower compositeness scale of about $f\simeq750$~GeV. In addition, the benchmark point (BP) 
selection requires all eight charge-$2/3$ top partners to satisfy $m_{T_i}\geq1.3$~TeV. {Constraints from the heavy flavour sector (see section 6.3 of \cite{DeCurtis:2018zvh}), in the aligned setup of 
the region of interest, can be circumvented by a suitable choice of the degree of compositeness of the top and bottom quarks for any value of the 
charged Higgs mass (see also \cite{DeCurtis:2018iqd,DeCurtis:2019jwg,DeCurtis:2023ucs}).}\s

For the application of di-Higgs limits, Ref.~\cite{DeCurtis:2023pus} defines a point as non-resonant when the
narrow-width estimate of heavy-Higgs production contributes less than 10\% of the inclusive
SM-like Higgs-pair rate,
\begin{equation}
 \frac{\sigma(gg\to H)\,\mathrm{BR}(H\to hh)}{\sigma(gg\to hh)}<0.1.
\end{equation}
Whenever $m_H>2m_h$, resonant search limits are also applied, provided
$\Gamma_H/m_H\lesssim 5\%$, so as to remain within the narrow-width regime used by the experimental
analyses. The single-Higgs production rate entering this test is calculated with \texttt{HIGLU} (version 4.50) and the
$H\to hh$ branching ratio with an implementation of \texttt{HDECAY} (version 6.6.1). Higgs-pair production is
computed with a modified \texttt{HPAIR} (version 2.0) implementation including the SM top, the heavy top partners and the
quartic two-Higgs--two-fermion interactions. The published study evaluates the single-Higgs
constraints at 13~TeV and the di-Higgs signal at 14~TeV, using MMHT2014lo68cl PDFs and
$\mu_R=\mu_F=m_{hh}/2$ \cite{DeCurtis:2023pus}. 

\subsection{Di-Higgs Phenomenology and Benchmark Points}

The Composite 2HDM contains several effects that are absent in an elementary 2HDM. Besides modified
$hhh$, $Hhh$ and top-Yukawa couplings, the loop amplitude receives contributions from heavy top
partners and from quartic $hh\bar T_iT_j$ interactions. These contributions can interfere either
constructively or destructively with the ordinary top-quark triangle and box diagrams and decouple
as the scale $f$ is increased. In the non-resonant sample of Ref.~\cite{DeCurtis:2023pus}, the inclusive cross section
at small $f$ ranges approximately from $0.5$ to $2.3$ times the SM prediction. Resonant production
can yield much larger enhancements: values above $30$ times the SM rate occur before the resonance
constraints are applied, whereas the largest allowed rates found in the scan are around ten times
the SM value. For sufficiently heavy $H$, decays involving top partners can open and make the heavy
scalar broad, with $\Gamma_H/m_H$ reaching values of order 40\% in the full allowed sample \cite{DeCurtis:2023pus}. \s

Four representative BPs with cross sections affording sensitivity at the HL-LHC (see Tab.~\ref{tab:comp2hdm-bp-xsec}) 
were selected in Ref.~\cite{DeCurtis:2023pus} to illustrate characteristic
features of the $m_{hh}$ and $p_T$ distributions. Their fundamental inputs are given in
Tabs.~\ref{tab:comp2hdm-bp1} and \ref{tab:comp2hdm-bp2}. BP1 is a non-resonant example with
$m_H\simeq2.98$~TeV in which a destructive quartic-coupling contribution is largely compensated by
constructive heavy-top-partner effects, {with a threshold near $2m_{T_8}\simeq2.6$~TeV (the thresholds corresponding to the other heavy-top partners are not visible because of their heavier masses and larger widths).} BP2 illustrates
a sizable quartic interaction that changes the shape already close to the $hh$ threshold, while
heavy top partners enhance the high-invariant-mass tail. BP3 exhibits a clear heavy-Higgs resonance
around $m_H\simeq1.2$~TeV together with a top-partner threshold near $2.7$~TeV, despite an inclusive
rate of order the SM value. BP4 provides a second resonant example for which both the invariant-mass
and transverse-momentum distributions show sizable interference distortions. A summary of the resulting Higgs masses and widths is also listed in Tab.~\ref{tab:comp2hdm-bp-xsec}.

\begin{table}[h]
\centering
\begin{tabular}{ccccc}
\hline
BP & $m_H$ [GeV] & $\Gamma_H/m_H$ & $\sigma_{\rm tot}/\sigma_{\rm SM}$ & $\sigma^{\rm LO}(pp\to hh)$ [fb]\\
\hline
1 & 2981 & 23.71\% & 1.08 & 21.56\\
2 & 2661 & 18.83\% & 2.34 & 46.71\\
3 & 1182 & 5.42\%  & 1.50 & 29.94\\
4 & 1476 & 3.25\%  & 1.31 & 26.15\\
\hline
\end{tabular}
\caption{Heavy Higgs properties (mass and widths) and inclusive LO di-Higgs rates for the four BPs. The last column follows from
the LO SM reference value $19.96$~fb used in Ref.~\cite{DeCurtis:2023pus}. Cross sections are calculated at $\sqrt{s}=14$ TeV.}
\label{tab:comp2hdm-bp-xsec}
\end{table}

\begin{table}[h]
\centering
\begin{tabular}{c c c c c}
\hline
BP & $f$ [GeV] & $g_\rho$ & $\Delta_L^T$ [GeV] & $\Delta_R^T$ [GeV]\\
\hline
1 & 1139.21 & 7.02515 & $(649.392,\,-1787.90)$ & $(-7244.85,\,4633.51)$\\
2 & 821.740 & 7.87477 & $(5172.74,\,-3835.24)$ & $(-2850.80,\,-759.562)$\\
3 & 795.639 & 6.75230 & $(-168.309,\,1137.24)$ & $(-2548.98,\,-2181.22)$\\
4 & 750.293 & 8.62890 & $(-1007.88,\,-1351.26)$ & $(1844.02,\,1713.76)$\\
\hline
\end{tabular}
\caption{Compositeness scale, strong coupling and elementary--composite mixing parameters for the four BPs of Ref.~\cite{DeCurtis:2023pus}.}
\label{tab:comp2hdm-bp1}
\end{table}

\begin{table}[htbp]
\centering
\begin{tabular}{c c c}
\hline
BP & $Y_1$ [GeV] & $Y_2$ [GeV]\\
\hline
1 & $\begin{pmatrix}-406.903&421.383\\-910.863&-1651.99\end{pmatrix}$ &
    $\begin{pmatrix}3996.82&2846.41\\2265.86&518.944\end{pmatrix}$\\[5pt]
2 & $\begin{pmatrix}3194.11&2467.64\\2748.76&1489.54\end{pmatrix}$ &
    $\begin{pmatrix}457.272&-1135.19\\5946.70&-3126.30\end{pmatrix}$\\[5pt]
3 & $\begin{pmatrix}-1808.81&-695.861\\3507.50&-320.533\end{pmatrix}$ &
    $\begin{pmatrix}4348.75&399.558\\-4182.72&-1915.42\end{pmatrix}$\\[5pt]
4 & $\begin{pmatrix}709.119&-884.948\\-5689.43&3420.92\end{pmatrix}$ &
    $\begin{pmatrix}2833.62&-2811.59\\5092.76&3134.50\end{pmatrix}$\\
\hline
\end{tabular}
\caption{Heavy-fermion Yukawa matrices for the four BPs of Ref.~\cite{DeCurtis:2023pus}.}
\label{tab:comp2hdm-bp2}
\end{table}

\begin{figure}[!t]
    \centering
    \includegraphics[width=0.43\textwidth]{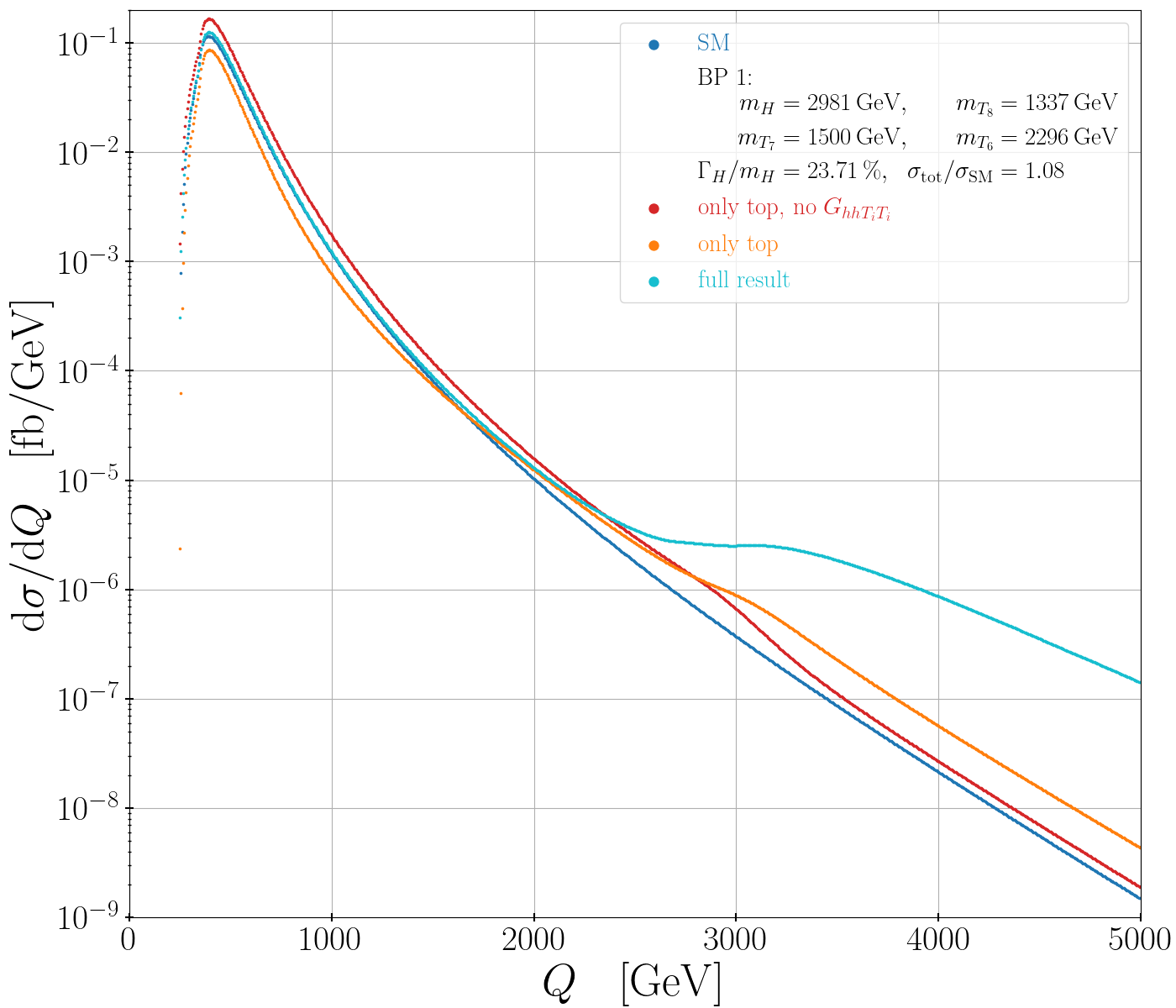}
    \includegraphics[width=0.43\textwidth]{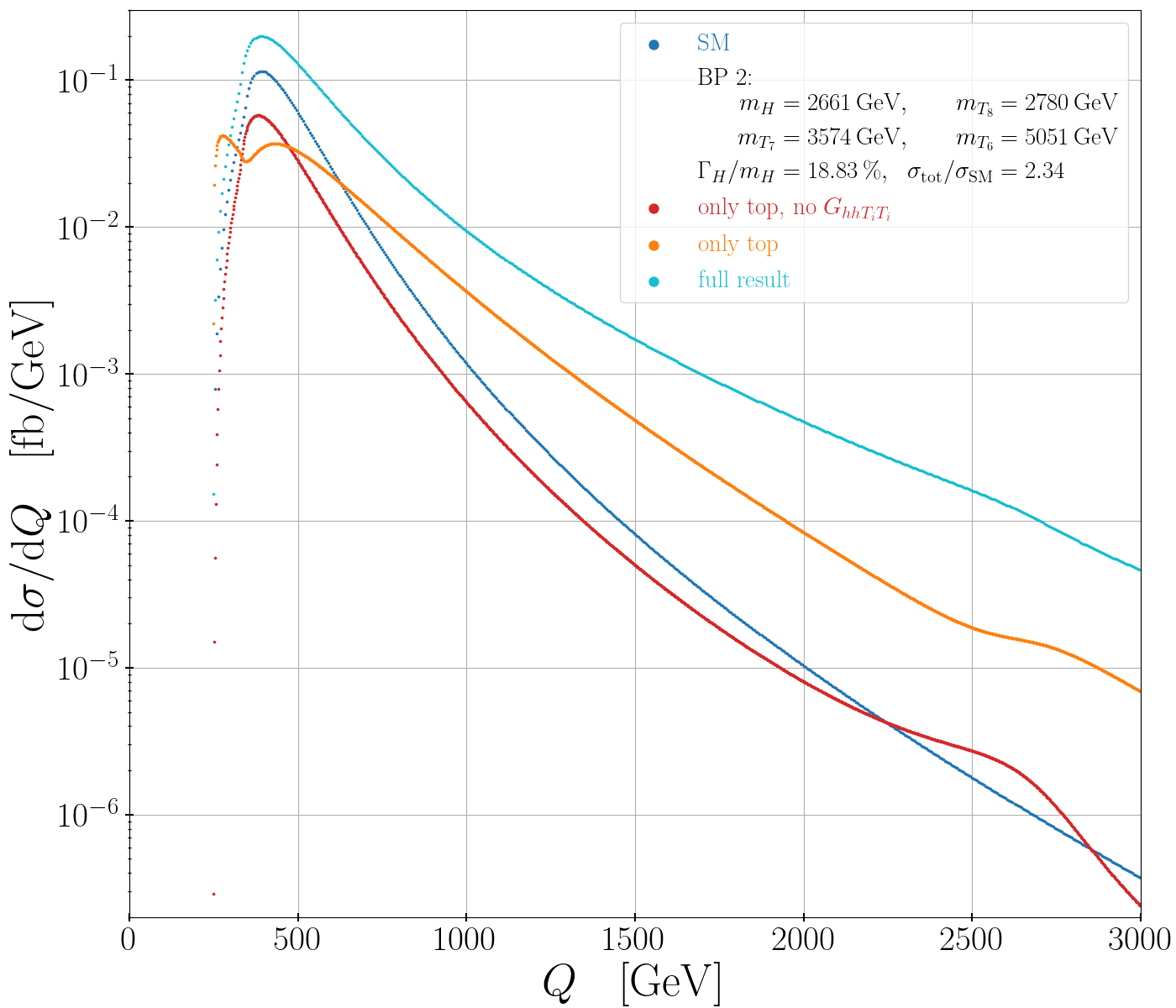}
    \caption{Invariant mass distribution for BP1 (left) and BP2 (right). Blue: SM result; light blue: full Composite 2HDM result; orange: Composite 2HDM including only top loops; red: Composite 2HDM with only top loops and no quartic 2-Higgs-2-fermion coupling. We also indicate the heavy Higgs mass and total width to mass ratio and the masses of the three lightest heavy top quarks, as well as the ratio of the total inclusive Composite 2HDM cross section to the SM value.}
    \label{fig:Composite-2HDM-non-resonant}
\end{figure}

\begin{figure}[!h]
    \centering
    \includegraphics[width=0.43\textwidth]{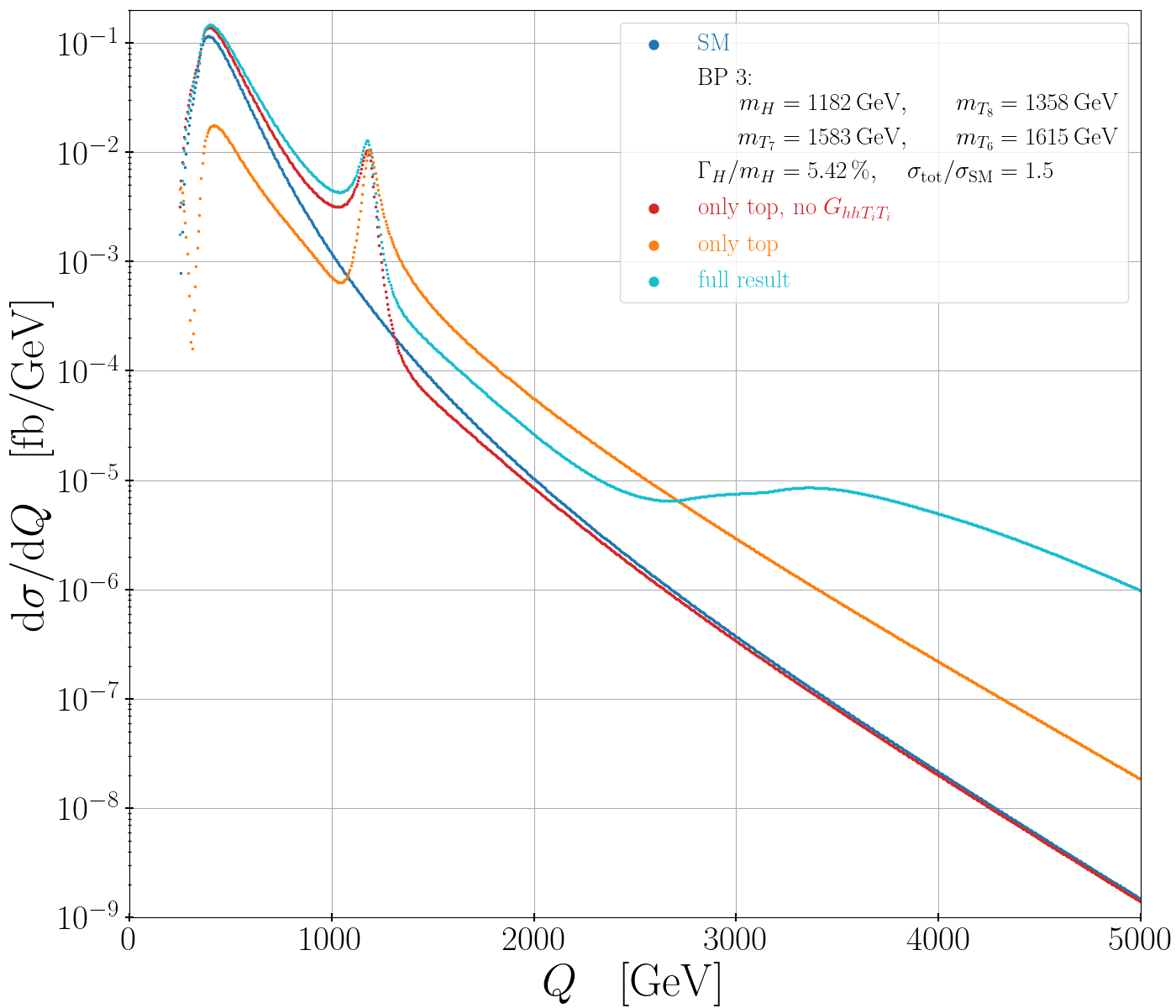}
    \includegraphics[width=0.43\textwidth]{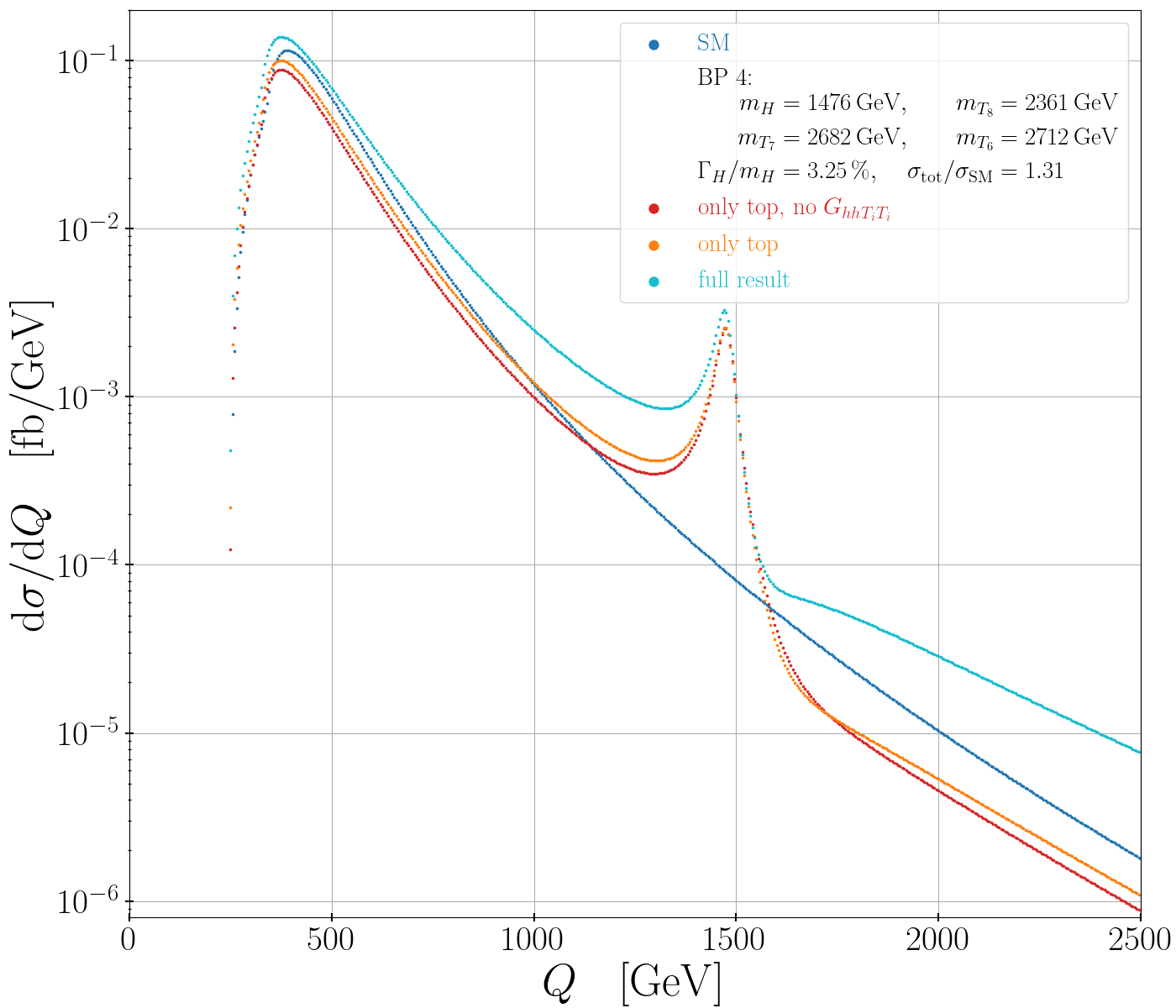}
    \caption{Invariant mass distribution for BP3 (left) and BP4 (right). Same as in the previous Fig.~\ref{fig:Composite-2HDM-non-resonant} regarding color codes and legends.}
    \label{fig:Composite-2HDM-resonant}    
\end{figure}

The invariant mass distributions (at the di-Higgs level) for BP1 and BP2 (non-resonant cases)
as well as for BP3 and BP4 (resonant cases)  are presented in Figs.~\ref{fig:Composite-2HDM-non-resonant} and \ref{fig:Composite-2HDM-resonant}, respectively (from Ref.~\cite{DeCurtis:2023pus}).

\clearpage
\section{Benchmarks for Exotic Higgs-to-Higgs Decays \label{sec:exoticbenchmarks}} 
\textit{Authors:  S. Moretti, S. Semlali, C. Shepherd-Themistocleous\s}

Exotic decays of the observed Higgs boson provide a complementary way
to search for physics beyond the Standard Model and to probe the
structure of an extended Higgs sector. In particular, the decay $H \to hh$, where ($H$) denotes the SM-like Higgs boson and ($h$) an additional light CP-even scalar, is sensitive to the trilinear coupling $\lambda_{Hhh}$ and can provide access to light scalar states that may be difficult to probe directly.
\subsection{Type-I 2HDM}
Within the Type-I 2HDM, we investigated the process
$gg\to H_{H} \to hh$, with the SM-like Higgs boson $H$ produced via
gluon-gluon fusion. The sensitivity to this process was studied in
the $b\bar b\tau^+\tau^-$~\cite{Arhrib:2023apw} and
$b\bar b\gamma\gamma$~\cite{Arhrib:2024hed} final states. We focused on scenarios with a light CP-even scalar satisfying
$m_h<m_{H_{125}}/2$, {with its decay branching ratios calculated taking into account the modified Higgs couplings within the Type-I 2HDM.} The two channels are complementary: $b\bar b\tau^+\tau^-$ benefits from the relatively large fermionic
branching fractions of the light scalar, while
$b\bar b\gamma\gamma$ provides a cleaner experimental signature and
good invariant-mass discrimination. A common challenge in this
low-mass regime is that the decay products can be relatively soft,
making the sensitivity dependent on trigger thresholds and object
reconstruction efficiencies. Dedicated selections can nevertheless
provide sensitivity to this scenario at Run 3 and, more extensively,
at the HL-LHC. The benchmark points used in these studies are summarized below.

\begin{itemize}
    \item[\textbullet] $H \to hh\to b\bar b\gamma\gamma$
\end{itemize}
The $b\bar b\gamma\gamma$ channel was investigated through a dedicated
Monte Carlo analysis. The main SM background processes are $t\bar{t}H$, $ZH$, $b\bar{b}H$, followed by $ H \to \gamma \gamma$. The large contamination from the irreducible background, $pp \to  b\bar{b}\gamma\gamma$, has also been considered. \s

The event selection requires two photons and two $b$-tagged jets and
exploits the characteristic resonant structure of the signal. Since
the two light scalars have the same mass, the $b\bar b$ and
$\gamma\gamma$ systems are expected to reconstruct around a common
mass, $m_{b\bar b}\simeq m_{\gamma\gamma}\simeq m_h$. Events are
therefore selected by requiring
\begin{equation}
m_{b\bar b}<62.5~{\rm GeV}, \qquad
m_{\gamma\gamma}<62.5~{\rm GeV}, \qquad
\Delta m_h =
\frac{|m_{b\bar b}-m_{\gamma\gamma}|}{m_{\gamma\gamma}}<0.25,
\end{equation}
together with $m_{b\bar b\gamma\gamma}<150$~GeV. Additional
requirements on the angular separation of the two $b$-jets,
$\Delta\phi_{b\bar b}/\pi<0.6$ and $\Delta R_{b\bar b}<2.0$, further
suppress the background. These selections take advantage of the
well-defined mass scales of the signal, while the continuum
background is distributed over a broader kinematic region. \s

Six benchmark points were selected, covering
$m_h=20$--$44$~GeV. Their input parameters, relevant branching
fractions, signal cross sections and expected significances are given
in Table~\ref{tab:2hdm_bbgammagamma_BP}.

\begin{table}[h!]
	\begin{center}
			\setlength{\extrarowheight}{0.1cm} 
		\resizebox{0.72\textwidth}{!}{
			\begin{tabular}{ccccccc} \hline\hline
				BP & $\text{BP}_{1}$ & $\text{BP}_{2}$ & $\text{BP}_{3}$ & $\text{BP}_{4}$ & $\text{BP}_{5}$ & $\text{BP}_{6}$ \\
				\hline \hline
				$m_h$ [GeV]  & 20 & 25 & 30 & 35 &40 & 44 \\
				$\sin(\beta -\alpha)$  & -0.12 & -0.07& -0.05& -0.06 & -0.077  & -0.11\\
				$\tan\beta$  & 8 & 13&20 & 17& 14 & 10 \\
				$m_A$ [GeV] & 89 & 86 & 87& 90 & 94 & 99 \\
				$m_{H^\pm}$ [GeV] & 125 & 119& 109 & 108 &  116& 145 \\ 
                \hline
                ${\rm BR}(H \to hh)$
                & 0.0035 & 0.024 & 0.034 & 0.030 & 0.0133 & 0.0214 \\
                
                ${\rm BR}(h \to b\bar{b})$
                & 0.79 & 0.83 & 0.84 & 0.852 & 0.842 & 0.843 \\
                
                ${\rm BR}(h \to \gamma\gamma)$
                & 0.064 & 0.029 & 0.023 & 0.0208 & 0.0317 & 0.0285 \\
                \hline
				$\sigma_{b\bar{b}\gamma\gamma}^{\text{LO}}$ [fb] &6.10 & 20.0 & 22.0 & 17.7  & 12.0  & 17.4\\ 	
				\hline 
				Significance $(\Sigma)$ & 0.97 & 3.98 & 5.25 & 5.23 & 4.26 & 4.90 \\ 	
				\hline 
			\end{tabular}
		}
	\end{center}
	\vspace*{-0.3cm}
	\caption{Parameters for the benchmark points ${\rm BP}{1-6}$, assuming $m_{12}^2 = m_h^2 \cos\beta \sin\beta$, chosen to help satisfy the theoretical and experimental constraints. The LO signal cross sections,
		$\sigma_{b\bar{b}\gamma\gamma}
		= \sigma(gg \to H)\times {\rm BR}(H\to hh\to b\bar{b}\gamma\gamma)$,
		are evaluated at $\sqrt{s}=14~\mathrm{TeV}$. The corresponding signal
		significances are reported for an integrated luminosity of
		$\mathcal{L}=300~\mathrm{fb}^{-1}$.}
	\label{tab:2hdm_bbgammagamma_BP}
\end{table}

\begin{itemize}
    \item[\textbullet] $H \to hh\to b\bar b\tau\tau$
\end{itemize}
The $b\bar b\tau^+\tau^-$ channel was studied considering leptonic
$\tau$ decays in the opposite-flavor final state,
$\tau^+\tau^-\to e^\pm\mu^\mp+4\nu$, leading to a signature with
two $b$-jets, an electron, a muon and missing transverse momentum.
Several SM background processes were initially examined, with dileptonic $t\bar t$
production and $Z(\to\tau_e\tau_\mu)b\bar b$ found to give the
dominant contributions and therefore retained in the detector-level
analysis. \s

A particular challenge in this channel arises from the relatively soft leptons produced in the decays of the light scalar. At parton level, the $p_T$ distribution of the subleading lepton typically peaks below $10$~GeV, indicating that stringent lepton-$p_T$ requirements at detector level can lead to a significant loss of signal events. This is particularly relevant for the electron--muon cross trigger~\cite{CMS:2024uru}, whose $p_T$ thresholds can limit the acceptance of such low-$p_T$ leptons. The analysis therefore highlights the potential of a dedicated Level-1 $e\mu$ trigger with $p_T$ thresholds around $10$~GeV, supplemented by topological requirements to retain sensitivity to light-scalar decays. \s

The event selection requires an opposite-sign $e\mu$ pair and two
$b$-tagged jets, together with a veto on events whose dilepton
invariant mass lies within $10$~GeV of the $Z$-boson mass. The
kinematic selection exploits both the light-scalar and the
$125$~GeV Higgs mass scales. In particular, the transverse mass of
the full system is required to satisfy
\begin{equation}
65~{\rm GeV}<m_T^{H}<125~{\rm GeV},
\end{equation}
while the light-scalar candidates are selected using
\begin{equation}
m_T^{\ell\ell}<62.5~{\rm GeV},
\qquad
m_{b\bar b}<62.5~{\rm GeV}.
\end{equation}
Since the $b\bar b$ and $\tau^+\tau^-$ systems originate from two
light scalars of equal mass, their reconstructed mass scales are
expected to be correlated. This feature is exploited through
\begin{equation}
\Delta m_h =
\frac{m_{b\bar b}-m_T^{\ell\ell}}
{m_T^{\ell\ell}} < 0.5 ,
\end{equation}
which provides further suppression of the SM backgrounds. Table~\ref{tab:2hdm_bbtautau_BP} summarizes the benchmark points,
covering light-scalar masses from about $18$ to $54$~GeV, together
with the relevant branching ratios, signal cross sections at
$\sqrt{s}=13$~TeV, and expected significances for integrated
luminosities of $\mathcal{L}=300$ and $3000~{\rm fb}^{-1}$. \s 

\begin{table}[!ht]
	\begin{center}
		\setlength{\extrarowheight}{0.2cm}
		\resizebox{0.98\textwidth}{!}{
			\begin{tabular}{c|cccccccccc}
				\hline\hline
				BP & BP$_1$ & BP$_2$ & BP$_3$ & BP$_4$ & BP$_5$
				& BP$_6$ & BP$_7$ & BP$_8$ & BP$_9$ & BP$_{10}$ \\
				\hline

				$m_h$ [GeV]
				& 17.67 & 25.90 & 28.56 & 33.20 & 37.56
				& 40.68 & 47.27 & 54.03 & 43.44 & 49.39 \\

				$m_A$ [GeV]
				& 73.70 & 80.61 & 94.46 & 88.29 & 88.88
				& 88.37 & 98.91 & 98.91 & 98.91 & 98.91 \\

				$m_{H^\pm}$ [GeV]
				& 184.51 & 171.88 & 155.45 & 99.75 & 188.64
				& 144.39 & 165.58 & 165.58 & 165.58 & 165.58 \\

				$\sin(\beta-\alpha)$
				& $-0.053$ & $-0.064$ & $-0.11$ & $-0.076$ & $-0.064$
				& $-0.054$ & $-0.10$ & $-0.10$ & $-0.10$ & $-0.10$ \\

				$\tan\beta$
				& 19.68 & 16.71 & 9.09 & 14.42 & 16.45
				& 19.37 & 11.34 & 11.28 & 10.43 & 10.41 \\

				\hline

				${\rm BR}(H\to hh)$
				& 0.070 & 0.068 & 0.065 & 0.058 & 0.072
				& 0.063 & 0.074 & 0.083 & 0.077 & 0.056 \\

				${\rm BR}(h\to b\bar b)$
				& 0.81 & 0.84 & 0.85 & 0.85 & 0.80
				& 0.82 & 0.85 & 0.84 & 0.80 & 0.78 \\

				${\rm BR}(h\to \tau^+\tau^-)$
				& 0.076 & 0.068 & 0.067 & 0.067 & 0.064
				& 0.066 & 0.074 & 0.070 & 0.065 & 0.065 \\

				$\sigma_{b\bar b\tau\tau}$ [pb]
				& 0.34 & 0.30 & 0.28 & 0.25 & 0.28
				& 0.26 & 0.38 & 0.40 & 0.34 & 0.21 \\

				\hline

				$\Sigma(300~{\rm fb}^{-1})$
				& 1.36 & 2.34 & 2.35 & 2.11 & 2.30
				& 2.18 & 2.34 & 2.84 & 2.28 & 1.76 \\

				$\Sigma(3000~{\rm fb}^{-1})$
				& 4.30 & 7.39 & 7.43 & 6.67 & 7.27
				& 6.89 & 7.39 & 8.90 & 7.20 & 5.56 \\

				\hline\hline
			\end{tabular}}
		\caption{Parameters and phenomenological predictions for the
			$H \to hh\to b\bar b\tau^+\tau^-$ benchmark points, assuming $m_{12}^2 = m_h^2 \cos\beta \sin\beta$. 
			The SM-like Higgs mass is fixed to 
            $m_H$=125 GeV.
			The signal cross section, $\sigma_{b\bar b\tau\tau}
			=2 \times \sigma(gg\to H)\times {\rm BR}(H\to hh)
			\times{\rm BR}(h\to b\bar b)
			\times{\rm BR}(h\to\tau^+\tau^-)$,
			is evaluated at $\sqrt{s}=13$~TeV. The quoted significances correspond to
			$\mathcal{L}=300$ and $3000~{\rm fb}^{-1}$ using the
			$p_T(b_1,b_2)>20,20$~GeV pre-selection.}
		\label{tab:2hdm_bbtautau_BP}
	\end{center}
\end{table}

The benchmark points presented here provide targets for future Run-3 and HL-LHC studies and illustrate the complementarity of the $b\bar b\tau^+\tau^-$ and $b\bar b\gamma\gamma$ final states.

The benchmark points presented here provide targets for future Run-3 and HL-LHC studies and illustrate the complementarity of the ($b\bar b\tau^+\tau^-$ and $b\bar b\gamma\gamma$ final states. {In particular, the good diphoton invariant-mass resolution, combined with a less restrictive selection on the $(b\bar b)$ system and multivariate analysis techniques, could provide sensitivity to higher values of $m_h$. Extending the analysis to a broader mass range, up to $m_h\simeq 62$ GeV, would therefore be an interesting direction for future investigations.}

\subsection{The 2HDM, NMSSM and nMSSM}
In addition to the benchmark studies presented above, we revisit the 
light-Higgs parameter space of the Type-I 2HDM, NMSSM and nMSSM in 
light of the latest Run-2 constraints. The main focus is on exotic 
decays of the SM-like Higgs boson into pairs of light pseudoscalars,
\begin{equation}
    h_{125}\to aa,
\end{equation}
followed by the $4\tau$ final state. The parameter spaces are confronted 
with theoretical requirements, Higgs measurements and direct Higgs 
searches, together with flavor, dark-matter and direct SUSY-search 
constraints where applicable. Given the increasingly restrictive 
constraints, dedicated scan strategies, including targeted Markov Chain 
Monte Carlo (MCMC) scans, are employed to improve the exploration of 
narrow and sparsely populated regions containing a light scalar or 
pseudoscalar state and a SM-like Higgs boson near $125$~GeV. \s

\begin{figure}[h!]
    \centering

    \begin{subfigure}[t]{0.49\textwidth}
        \centering
        \includegraphics[width=\linewidth]
        {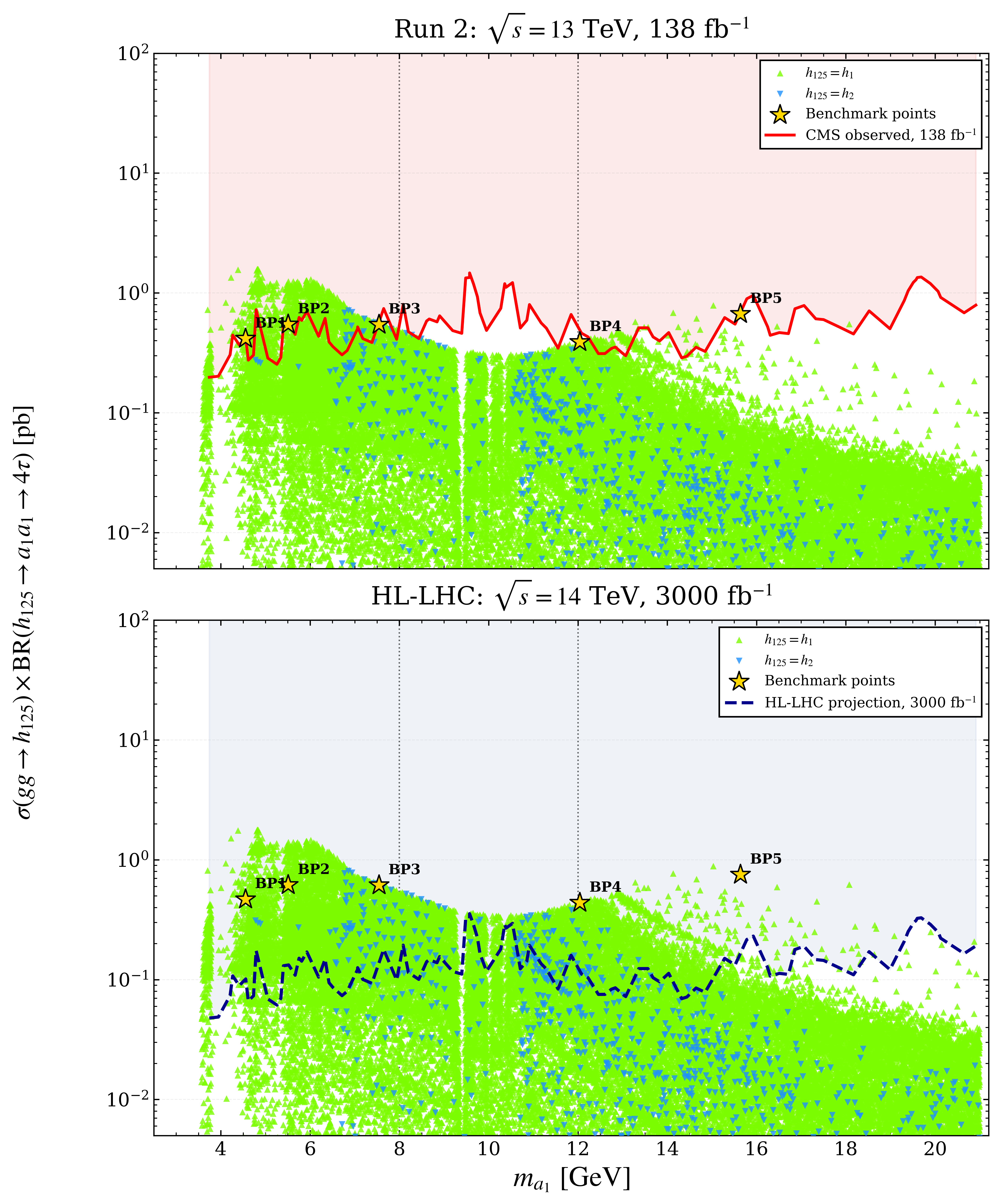}
        \caption{NMSSM}
        \label{fig:NMSSM_4tau}
    \end{subfigure}
    \hfill
    \begin{subfigure}[t]{0.49\textwidth}
        \centering
        \includegraphics[width=\linewidth]
        {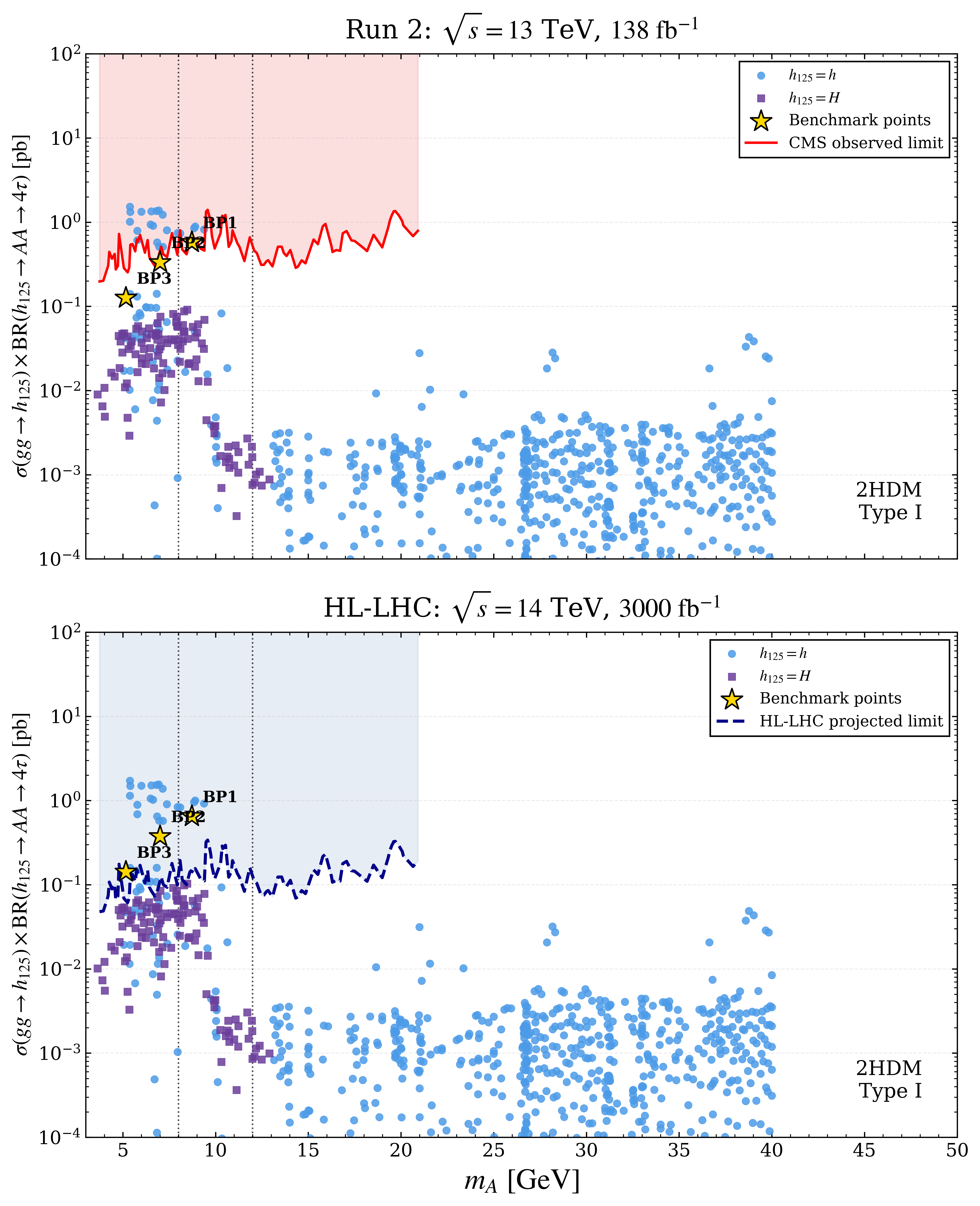}
        \caption{Type-I 2HDM}
        \label{fig:2HDM_4tau}
    \end{subfigure}

    \caption{Predicted cross section times branching ratio for exotic 
    decays of the SM-like Higgs boson into a pair of light pseudoscalars, 
    followed by the $4\tau$ final state, at $\sqrt{s}=13~\text{TeV}$. Left: NMSSM prediction for 
    $h_{125}\to2a_1\to4\tau$ as a function of $m_{a_1}$. Right: 
    Type-I 2HDM prediction for $h_{125}\to2A\to4\tau$ as a function 
    of $m_A$. {Upper:} The predictions are compared with the recast Run-2 
    observed and expected limits~\cite{CMS:2026vim}. 
    {Lower: Comparison with the extrapolated HL-LHC limits.}
    Selected benchmark points are 
    indicated by stars.}
    \label{fig:4tau_comparison}
\end{figure}

Viable light-pseudoscalar scenarios are found in both the NMSSM and 
 Type-I 2HDM  after imposing the updated constraints. In the NMSSM, both 
$h_{125}=h_1$ and $h_{125}=h_2$ are considered, while in the Type-I 2HDM  both $h_{125}=h$ and $h_{125}=H$ scenarios are explored. 
Figure~\ref{fig:4tau_comparison} shows the predicted
\begin{equation}
    \sigma(gg\to h_{125})\times
    {\rm BR}(h_{125}\to aa\to4\tau)
\end{equation}
rates in the NMSSM and Type-I 2HDM, together with the current experimental constraints and their extrapolation to the HL-LHC. The Run-2 CMS $2\tau2\mu$ result~\cite{CMS:2026vim} is recast into an equivalent $4\tau$ limit and compared directly with the model predictions. A sizable region of the parameter space remains viable in both models, with several points at low pseudoscalar masses approaching the current experimental sensitivity. At larger masses, the predicted signal rates are generally further below the present limits.

To illustrate the phenomenological potential of these scenarios, representative benchmark points are selected in both models, covering different regions of the light-pseudoscalar mass range while retaining sizable $4\tau$ signal rates. The corresponding model parameters, pseudoscalar masses and predicted signal rates at $\sqrt{s}=13~\text{TeV}$ are summarized in Tab.~\ref{tab:nmssm_4tau_benchmarks} for the NMSSM and Tab.~\ref{tab:2hdm_4tau_benchmarks} for the Type-I 2HDM.

{The existing CMS limits are further extrapolated from Run 2 at $\sqrt{s}=13~\text{TeV}$ with $138~\text{fb}^{-1}$ to the HL-LHC at $\sqrt{s}=14~\text{TeV}$ with $3000~\text{fb}^{-1}$. The extrapolation follows the approach presented in Ref.~\cite{Conaci:2026djb}. The projected limits indicate a significant improvement in sensitivity to exotic Higgs decays into light pseudoscalars. In the NMSSM, a substantial fraction of the parameter space could be probed, particularly for pseudoscalar masses between approximately 4 and 12 GeV, with all five selected benchmark points lying above the projected limits. In the Type-I 2HDM, the improvement is particularly relevant in the low-mass region, where the selected benchmark points could also be tested, although a significant portion of the parameter space remains beyond the projected sensitivity. These results highlight the potential of the HL-LHC to further explore exotic Higgs decays into four-tau final states in both models.}\s

\begin{table}[h!]
\centering

\medskip

\textbf{(a) NMSSM input parameters}

\smallskip

\begin{tabular}{cccccccccc}
\toprule
BP &
$\tan\beta$ &
$M_3$ &
$M_1$ &
$M_2$ &
$A_{u_3}$ &
$A_{d_3}$ &
$m_{Q_3}$ &
$m_{U_3}$ &
$m_{D_3}$ \\
\midrule
BP1 & 20.08 & 1841.7 & 150 & 300 & 2839.8 & 1252.3 & 1591.8 & 2416.8 & 2125.6 \\
BP2 & 19.53 & 1034.8 & 150 & 300 & 2747.2 & 788.5  & 1852.6 & 1573.9 & 2417.0 \\
BP3 & 10.62 & 2476.8 & 150 & 300 & 2670.1 & 2464.6 & 1171.9 & 2052.5 & 1433.5 \\
BP4 & 20.65 & 2230.1 & 150 & 300 & 3056.5 & 969.3  & 2025.0 & 1011.4 & 1233.0 \\
\bottomrule
\end{tabular}

\vspace{0.35cm}

\textbf{(b) NMSSM input parameters and signal predictions}

\smallskip

\begin{tabular}{ccccccccc}
\toprule
BP &
$\lambda$ &
$\kappa$ &
$A_\lambda$ &
$A_\kappa$ &
$\mu_{\rm eff}$ &
$m_{a_1}$ [GeV] &
$\sigma_{4\tau}$ [pb] \\
\midrule
BP1 & 0.0718 & 0.1161 & 1997.0 &  0.134  & 194.3 &  4.552 & 0.461 \\
BP2 & 0.0819 & 0.0315 & 3872.0 & -0.411  & 182.9 &  7.542 & 0.603 \\
BP3 & 0.1040 & 0.3487 &  143.3 &  0.0949 & 182.8 & 12.041 & 0.431 \\
BP4 & 0.1178 & 0.1565 &  499.6 &  0.112  & 191.8 & 15.640 & 0.739 \\
\bottomrule
\end{tabular}
\caption{Input parameters and signal predictions for the selected NMSSM
benchmark points in the $h_{125}\to a_1a_1\to4\tau$ channel.
Dimensionful parameters are given in GeV. The parameters
$m_{L_3}=m_{E_3}=1000$~GeV and $A_{e_3}=2500$~GeV are fixed for all
benchmark points. \label{tab:nmssm_4tau_benchmarks}}
\end{table}

\begin{table}[h!]
	\centering
	
	\small
	\setlength{\tabcolsep}{5pt}
	\begin{tabular}{ccccccccc}
		\toprule
		BP &
		$m_h$ &
		$m_H$ &
		$m_A$ &
		$m_{H^\pm}$ &
		$\tan\beta$ &
		$s_{\beta-\alpha}$ &
		$m_{12}^{2}$ &
		$\sigma_{4\tau}$ [pb] \\
		\midrule
		
		BP1 &
		124.72 &
		225.27 &
		8.716 &
		210.16 &
		3.15 &
		0.99995 &
		2293.36 &
		0.578 \\
		
		BP2 &
		124.42 &
		229.08 &
		7.000 &
		213.72 &
		2.90 &
		0.99992 &
		2416.85 &
		0.334 \\
		
		BP3 &
		124.56 &
		206.00 &
		5.161 &
		218.03 &
		3.32 &
		1.00000 &
		2182.66 &
		0.126 \\
		
		\bottomrule
	\end{tabular}
	\caption{Input parameters and signal predictions for the selected
		Type-I 2HDM benchmark points in the
		$h_{125}\to AA\to4\tau$ channel. Dimensionful parameters are given
		in GeV, except for $m_{12}^{2}$, which is given in GeV$^{2}$.
		For all benchmark points, the SM-like Higgs boson corresponds to
		the lighter CP-even state, $h$. \label{tab:2hdm_4tau_benchmarks}}    
\end{table}

The nMSSM, discussed in Sec.~\ref{sec:model_nMSSM_2}, is presently found to be significantly more constrained. 
Starting from the Region-1A parameter ranges of the original study~\cite{Aggleton:2016tdd}, the characteristic light-$a_1$ spectrum can still be recovered after 
imposing the relic-density and direct SUSY-search constraints. The 
remaining points are concentrated approximately in the range
\begin{equation}
    4~{\rm GeV}\lesssim m_{a_1}\lesssim9~{\rm GeV},
\end{equation}
with predicted $4\tau$ rates reaching ${\cal O}(1)$~pb. However, the 
points obtained so far do not survive once the full set of updated 
Higgs-sector constraints is imposed. Importantly, this loss of parameter 
space is not primarily driven by the dedicated $4\tau$ search. The 
strongest restrictions instead arise from other measurements of the 
SM-like Higgs boson, including constraints on its undetected and 
invisible branching fractions and the requirement of a suitable 
SM-like Higgs state near $125$~GeV, together with complementary SUSY 
and dark-matter constraints. \s

The nMSSM results should therefore be regarded as preliminary rather 
than as a definitive exclusion of this scenario. The absence of fully 
viable points in the current sample does not demonstrate that the 
corresponding parameter space has been exhausted. A dedicated MCMC scan 
is currently being performed to explore more efficiently the regions 
close to the boundaries of the different constraints and to determine 
whether viable solutions can be recovered after imposing the complete 
set of updated requirements. The nMSSM conclusions and possible 
benchmark points will therefore be updated once this targeted 
exploration is completed.

\section{Proposal for Improved Experimental Analyses of Resonant BSM Higgs Pair Production \label{sec:proposal}}
\label{sec:higgs_pair_production_benchmarks}

\textit{Authors: S.~Heinemeyer,  M.~M\"uhlleitner, K.~Radchenko Serdula, G.~Weiglein \s}

In this section, we discuss three aspects relevant to Higgs-pair production via gluon fusion. First, we examine existing resonant di-Higgs benchmark scenarios in the 
2HDM and assess how strongly they are constrained by 
other existing Higgs-sector searches and measurements. Second, we study the interplay between resonant and non-resonant Higgs-pair production, highlighting regions where the 
interpretation of resonant-search limits adopted up to now by ATLAS and CMS that is based only on the resonant contribution, while the SM-like non-resonant contributions are neglected,
becomes unreliable
because the non-resonant contributions and interference effects are important. This can happen in particular for non-SM values of $\kappa_\lambda$. We show how the predictions are
modified by one-loop corrections to the trilinear Higgs couplings. 

\subsection{Interplay Between Resonant Di-Higgs and Other Higgs Searches}

As a first step, we revisit benchmark scenarios employed in resonant Higgs-pair searches by ATLAS and CMS and assess to what extent they are already constrained by 
other
Higgs-sector measurements and searches in the 2HDM interpretation. We consider the benchmark scenarios adopted in the ATLAS combination of resonant Higgs-pair production searches in Ref.~\cite{ATLAS:2023vdy} (in the CMS combination presented in Ref.~\cite{CMS:2024phk} 
no interpretation of the exclusion by resonant searches  in the 2HDM is provided). \s

\begin{figure}[ht!]
  \begin{center}
\includegraphics[width=0.99\textwidth]{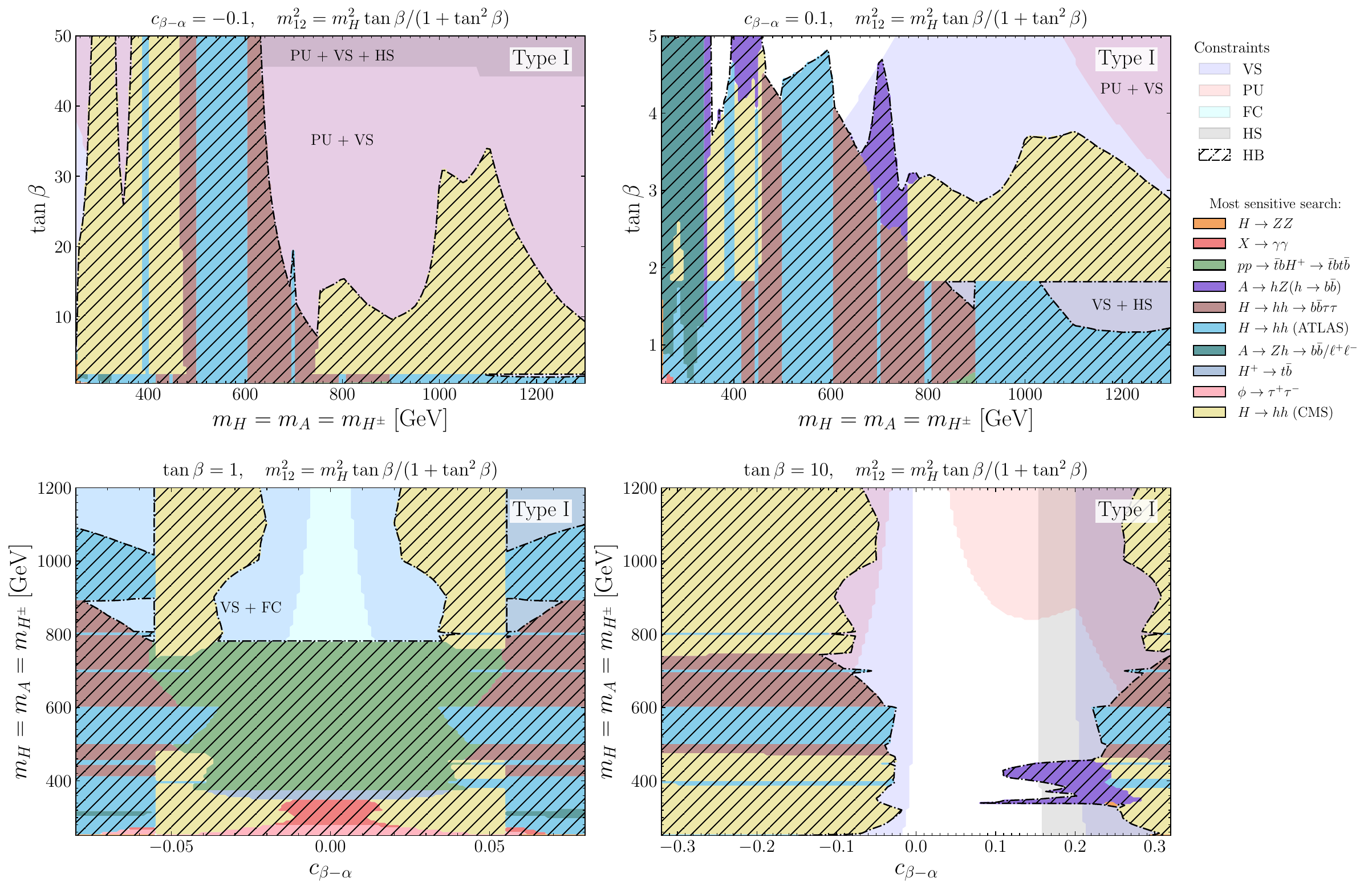}
	\end{center}
\caption{
Exclusion limits in four Type-I 2HDM benchmark planes 
used in Ref.~\cite{ATLAS:2023vdy}. Faintly shaded regions indicate exclusions from vacuum stability (VS), perturbative unitarity (PU), flavor constraints (FC), and \texttt{HiggsSignals} (HS). Whenever two constraints overlap over large regions, the corresponding combination of constraints is indicated by text in the plot.
Bright colors indicate at each parameter point 
that is excluded by \texttt{HiggsBounds}
the search channel with the strongest expected limit (labeled as ``Most sensitive search''), while the hatched regions bounded by dot-dashed contours show the overall 95\% CL \texttt{HiggsBounds} exclusion. The 
chosen values for the other
model parameters are specified above each panel. See text for more details.
}
\label{fig:limits_2hdm}
\end{figure}

In Fig.~\ref{fig:limits_2hdm}, we show four benchmark planes in the Type-I 2HDM 
that were used in Fig.~2 of Ref.~\cite{ATLAS:2023vdy}
for displaying the ATLAS search results in the resonant di-Higgs channel $H \to hh$.
The faintly shaded regions denote parameter points excluded by the requirement of vacuum stability (VS), perturbative unitarity (PU), by flavor constraints (FC), or by the measurements of the properties of the detected Higgs boson at 125 GeV as implemented in
\texttt{HiggsSignals} (HS), see the upper right legend. Whenever two constraints overlap over large regions, the corresponding combination of constraints is indicated by text in the plot. The 
bright colors indicate the search channel selected 
at each parameter point 
that is excluded by the search limits implemented in \texttt{HiggsBounds}
as the channel with the strongest expected limit, 
as specified in the lower right legend. 
The hatched regions, bounded by dot-dashed contours, correspond to parameter points excluded at 95\%~CL by \texttt{HiggsBounds} 
using the set of implemented experimental searches. In particular, the searches that are described in the legend are:\footnote{The labels ``ATLAS'' and ``CMS'' are assigned to the combinations of resonant di-Higgs production searches provided by the two experiments.}
\begin{itemize}
    \item $H \to ZZ$~\cite{ATLAS:2020tlo}
    \item $X \to \gamma \gamma$~\cite{ATLAS:2021uiz}
    \item $pp \to \bar{t}b H^{+} \to \bar{t}b t\bar{b}$~\cite{ATLAS:2021upq}
    \item $A \to hZ (h \to b\bar{b})$  (ATLAS)~\cite{ATLAS:2022enb}
    \item $H \to hh \to b\bar{b}\tau\tau$~\cite{ATLAS:2022xzm}
    \item $H \to hh$ (ATLAS)~\cite{ATLAS:2023vdy}
    \item $A \to Zh \to b\bar{b}/\ell^+\ell^-$ (CMS)~\cite{CMS:2019qcx}
    \item $H^+ \to t\bar{b}$~\cite{CMS:2020imj}
    \item $\phi \to \tau^+\tau^-$~\cite{CMS:2022goy}
    \item $H \to hh$ (CMS)~\cite{CMS:2024phk}
\end{itemize}

In the upper row, the horizontal axis corresponds to the common mass $m_H=m_A=m_{H^\pm}$, while the vertical axis shows $\tan\beta$, with $\cos(\beta-\alpha)=\pm0.1$ 
fixed in the left and right panels, respectively. In the lower row, $\tan\beta=1$ is fixed in the left panel and $\tan\beta=10$ in the right one, while $\cos(\beta-\alpha)$ and the common heavy-scalar mass are varied along the horizontal and vertical axes, respectively.
The $m_{12}^2$ parameter is fixed to $m_H^2\tan\beta/(1+\tan^2\beta)$ in all the scenarios. \s

The comparison shows that large portions of the benchmark planes considered by the ATLAS Collaboration in Ref.~\cite{ATLAS:2023vdy}
for resonant di-Higgs searches in the $H \to hh$ channel are actually already excluded by searches for 
single Higgs bosons that decay into SM particles, by searches for cascade decays of heavier additional Higgs bosons into lighter ones, or by
Higgs signal-strength measurements and theoretical constraints. 
For instance, the
$A\to Zh$~\cite{ATLAS:2022enb} process
plays an important role in this context, see
the purple region in the upper 
right and in the 
lower right panel, as well as charged-Higgs production~\cite{ATLAS:2021upq}, 
in particular for relatively low
$\tan\beta$ values and masses below $800\; \mathrm{GeV}$ (see the green region in the lower left panel). \s

Overall, these results show that the benchmark planes adopted in the ATLAS resonant di-Higgs search are already strongly constrained by the combination of direct searches for additional Higgs bosons, Higgs-boson measurements, flavor constraints, and theoretical requirements. In particular, the upper-left and lower-left benchmark planes are entirely excluded, while only relatively small allowed regions remain in the other two planes. The resonant di-Higgs searches nevertheless provide relevant sensitivity in the surviving regions, illustrating their complementarity with the other Higgs-sector searches. At the same time, the small size of the unconstrained parameter space indicates that these benchmark scenarios do not provide a representative coverage of the phenomenologically viable Type-I 2HDM parameter space. This motivates the exploration, in the broader benchmark study presented in this contribution, of alternative benchmark scenarios that remain viable after applying the full set of existing constraints and for which resonant di-Higgs searches can provide additional sensitivity.


\subsection{Validity of Resonant Search Limits in the Presence of Non-Resonant Contributions}

In a second step we now demonstrate that the assumptions made up to now by ATLAS and CMS in their resonant di-Higgs searches are often not well justified in BSM scenarios with one or more resonant additional Higgs boson(s) and that the experimental analyses of resonant di-Higgs searches should therefore be improved. A proposal for incorporating in a simple way the most important contributions that were left out from the experimental analyses so far will be described in the next section. \s

In their non-resonant di-Higgs searches ATLAS and CMS take into account for the gluon fusion process the contribution from the SM-like triangle diagram, where the trilinear Higgs coupling modifier $\kappa_\lambda$ is varied, from the SM-type box diagram, as well as the interference contribution between these diagrams. It is well known that varying $\kappa_\lambda$ has a large impact on the cross section and that the interference contribution is very important. In their resonant di-Higgs searches, on the other hand, ATLAS and CMS disregard those SM-like non-resonant contributions and in their signal model take into account only the pure resonant contribution of an additional BSM scalar, although it is obvious that in every realistic BSM scenario the non-resonant SM-like contributions will also be present. It has been shown in Ref.~\cite{Heinemeyer:2024hxa} that in many BSM scenarios the actual $m_{hh}$ distribution drastically differs from the one that has been assumed in the signal model of ATLAS and CMS. This raises doubts about the reliability of the limits that have been obtained in this way. \s

\begin{figure}[ht!]
  \begin{center}
\includegraphics[width=0.49\textwidth]{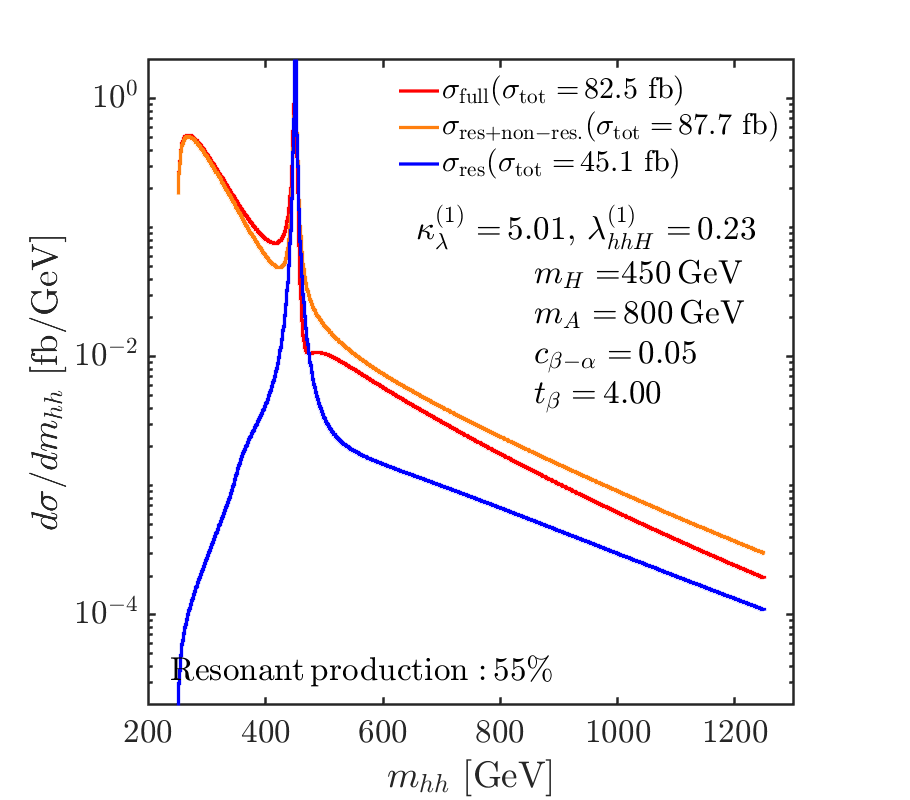}
\includegraphics[width=0.49\textwidth]{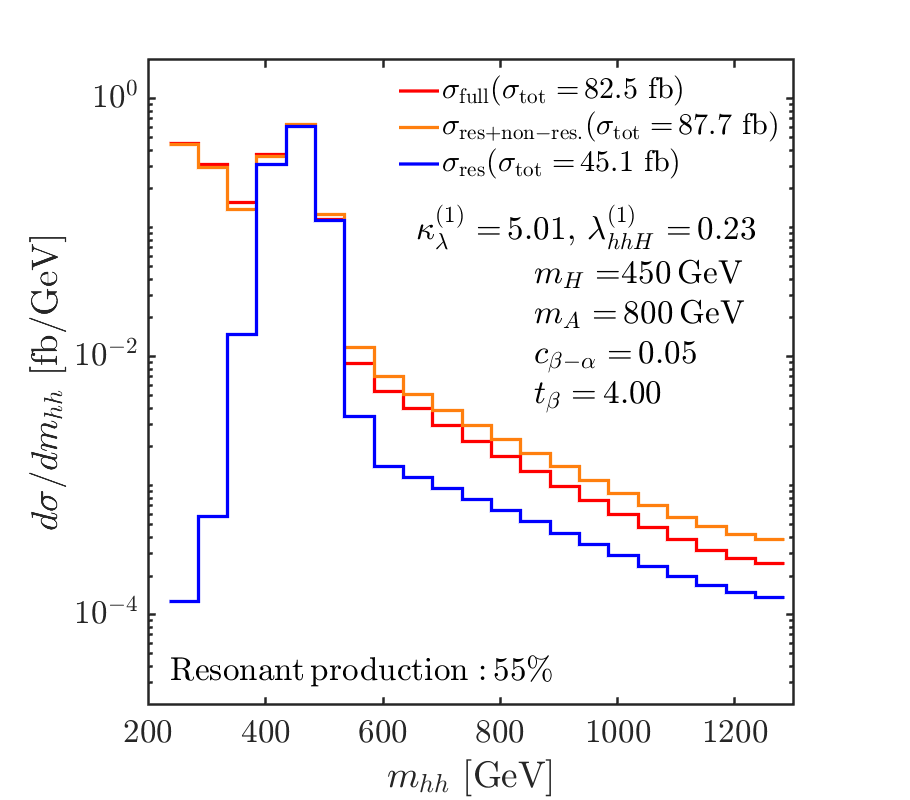}
	\end{center}
\caption{Invariant mass distribution for a Type-I 2HDM benchmark point allowed by non-resonant searches but excluded by 
the limit obtained from the resonant di-Higgs search in Ref.~\cite{ATLAS:2022xzm}.
The full result is shown in red, while the resonant-only contribution, which is used as the signal model in the experimental searches up to now, is shown in blue. The proposal for a simple improvement of the experimental analyses described in the following section results in the orange curves. The left plot shows the pure theory prediction, while in the right plot effects of smearing and binning have approximately been taken into account. {The values of the $\lambda_{hhH}$ couplings are given in a dimensionless normalization dividing the values of Eq.~(\ref{eq:thcbpex}) by $2v$.} }
\label{fig:res_nores_bp}
\end{figure}

This is illustrated
in Fig.~\ref{fig:res_nores_bp} for a 
benchmark point that is claimed to be excluded by the resonant search $pp \to hh \to b\bar{b}\tau^+\tau^-$ of Ref.~\cite{ATLAS:2022xzm}. The input parameters of this Type-I 2HDM point are
\begin{eqnarray}
\begin{split}
 \tan\beta &= 4, \; \cos(\beta-\alpha) = 0.05\; (\sin(\beta-\alpha)>0),\\ \; m_H = 450\; \mathrm{GeV}, \; m_A &= m_H^{\pm} = 800\; \mathrm{GeV} \mbox{ and } m_{12}^2 = m_H^2 \cos^2{\alpha} / \tan\beta \;.   
 \label{eq:resnores_bp1}
\end{split}
\end{eqnarray}
For this point the relevant trilinear couplings 
at lowest order and one-loop order
are
\begin{eqnarray}
\kappa_\lambda^{(0)} = 0.94, \; \kappa_\lambda^{(1)} = 5.01, \; \lambda_{hhH}^{(0)} = {103.41 \,\mathrm{GeV}} \mbox{ and } \lambda_{hhH}^{(1)} = {113.26 \,\mathrm{GeV}} \;,
\end{eqnarray}
and the 
other
scalar couplings at lowest order are:
\begin{eqnarray}
\begin{split}
\lambda_{hHH}^{(0)} = &{182.20 \,\mathrm{GeV}}, \; \lambda_{HHH}^{(0)} = {-44.32 \,\mathrm{GeV}},\\ \lambda_{hAA/hH^{\pm}H^{\mp}}^{(0)} &= {3722.85 \,\mathrm{GeV}} \mbox{ and } \lambda_{HAA/HH^{\pm}H^{\mp}}^{(0)} = {147.732 \,\mathrm{GeV}}.
\end{split}
\label{eq:thcbpex}
\end{eqnarray}

The large one-loop contribution to the trilinear Higgs self-coupling $\kappa_\lambda$ in this case is a well-known effect of the
contributions from heavy BSM scalars that do not appear at the tree-level~\cite{Kanemura:2004mg}. 
One-loop effects of the order of 100\% and beyond arising from a splitting between BSM mass scales have been found for the 2HDM~\cite{Kanemura:2002vm,Kanemura:2004mg} and many other extended Higgs sectors. It has also been shown that at the two-loop level the effects have
the expected perturbative behavior~\cite{Braathen:2019pxr, Braathen:2019zoh, Bahl:2022jnx}. 
We use here the public tool \texttt{BSMPT}~\cite{Basler:2018cwe,Basler:2020nrq}, where the trilinear Higgs couplings are extracted from the one-loop corrected effective potential, evaluated here at zero temperature. We insert the obtained couplings as effective couplings into a modified version of the code \texttt{HPAIR}~\cite{Plehn:1996wb,Dawson:1998py,Grober:2017gut,Abouabid:2021yvw} to include the dominant one-loop corrections to Higgs pair production. Alternatively, one could use the tool \texttt{anyBSM}~\cite{Bahl:2023eau,anyHH}, which enables the full pipeline, but it was not available at the time when the results presented here were obtained~\cite{Heinemeyer:2024hxa}.

In Fig.~\ref{fig:res_nores_bp} we show the invariant mass distribution of the $hh$-pair production for the benchmark point defined above. The different curves show the resonant-only contribution to Higgs pair production in blue,
which is used as signal model by ATLAS and CMS up to now,
and the full process, including one-loop corrections to the trilinear scalar couplings, in red. Once the non-resonant contribution has been included for this benchmark scenario, the full distribution 
shows a falling 
shape with a peak-like 
contribution
around the resonant mass. 
The actual distribution is seen to drastically differ from the resonant-only contribution shown in blue. In the right plot, in which effects of smearing and binning are taken into account in an approximate way (see Ref.~\cite{Heinemeyer:2024hxa}), the actual distribution is characterized by a shoulder-type structure in a falling distribution, while the signal model used by ATLAS and CMS expects a much clearer peak. This obviously raises the important question whether this modification of the expected signal distribution has an impact on the experimental limits that have been inferred from this search. A simple way to investigate this question is proposed in the following section. The description given there for incorporating the most important contributions that have been left out from the experimental analyses so far results in the orange curves. One can see in the right plot that the orange curve showing the result based on the simple prescription and the full result are almost indistinguishable.




\subsection{A Simple Prescription for Incorporating the Most Important Non-Resonant Contributions into Experimental Analyses for Resonant Di-Higgs Production}


As indicated above, we now outline a proposal for how the most important effects of non-resonant contributions can be incorporated in a simple way into the experimental analyses for resonant di-Higgs production. Going beyond the assumption of restricting experimental analyses to the pure resonant contribution in deriving the experimental limits, the proposed framework should make it possible to directly compare the experimental results with theoretical predictions in extended Higgs sectors. \s

In the previous section,
we showed that the non-resonant SM-like contributions can have an important impact on the $m_{hh}$ distribution of the resonant di-Higgs production process. Thus,
both the resonant and non-resonant contributions should be taken into account in the experimental analyses for resonant di-Higgs production, including in particular the dependence on $\kappa_\lambda$. In this section, we provide a simple prescription to construct $m_{hh}$ templates containing both contributions. These templates can be used in experimental analyses to extend the applicability of resonant di-Higgs limits to a broader class of realistic BSM scenarios. \s

\begin{figure}[htbp!]
  \begin{center}
\includegraphics[width=0.4\textwidth]{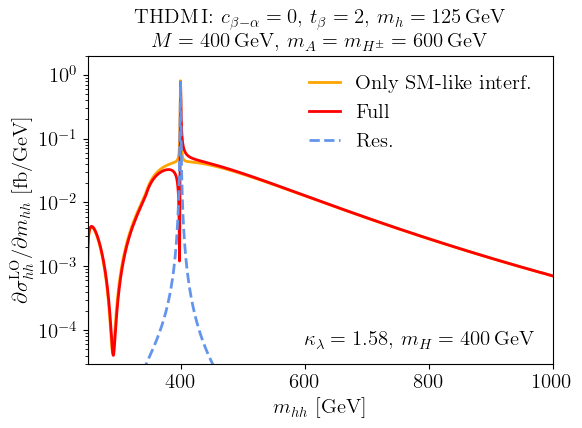}
\includegraphics[width=0.4\textwidth]{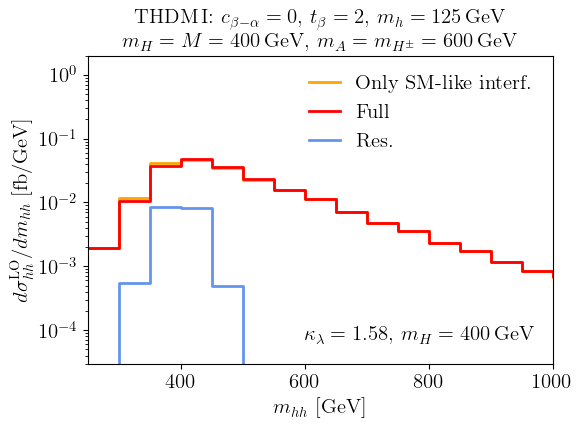}
\includegraphics[width=0.4\textwidth]{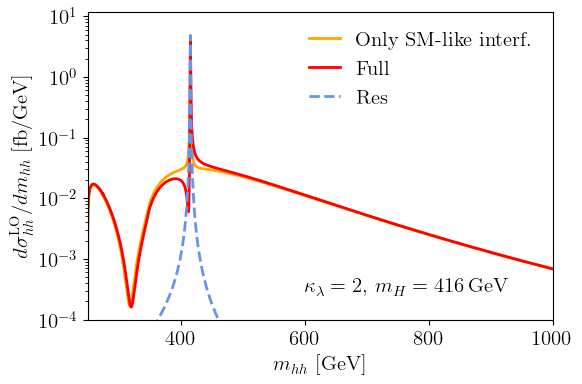}
\includegraphics[width=0.4\textwidth]{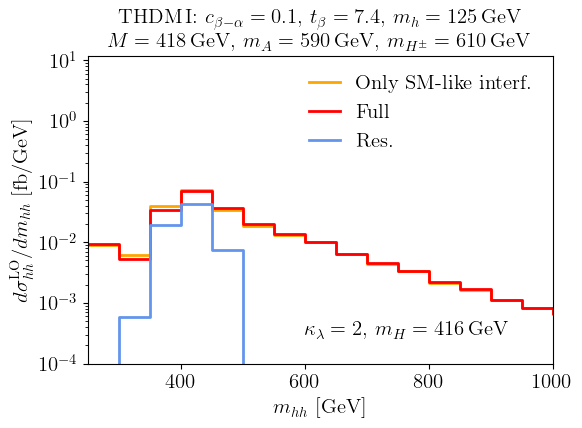}
\includegraphics[width=0.4\textwidth]{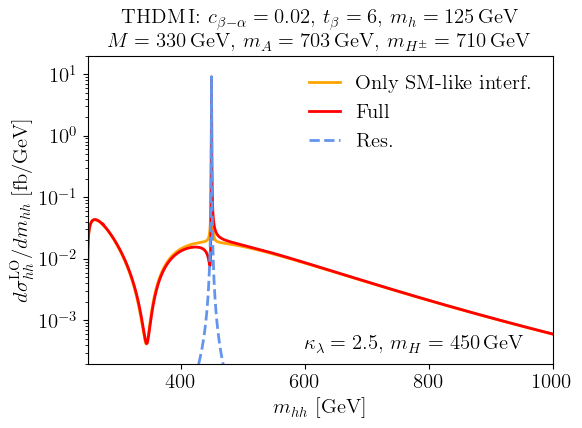}
\includegraphics[width=0.4\textwidth]{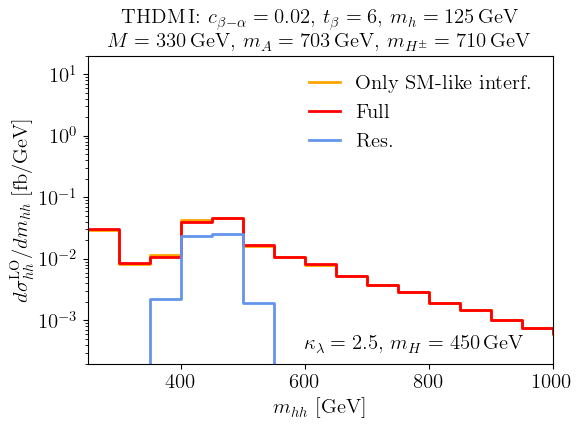}
\includegraphics[width=0.4\textwidth]{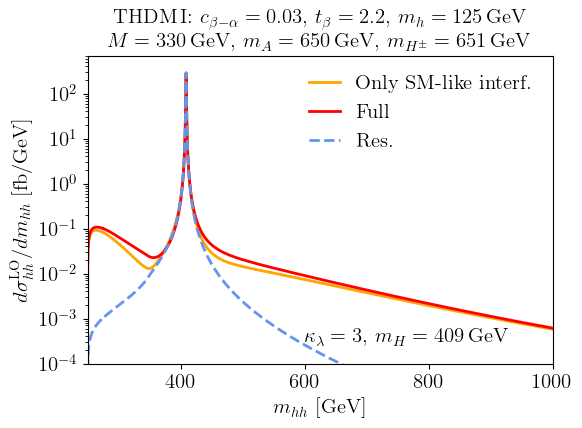}
\includegraphics[width=0.4\textwidth]{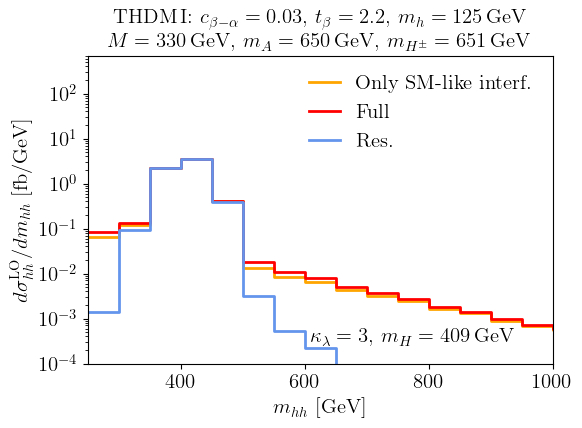}
	\end{center}
    \caption{Invariant mass distribution for several benchmark points in the Type-I 2HDM with different $\kappa_\lambda$ predictions at the one-loop level that yield distinctive invariant mass profiles. The red curve shows the prediction for the full process, the blue curve (it appears dashed on the left plots for better visibility) 
    shows the pure resonant contribution that has been used as signal model by ATLAS and CMS up to now, while the 
    orange curve shows the prediction based on the proposed simple prescription (labeled as ``Only SM-like interference''). It incorporates the $\kappa_\lambda$-dependent non-resonant contributions including the interference between them.
    The right column shows the same curves as on the left but with a 15\% smearing and 50 GeV binning. The parameters are given in each plot.} 
\label{fig:thckala2}
\end{figure}
As a showcase, we consider four Type-I 2HDM scenarios, in which the value of $\kappa_\lambda$ is determined by the model parameters and can receive sizable tree-level and loop 
contributions.
Figure~\ref{fig:thckala2} shows the resulting $m_{hh}$ distributions for four representative benchmark points within the allowed parameter space. From top to bottom, the benchmarks yield at the one-loop level the predictions
$\kappa_\lambda \approx 1.6,\;2,\;2.5,$ and $3$.
The 
other model parameters are specified in the individual panels. All benchmark points exhibit a sizable resonant contribution associated with a heavy CP-even Higgs boson with $M_H\simeq 400\text{--}450~\mathrm{GeV}$. \s

The left column of Fig.~\ref{fig:thckala2} shows the parton-level $m_{hh}$ distributions. All the results shown in this figure are calculated with the developer version of the public code \texttt{anyBSM}~\cite{Bahl:2023eau,anyHH,Bahl:2026nsu}. In the right column, the same predictions are shown after applying a $15\%$ invariant-mass smearing and a bin width of $50~\mathrm{GeV}$, following Refs.~\cite{Arco:2022lai,Heinemeyer:2024hxa}. This provides an approximate
representation of the main detector-resolution effects and illustrates how the characteristic interference 
patterns
are modified once a more realistic experimental resolution is considered. \s

To quantify the impact of the different contributions in the full process, three predictions are shown separately. The blue curves (dashed in the left column for better visibility) show the resonant-only contributions to the process, 
which have been used as signal model by \mbox{ATLAS} and CMS up to now. The 
orange curves correspond to the simple prescription that is proposed here: they incorporate 
the $\kappa_\lambda$-dependent SM-like non-resonant diagrams including the interference between the box and light-Higgs triangle diagrams, while the heavy-Higgs resonant contribution is added incoherently for simplicity. Finally, the red curves correspond to the complete prediction, including the interference of the heavy Higgs with the non-resonant box and light-Higgs triangle contributions. \s

The comparison illustrates that the resonant-only contribution 
differs drastically from
the full $m_{hh}$ spectrum, as shown by the difference between blue and red curves. 
On the other hand, the prediction based on the simple prescription and the full result (orange and red curves) overall agree very well with each other. In the plots in the left column it is visible that
the interference involving the heavy resonance can slightly modify both the normalization and the shape of the distribution, particularly in the vicinity of the resonance.
Depending on the model parameters, this can lead to 
peak--dip structures or to a 
certain distortion of the shape of the distribution. 
However, the plots in the right column show that these effects are largely
washed out after smearing and binning, so that the orange curves based on the simple prescription and the red curves based on the full result are very close to each other over the full $m_{hh}$ range. \s

Consequently, for experimental applications, the 
prediction corresponding to the orange curves should provide a 
useful 
approximation that is easy to implement. It can be constructed from two ingredients that are 
in fact already available in the existing experimental analyses: a non-resonant $hh$ template 
that depends on the
value of $\kappa_\lambda$, including the 
non-resonant SM-like triangle and box contributions as well as the
SM-like box--triangle interference (as employed for non-resonant di-Higgs searches), and a resonant heavy-Higgs template (as employed for resonant di-Higgs searches). Adding, for simplicity, these two contributions incoherently therefore provides an easy way of improving the experimental analyses
beyond the assumption of purely resonant production, without requiring a dedicated calculation of the complete interference pattern for every model point. \s

From the difference between the 
orange and red curves 
the quality of the proposed approximation can be inferred. The difference between this approximation and the full result
corresponds to the interference between the heavy-Higgs resonance and the non-resonant amplitudes, which is model-dependent and cannot in general be reconstructed from the resonant and non-resonant templates separately. 
As we have demonstrated, including the non-resonant contribution and its $\kappa_\lambda$ dependence 
removes 
a major limitation of a purely resonant interpretation. This simple template-based prescription can therefore provide a practical
approach for improving the experimental analyses for
resonant di-Higgs searches.%
\footnote{{The validity of our proposal should be checked in cases in which $\Gamma_H/M_H$ becomes sizable.}}
A proposal for incorporating also the interference contributions between the heavy Higgs resonance and the non-resonant amplitudes via a reweighting method has been made in Ref.~\cite{Feuerstake:2024uxs}.

\section{Benchmarks for Multiple Scalar Resonances in Di-Higgs Production \label{sec:multipleresonances}}
\textit{Authors: Henning Bahl, Johannes Braathen, Martin Gabelmann, Kateryna Radchenko Serdula, Georg Weiglein \s}

The previous sections considered the interplay between resonant and non-resonant contributions to Higgs-pair production in scenarios with a single heavy resonance. A further complication arises in extended Higgs sectors containing several neutral scalars that can contribute simultaneously in the $s$-channel of the gluon fusion Higgs pair production process. In this case, the $m_{hh}$ spectrum can exhibit multiple resonant structures, together with interference among the different resonances and with the non-resonant contribution. We illustrate these effects 
with proposed
benchmark scenarios in the N2HDM, S2HDM 
and TRSM, all implemented in the developer version of the public code \texttt{anyBSM}~\cite{Bahl:2023eau,anyHH,Bahl:2026nsu}. 

As a starting point, we consider an N2HDM benchmark with CP-even scalar masses $m_{h_1}=\\125~\mathrm{GeV}$, $m_{h_2}\simeq695~\mathrm{GeV}$, and $m_{h_3}\simeq773~\mathrm{GeV}$\footnote{In this section, $h_1$ denotes the SM-like Higgs boson with a mass of $125~\mathrm{GeV}$. We retain the lowercase notation $h_{1,2,3}$, rather than the uppercase $H_{1,2,3}$ introduced in Sec.~3.3, to facilitate a consistent comparison among the N2HDM, S2HDM, and TRSM.}. The corresponding mixing angles are $\alpha_1=1.019$, $\alpha_2=-0.076$, and $\alpha_3=0.960$. The CP-odd and charged-scalar masses are $m_A=673~\mathrm{GeV}$ and $m_{H^\pm}=762~\mathrm{GeV}$, respectively, while the BSM mass parameter is $m_{12}=\\367~\mathrm{GeV}$. The ratio of the two doublet vacuum expectation values is $\tan\beta=1.53$, and the singlet vacuum expectation value is $v_S=415.4~\mathrm{GeV}$. The benchmark scenario satisfies the relevant theoretical and experimental constraints, including flavor bounds~\cite{Haller:2018nnx}, Higgs signal-strength measurements~\cite{Bechtle:2013xfa,Bechtle:2020uwn,Bahl:2022igd, Bahl:2026yal}, electroweak precision observables~\cite{ParticleDataGroup:2020ssz,Benakli:2022gjn}, boundedness from below~\cite{Klimenko:1984qx,Muhlleitner:2016mzt}, and perturbative unitarity~\cite{Goodsell:2018tti}. \s

Corresponding benchmark scenarios are constructed in the S2HDM and TRSM with the same masses and mixing angles. In the S2HDM, an additional CP-odd state with $M_\chi=63~\mathrm{GeV}$ modifies the widths of the heavy CP-even scalars, while in the TRSM the scalar mixing parameters are chosen to reproduce as closely as possible the singlet--doublet mixing pattern of the N2HDM benchmark scenario. This means in particular that the $\mathbb{Z}_2$-breaking parameters are set to zero, and the VEVs are set to the N2HDM singlet VEV value. \s

\begin{table}[htb!]
    \centering
    \begin{tabular}{c|ccc}
        \toprule
         & N2HDM & S2HDM & TRSM \\
         \midrule
         $c_{t,1}$ & 1.01 & 1.01 & 0.99\\
         $c_{t,2}$ & 0.42 & 0.42 & 0.11\\
         $c_{t,3}$ & $-0.47$ & $-0.47$ & $-0.02$ \\
         \midrule
         $\Gamma_1$ [MeV] & 4.4 & 5.4 & 4.7 \\
         $\Gamma_2$ [GeV] & 5.1 & 17.7 & 2.6 \\
         $\Gamma_3$ [GeV] & 8.2 & 16.8 & 0.1 \\
         \midrule
         $\kappa_\lambda^{(0)}$ & 0.97 & 0.97 & 0.98 \\
         $\kappa_\lambda^{(1)}$ & 2.06 & 2.06 & 0.93 \\
         $\lambda_{h_1h_1h_2}^{(0)}$ [GeV] & 93.5 & 93.5 & 224.7 \\
         $\lambda_{h_1h_1h_2}^{(1)}$ [GeV] & 40.3 & 36.7 & 231.4 \\
         $\lambda_{h_1h_1h_3}^{(0)}$ [GeV] & 160.5 & 160.5 & $-48.8$ \\
         $\lambda_{h_1h_1h_3}^{(1)}$ [GeV] & 342.8 & 342.2 & $-50.2$ \\
         \bottomrule
    \end{tabular}
    \caption{Relevant quantities for Higgs-pair production in the N2HDM, S2HDM, and TRSM benchmark scenarios. Shown are the top-Yukawa coupling modifiers $c_{t,i}$, the decay widths of the three CP-even Higgs bosons, and the tree-level and one-loop trilinear couplings entering $h_1h_1$ production.}
    \label{tab:doublepeak_quantities}
\end{table}

The quantities most relevant for Higgs-pair production are summarized in Tab.~\ref{tab:doublepeak_quantities}. In the N2HDM and S2HDM, the two heavy CP-even scalars have sizable couplings to top quarks and can therefore both contribute significantly to gluon-fusion Higgs-pair production. Their widths are calculated internally in \texttt{anyHH} at leading order and using the optical theorem (a different 
value can be optionally provided by the user). In this case, we observe that they are substantially larger than that of the SM-like Higgs boson and differ significantly between the two models. The S2HDM in particular gives larger widths for $h_2$ and $h_3$, providing a useful example of how the same resonance masses can lead to different invariant-mass profiles. In the TRSM, by contrast, the top-Yukawa couplings of the heavy states are strongly suppressed and their widths are considerably smaller. \s

\begin{figure}[htb!]
    \centering
    \includegraphics[width=0.6\textwidth]{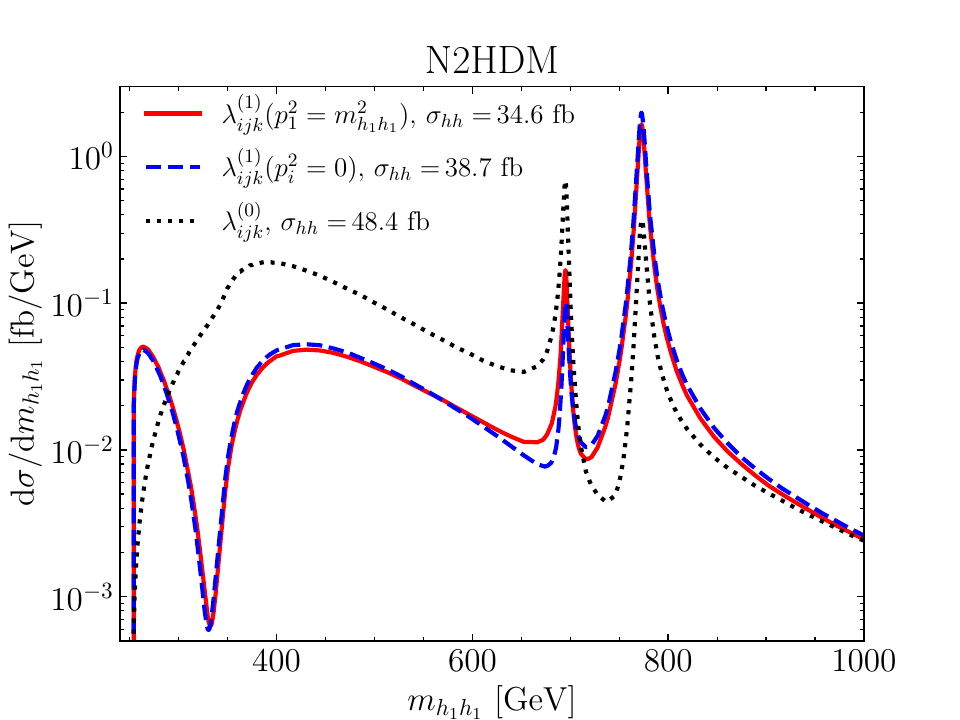}
    \caption{Differential Higgs-pair production cross section as a function of the invariant mass $m_{h_1h_1}$ for the N2HDM benchmark scenario with two heavy CP-even resonances. Results obtained with tree-level (black dotted line) and one-loop corrected trilinear Higgs couplings with zero external leg momenta (blue dashed line) and full momentum dependence (solid red line) are shown. The two resonant structures arise from $h_2$ and $h_3$, while the low-mass region is governed by the non-resonant contribution and its interference with the SM-like Higgs triangle diagram.
    } 
    \label{fig:doublepeaks_NTHDM}
\end{figure}
Loop corrections to the trilinear Higgs couplings provide an additional source of sizable modifications. In the N2HDM and S2HDM, the corrections enhance both the SM-like coupling $\lambda_{h_1h_1h_1}$ and $\lambda_{h_1h_1h_3}$, while suppressing $\lambda_{h_1h_1h_2}$. In the TRSM, the corresponding corrections are much smaller. These differences are directly reflected in the predicted $m_{hh}$ spectra.
\s

\begin{figure}[htb!]
    \centering
    \includegraphics[width=0.49\textwidth]{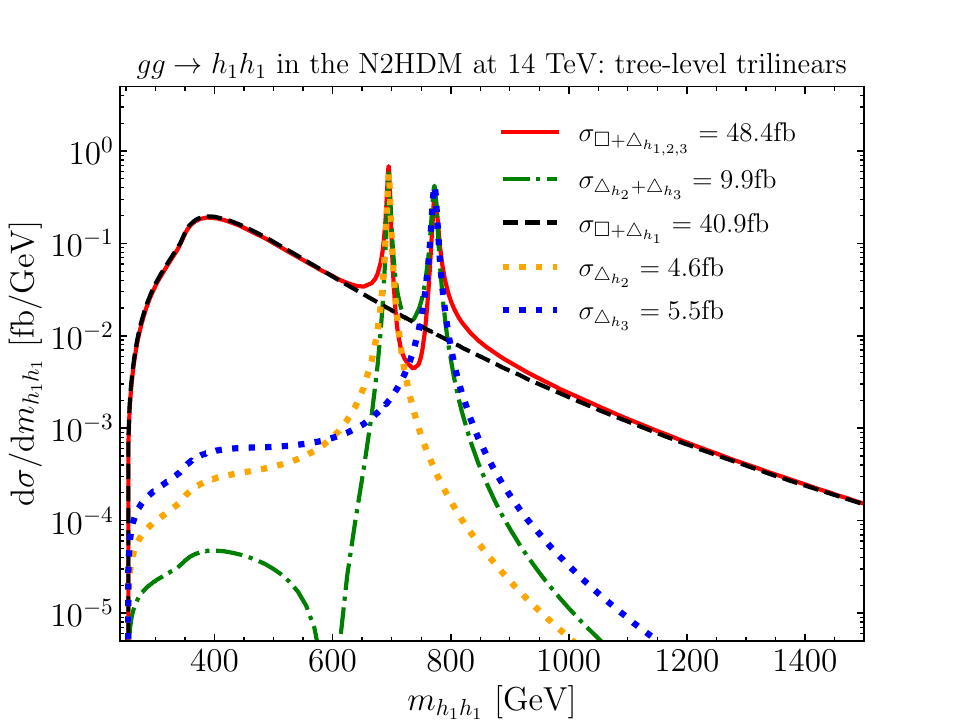}
    \includegraphics[width=0.49\textwidth]{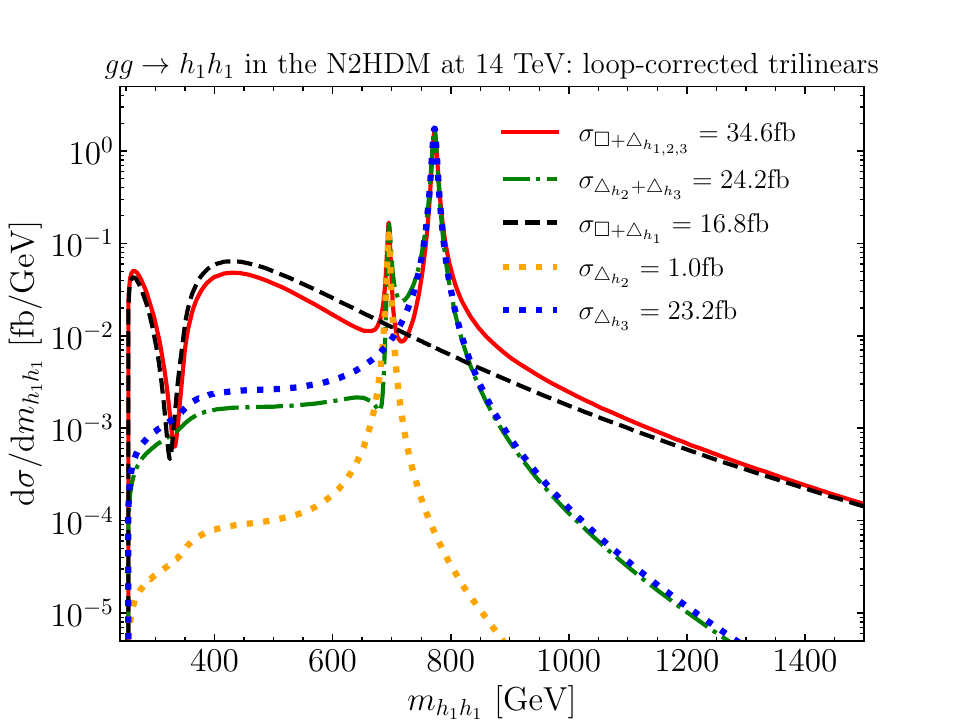}
    \caption{Individual contributions
    to the differential Higgs-pair production cross section for the N2HDM benchmark scenario using tree-level (left) and one-loop corrected (right) trilinear Higgs couplings. The different curves show the non-resonant contribution (dashed black line), the individual $s$-channel contributions from $h_2$ and $h_3$ (yellow and blue dotted lines, respectively), and their interference (green dotted-dashed line, includes both resonances and their interference). The solid red curves are the full predictions.
    }
    \label{fig:doublepeaks_NTDHM_contribs}
\end{figure}

Figure~\ref{fig:doublepeaks_NTHDM} shows the differential cross section in the N2HDM benchmark scenario. At tree-level, shown with a dotted black line, the distribution is very SM-like except for the two resonant peak structures around $m_{hh}\simeq700$ and $800~\mathrm{GeV}$ corresponding to the masses of the heavy CP-even scalars. Including the loop-corrected trilinear couplings, as illustrated by the red line, substantially changes the relative size of the two resonances: the first peak is reduced due to the suppression of $\lambda_{h_1h_1h_2}$, whereas the second one is enhanced by the larger $\lambda_{h_1h_1h_3}$. The increase of $\lambda_{h_1h_1h_1}$ also modifies the non-resonant contribution and produces the pronounced dip around $m_{hh}\simeq330~\mathrm{GeV}$~\cite{Heinemeyer:2024hxa}. For this benchmark, additional momentum-dependent effects are comparatively small, as shown by the solid red line. \s

In \cref{fig:doublepeaks_NTDHM_contribs} we show individual contributions to the differential Higgs-pair production cross section for the N2HDM benchmark scenario,
which illustrates the interference pattern among them. We include the scenarios with tree-level trilinear couplings (in the left panel) as well as with one-loop corrected trilinear couplings (in the right panel). The interference between the two heavy resonances $h_2$ and $h_3$ is small for this particular benchmark, as can be seen 
from the dotted-dashed green line. More important is the interference of the resonant amplitudes with the non-resonant contribution, especially once loop-corrected trilinear couplings are included, as illustrated by the difference between the solid red line (full result) and the dashed black line which includes only the non-resonant (i.e.\ box and SM-like triangle) contributions. 
The displayed benchmark scenarios illustrate the importance of including interference effects and loop corrections to the trilinear couplings also in multi-resonant scenarios. \s

\begin{figure}
    \centering
    \includegraphics[width=0.48\textwidth]{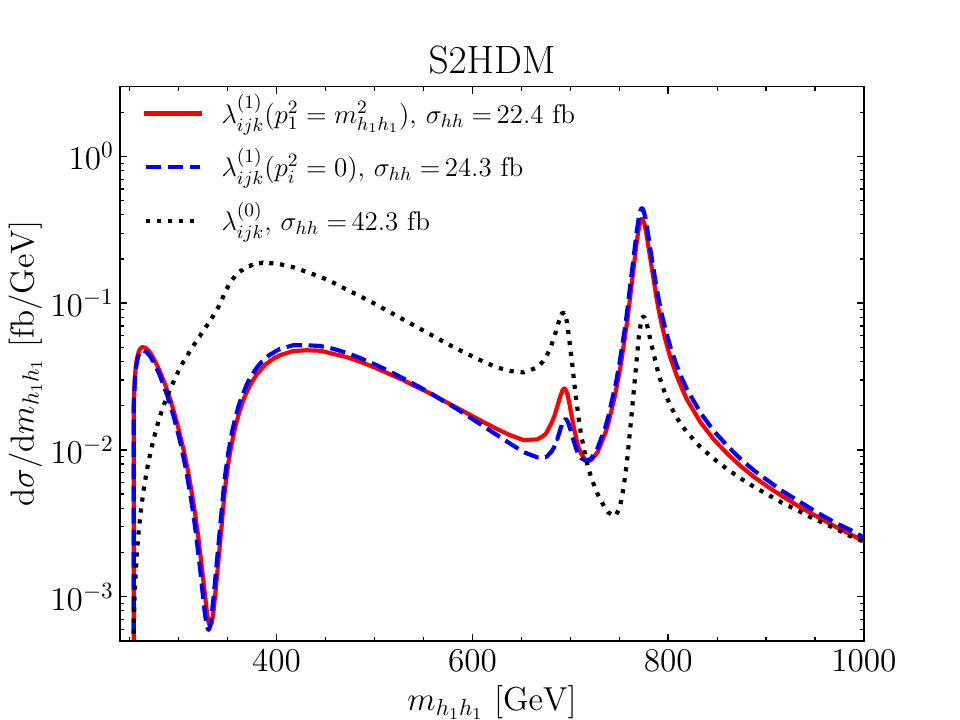}
    \includegraphics[width=0.49\textwidth]{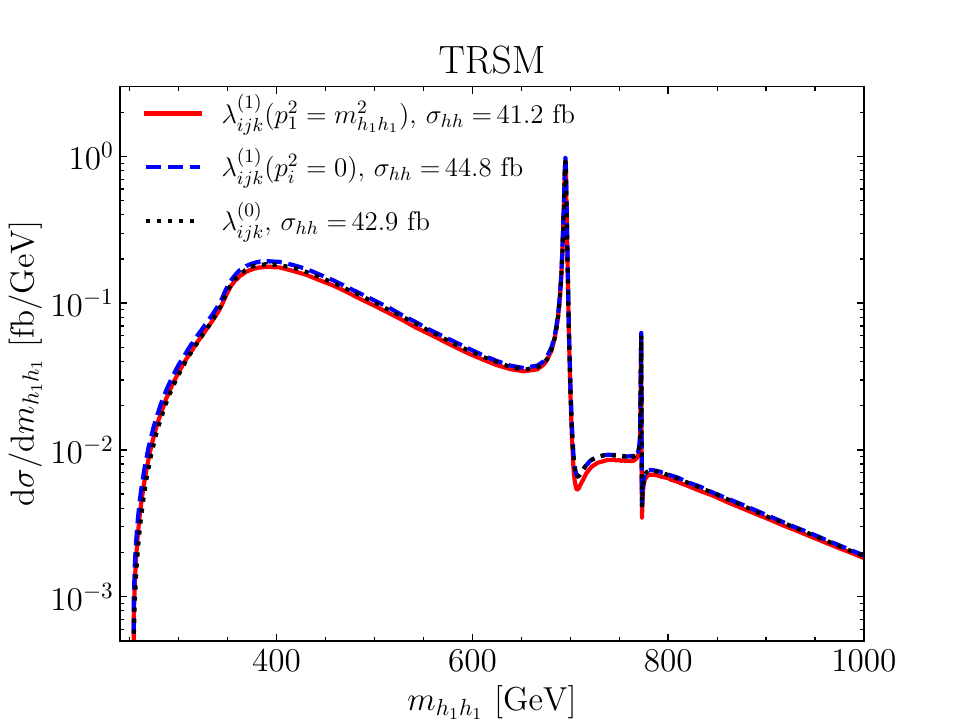}
    \caption{DifferentialHiggs-pair production cross sections as a function of $m_{h_1h_1}$ for the S2HDM (left) and TRSM (right) benchmark scenarios. Both scenarios contain two heavy CP-even resonances with masses matched to the N2HDM benchmark. The different scalar widths and trilinear couplings lead to distinct resonance shapes and different sensitivities to one-loop corrections. 
    }
    \label{fig:doublepeaks_STHDM_TRSM}
\end{figure}
The comparison with the S2HDM and TRSM in Fig.~\ref{fig:doublepeaks_STHDM_TRSM} further illustrates the model dependence of these effects. The S2HDM spectrum is qualitatively similar to the N2HDM one, but the larger widths of $h_2$ and $h_3$ lead to broader resonance structures. In the TRSM, the much smaller widths instead produce considerably narrower peaks, while the small loop corrections leave the spectrum largely unchanged once those are included. \s

These examples illustrate an additional limitation of interpretations based on a single isolated resonance. In models with several neutral scalars, the experimentally relevant $m_{hh}$ distribution may contain multiple resonances with different widths, together with interference among the resonant and non-resonant amplitudes. A consistent interpretation of di-Higgs searches in such scenarios therefore requires the full invariant-mass spectrum rather than independent limits applied separately to each resonance. \s

The template-based prescription introduced in the previous section can also be applied to scenarios with multiple resonances. The non-resonant contribution, including in particular its dependence on a loop-corrected value of $\kappa_\lambda$, can be combined with templates for the individual heavy-scalar resonances, providing a straightforward extension beyond the single-resonance case. This already captures the dominant effect of the continuum contribution and allows a broader range of models to be confronted with experimental searches. 
Regarding the comparison with the full result the same feature as discussed above also applies here in an even amplified form:
interference between the non-resonant amplitude and each resonance, as well as interference among the different resonant contributions, is generally model-dependent and 
can therefore not be
reproduced by a simple incoherent combination of templates. Thus, the prescription of the previous section remains a useful practical approximation and a step forward in the analysis, while a full treatment ultimately requires the complete multi-resonant $m_{hh}$ spectrum.

\section{Impact of Two-Loop Corrections to Trilinear Scalar Couplings on Di-Higgs Production in the R2HDM \label{sec:2loopimpact}}
\textit{Authors: J.~Braathen, F.~Egle, A.~Verduras Schaeidt \s}
\label{sec:R2HDM_2L}


In this section, we consider the impact of the two-loop corrections to the trilinear scalar couplings $\lambda_{hhh}$ and $\lambda_{hhH}$ --- involving BSM scalars and the top quark --- on Higgs pair production at the (HL-)LHC in the R2HDM. Details on the computation of the radiative corrections and the required renormalization of the model can be found in Ref.~\cite{Braathen:2026glt}. Results for the loop-corrected trilinear couplings are then incorporated into predictions for the di-Higgs production process $gg\to hh$, specifically the total cross-section and differential distributions with respect to the di-Higgs invariant mass $m_{hh}$, using the code \texttt{anyHH}~\cite{anyHH,Bahl:2026nsu}. The di-Higgs predictions are obtained at leading order in QCD, but a $K$-factor of 2{, inspired by results from \texttt{HPAIR} (cf.~also footnote~\ref{foot:kfactor}),} has been included to approximate the effect of NLO QCD corrections. \s

\begin{figure}
    \centering
    \includegraphics[width=0.49\textwidth]{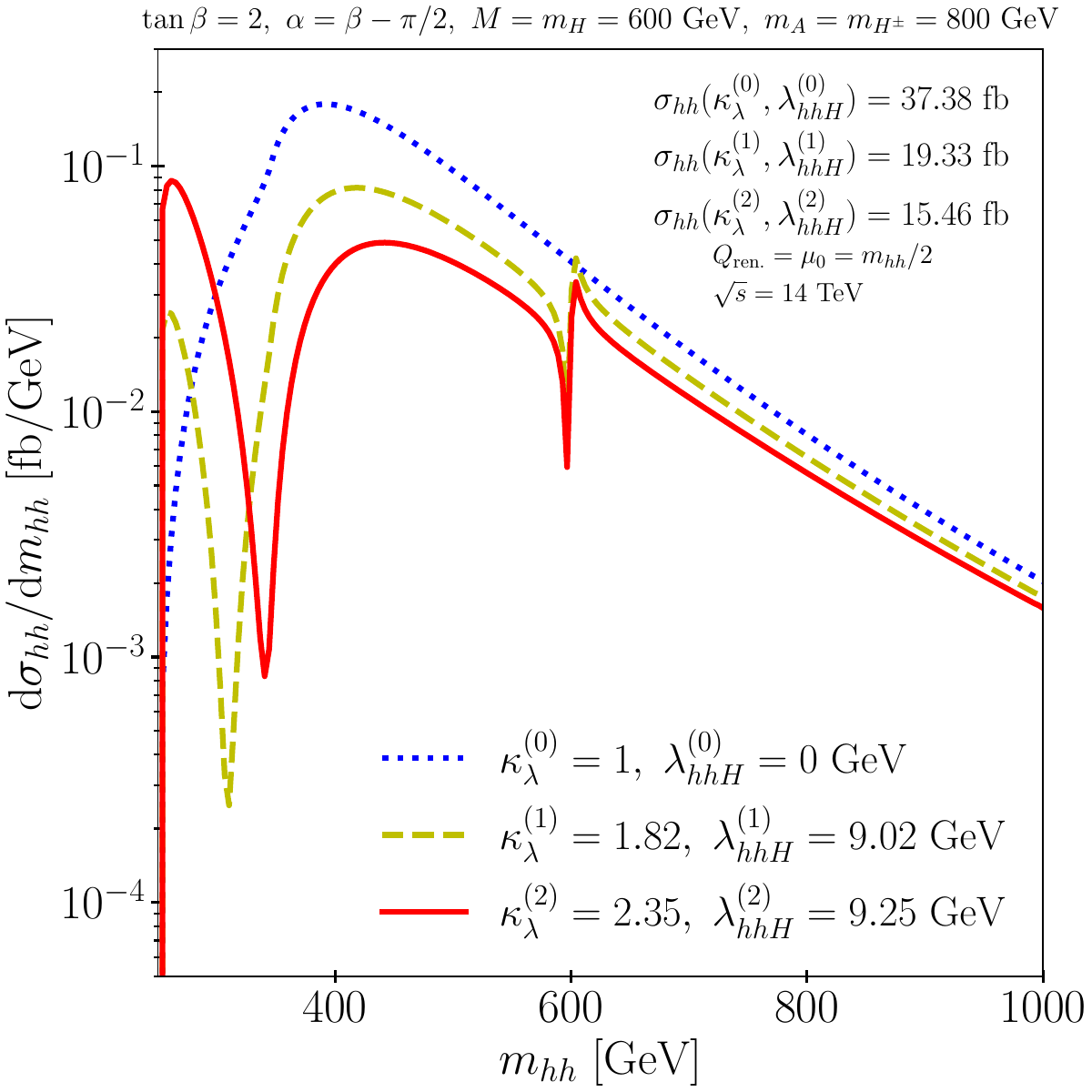}
    \includegraphics[width=0.49\textwidth]{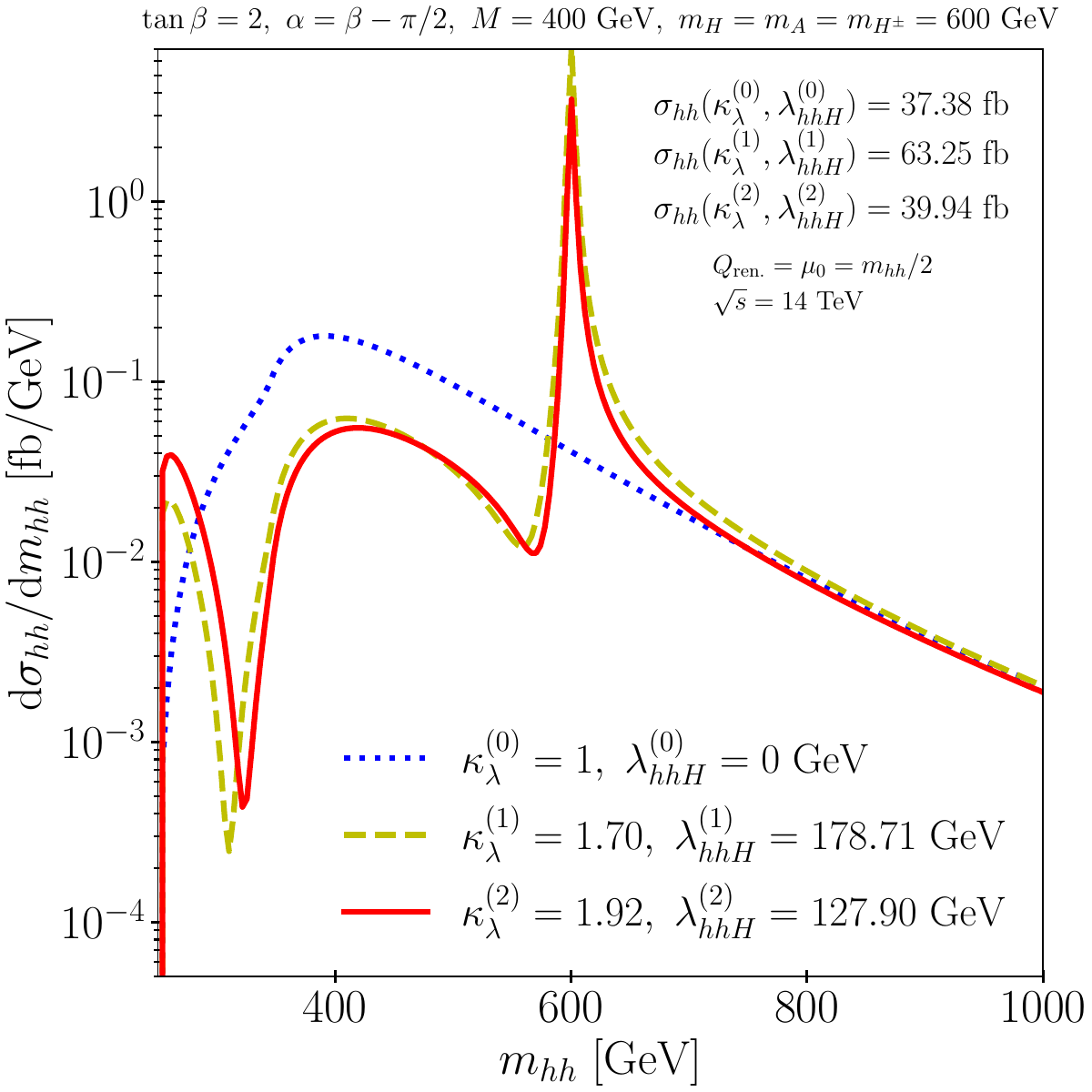}
    \caption{Differential cross-sections for Higgs pair production at the (HL-)LHC as a function of the di-Higgs invariant mass $m_{hh}$, computed using \texttt{anyHH} (taken from Ref.~\cite{Braathen:2026glt}).  \textit{Left:} results for BP1 defined by $M=m_H=600$ GeV, $m_A=m_{H^\pm}=800$ GeV, $\sin(\beta-\alpha)=1$, and $\tan\beta=2$; \textit{right:} results for BP2 defined by $M=400$ GeV, $m_H=m_A=m_{H^\pm}=600$ GeV, $\sin(\beta-\alpha)=1$, and $\tan\beta=2$. The different curves correspond to distributions calculated with trilinear scalar couplings computed at tree-level (dotted blue), one-loop (dashed yellow) and two-loops (solid red). A QCD $K$-factor of 2 is applied to approximate the contribution of NLO QCD corrections, while the PDF factorization scale is set to $\mu_0=m_{hh}/2$. {The values of $\lambda_{hhH}$ are quoted for a normalisation of this coupling as $\mathcal{L}\supset -\frac{1}{2}\lambda_{hhH}h^2H$.}}
    \label{fig:hh}
\end{figure}

We investigate two R2HDM benchmark scenarios featuring resonances at $m_H=600\ \text{GeV}$, defined as
\begin{align}
\label{eq:bp1}
\text{BP1: }\quad  M=m_H=600\text{ GeV},\ m_A=m_{H^\pm}=800\text{ GeV},\ \tan\beta=2,\ \sin(\beta-\alpha)=1\,,
\end{align}
and
\begin{align}
\label{eq:bp2}
\text{BP2:}\quad    M=400\text{ GeV},\ m_H=m_A=m_{H^\pm}=600\text{ GeV},\ \tan\beta=2,\ \sin(\beta-\alpha)=1\,.
\end{align}
The differential cross-section distributions for these two BPs are displayed in \cref{fig:hh} as a function of the di-Higgs invariant mass $m_{hh}$. The different colored curves correspond, respectively, to the results obtained with the trilinear scalar couplings calculated at the tree-level (blue dotted line), the one-loop (yellow dashed line) and two-loop (red solid line) order. The values of the total cross-sections, calculated using trilinear scalar couplings at different orders, are provided in the upper-right corners of both panels. \s

In both scenarios, the curve using tree-level trilinear couplings (blue dotted) is identical to the SM result, due to the alignment limit condition resulting in $\kappa_\lambda^{(0)}=1$ and $\lambda_{hhH}^{(0)}=0$. Once radiative corrections to $\lambda_{hhh}$ and $\lambda_{hhH}$ are taken into account, the $m_{hh}$ distributions are drastically modified, as can be seen from the yellow dashed and red solid lines (similar results have been obtained already in Refs.~\cite{Heinemeyer:2024hxa,Braathen:2025qxf,anyHH,Bahl:2026nsu}). The significant BSM corrections to $\lambda_{hhh}$ alter the interference pattern between the box and SM-like triangle diagrams: the location of the maximal destructive interference is shifted from near the threshold, where it occurs for $\kappa_\lambda^{(0)}=1$, to higher values of $m_{hh}$. In turn, this shift yields a significant enhancement of the distributions at the threshold. Furthermore, the non-zero value of $\lambda_{hhH}$ generated at the loop level leads to the appearance of a resonant contribution, with a pronounced dip-peak structure, around $m_{hh}\simeq m_H$. \s

The incorporation of the leading two-loop corrections to the trilinear scalar couplings does not lead to a new qualitative change of the differential distributions, thus featuring the desired perturbative convergence of the higher-order BSM effects. Nevertheless, the two-loop corrections still have a notable impact at the quantitative level. Most significantly, at two-loops the BSM deviation in $\kappa_\lambda$ is increased compared to the one-loop case, which results in a further shift of the location of the maximal interference between triangle and box contributions toward higher values of $m_{hh}$ --- farther away from the threshold. The resonant peaks at $m_{hh}\simeq m_H$ are less affected by the two-loop corrections, especially in BP1, although for BP2 the width and peak height of the resonance are modified by the $\sim 30\%$ decrease in $\lambda_{hhH}$. \s

The total cross sections are reduced by approximately $-20\%$ for BP1 and of $-37\%$ for BP2, once the two-loop corrections to the trilinear couplings are included. This behavior can be understood from the combined decreases caused by the change of the interference pattern\footnote{We recall in this context that the minimum of the di-Higgs cross-section for a floating $\kappa_\lambda$ occurs around $\kappa_\lambda\sim 2-2.5$~\cite{LHCHiggsCrossSectionWorkingGroup:2016ypw}.} at the threshold --- largest for BP1 --- and the effect on the resonant peak at $m_{hh}\simeq m_H$ --- most pronounced in BP2. These results again demonstrate the relevance of including higher-order corrections to trilinear scalar couplings in precision predictions for the Higgs pair production process.

\section{Impact of New-Physics Contributions on the Experimental Determination of $\kappa_\lambda$ \label{sec:newphysicsimpact}}
\textit{Authors: Johannes Braathen, Wrishik Naskar, Debankana Nath, Georg Weiglein}

\begin{figure}[h]
    \centering
    \includegraphics[width=0.49\textwidth]{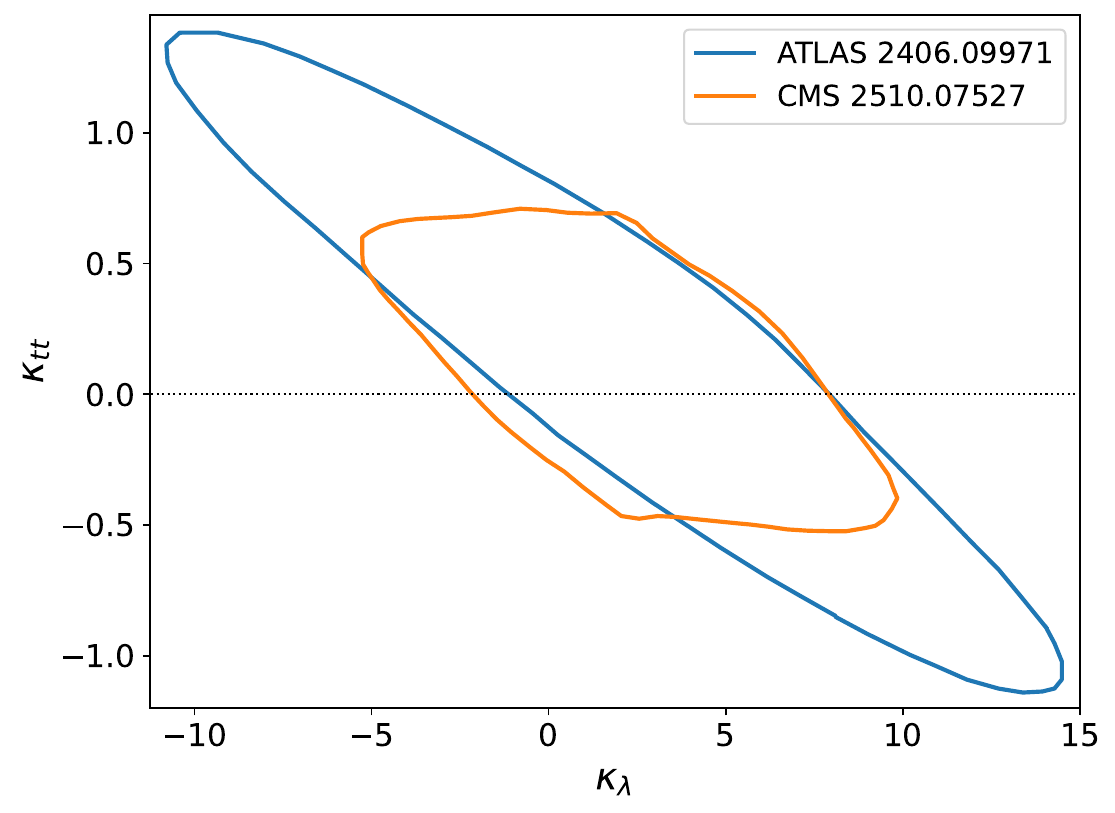}
    \includegraphics[width=0.45\textwidth]{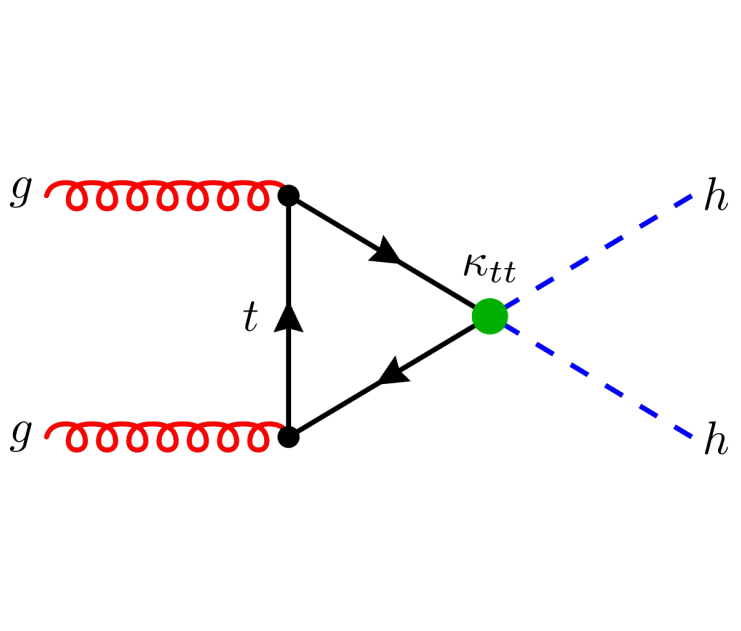}
    \caption{\textit{Left:} Observed regions allowed at 95\% CL in the $(\kappa_\lambda,\kappa_{tt})$ plane. The blue and orange lines correspond, respectively, to the results from ATLAS~\cite{ATLAS:2024ish} and CMS~\cite{CMS:2025ngq}. \textit{Right:} Feynman diagram contributing to the Higgs pair production process $gg\to hh$ in HEFT, involving $\kappa_{tt}$. }
    \label{fig:kappatt}
\end{figure}

The extraction of bounds on the coupling modifier of the trilinear Higgs self-coupling, $\kappa_\lambda$, from results of experimental searches for Higgs pair production typically rely on assumptions. 
Often only the coupling modifier $\kappa_\lambda$ is allowed to vary, while all other coupling modifiers in the experimental analysis are fixed to their SM values. However, a realistic BSM scenario giving rise to a non-SM value of $\kappa_\lambda$ could furthermore also modify additional quantities in the Higgs sector. 
In this context, it is especially important to consider the possible impact of coupling modifiers, or effective field theory (EFT) operators, that are not well constrained by single Higgs measurements. The two most prominent such coupling modifiers are $\kappa_{2V}$ and $\kappa_{tt}$, which can be defined theoretically in the framework of the Higgs Effective Field Theory (HEFT) (see e.g. Refs.~\cite{Buchalla:2018yce,Alasfar:2023xpc}). In Higgs pair production at the (HL-)LHC, $\kappa_{2V}$ (the coupling modifier for interactions between two Higgs bosons and two gauge bosons) enters\footnote{{$\kappa_{2V}$ also enters $Vhh$ production processes, see e.g.\ Ref.~\cite{ATLAS:2022fpx,CMS:2024fkb}, as well as in $VVh$ processes.}} in VBF-type production channels and can be constrained simultaneously with $\kappa_\lambda$ to a good extent. On the other hand,  $\kappa_{tt}$, which describes a non-standard effective contact interaction between two top quarks and two Higgs bosons, enters also in gluon-fusion type di-Higgs processes --- see the Feynman diagram in the right panel of \cref{fig:kappatt}. This coupling, which vanishes in the SM {at lowest order}, is 
essentially unconstrained from single Higgs production data. In the left panel of \cref{fig:kappatt}, we reproduce the contours of regions of the $(\kappa_\lambda,\kappa_{tt})$ plane allowed at the 95\% confidence level (CL), from ATLAS~\cite{ATLAS:2024ish} (blue line) and CMS~\cite{CMS:2025ngq} (orange line). These results show that for $\kappa_{tt}\neq 0$ the limits on $\kappa_\lambda$ are significantly modified and as a consequence the sensitivity to $\kappa_\lambda$ drastically degrades compared to the case where only $\kappa_\lambda$ is allowed to vary. 
{While this important feature is phrased here in terms of the effective coupling $\kappa_{tt}$, it could also be expressed in terms of an effective $gghh$ coupling or, more generally, in terms of any BSM contribution to the Higgs pair production cross section that goes beyond a modification of $\kappa_\lambda$.}
\s

A natural question is then {what kind of potentially realistic scenarios of BSM theories would lead to a significant degradation of the experimental limits that can be set on $\kappa_\lambda$.} 
As {a simple} illustrative example, we investigate 
{a toy model featuring a value of $\kappa_\lambda$ that is outside of the experimental range of 
$-0.71<\kappa_\lambda<6.1$ of the ATLAS and CMS Run~2 combination~\cite{CMS:2026nuu} 
that has been obtained under the assumption that all other Higgs couplings are fixed to their SM values and that there are no further BSM contributions. 
Sizable contributions to $\kappa_\lambda$ could be caused for instance by potentially large loop contributions  of additional Higgs bosons that are too heavy to be directly detectable at the LHC or that are inert such that they do not give $s$-channel contributions to Higgs pair production, or alternatively by mixing effects. Besides this modification of $\kappa_\lambda$ the only other BSM contribution in the considered toy model is a light additional CP-even Higgs boson $H$. Inspired by an analysis of the R2HDM we consider scenarios with the following parameter values for the $hhH$ and $ttH$ couplings as well as $\kappa_\lambda$ and $m_H$ in this model}
{
\begin{align}
    &\text{BP A: }m_H=171\text{ GeV},\ \kappa_\lambda=-1.1,\ \lambda_{hhH}=-203\text{ GeV},\ y_{ttH}=-0.268\,,
\end{align}
and
\begin{align}
    &\text{BP B: }m_H=175\text{ GeV},\ \kappa_\lambda=6.7,\ \lambda_{hhH}=234\text{ GeV},\ y_{ttH}=-0.268\,,
\end{align}
where the coupling $\lambda_{hhH}$ is normalized 
as $\mathcal{L}\supset-\frac{1}{2}\lambda_{hhH}h^2H$. We have verified that scenarios with these parameter values in the R2HDM are allowed by the}
state-of-the-art theoretical and experimental constraints, most importantly searches for BSM Higgs bosons and the compatibility with experiment of the signal strengths of the detected Higgs boson (verified using \texttt{HiggsTools}~\cite{Bahl:2022igd,Bahl:2026yal}). \s

{The lowest-order $s$-channel contribution of the light additional Higgs boson $H$ gives rise to a reduction of the total Higgs pair production cross section in both scenarios. For the examples of $\kappa_\lambda=-1.1$ (BP A) and $\kappa_\lambda=6.7$ (BP B), this
yields downward shifts of the total cross section, obtained using \texttt{anyHH}~\cite{anyHH,Bahl:2026nsu} (for $\sqrt{s}=13\text{ TeV}$), 
of 
$\Delta\sigma_{hh} = -30.5\text{ fb}$ and $\Delta\sigma_{hh} = -44.1 \text{ fb}$
for the two considered example scenarios relative to the SM-like cross section 
for the same values of $\kappa_\lambda$ and where the additional light Higgs boson $H$ is absent. The comparison with the cross section that is excluded at the 95\% C.L.\ by the ATLAS and CMS Run~2 combination for the corresponding values of $\kappa_\lambda$ shows that these scenarios are 
actually allowed because of the downward shift of the cross section.}\s

{Our results indicate that even in a simple R2HDM-inspired scenario the  
 contribution from the exchange of a BSM Higgs boson $H$ 
 can give rise to a sizable shift of the total Higgs pair production cross section which as a consequence enlarges the allowed range of $\kappa_\lambda$ in a similar way as it is encountered in the {ATLAS and CMS analyses} shown in \cref{fig:kappatt}, where the assumption of $\kappa_{tt} = 0$ leads to different limits on $\kappa_\lambda$ compared to the cases assuming non-zero $\kappa_{tt}$.}
We suggest the {discussed example scenarios} 
for further investigations in relation with Higgs pair production searches at the \mbox{(HL-)LHC}. In this way the impact of {BSM contributions from the exchange of a 
relatively light 
BSM scalar $H$} on the experimental determination of $\kappa_\lambda$ can be studied for realistic BSM scenarios. 

\section{Conclusions \label{sec:concl}}
The discovery of the Higgs boson not only marked a milestone for particle physics, it also immediately triggered the investigations of its properties which help us to get deeper insights into the true theory underlying nature. While the SM of particle physics has been tested at the quantum level, it cannot answer all of our open questions, in particular, why there is more matter than antimatter in the universe. Here, the (thermal evolution of the) vacuum structure of the Higgs potential plays an important role to solve this puzzle. In extended Higgs sectors with additional scalar fields, the Higgs potential acquires a complicated structure, which experimentally is tested through the measurement of the scalar self-interactions. These are accessible in the production of two or more scalars. The LHC experiments have provided first limits on the non-resonant and resonant production of Higgs-boson pairs. These extremely challenging measurements require input from the theoretical side. Precise theoretical predictions for the observables have to be provided, but also phenomenological guidance is required. Benchmark signatures are called for in order to prepare the analyses for the multiple new physics effects that can arise in BSM Higgs sector extensions and to facilitate the interpretation of the experimental observations. Here, also the discussion of the impact of the arising new physics effects on the experimental distributions is of utmost importance in order to consistently interpret the results. \s

This contribution seeks to further explore these phenomenological aspects. We presented benchmark points in archetypical Higgs-sector extensions tested by experiment, highlighting the (sometimes exotic) effects that can be expected and how they can be used to single out the underlying physics, possibly also distinguishing models. They were derived through extensive scans in the parameter spaces of the models, partially applying machine learning techniques for efficient sampling, and taking into account all relevant theoretical and experimental constraints. The models discussed are the R2HDM, C2HDM, N2HDM, S2HDM, TRSM, A2HDM, NMSSM, nMSSM, and the composite 2HDM. We then moved on to the discussion of the BSM effects, that can impact the differential distributions of di-Higgs boson production cross sections used by experiment and that have to be taken into account in order to be able to consistently interpret the measurements in the BSM context. Thus, interference effects between resonant and non-resonant di-Higgs productions can significantly affect invariant mass distributions, but also sizable higher-order corrections to the trilinear scalar couplings, as they can arise in certain Higgs sector extensions, can significantly change the BSM theory predictions. Moreover, new coupling contributions that may be present in new physics extensions have an effect and must be taken into account. We presented sample parameter points that allow to test these effects. We furthermore outlined a simple prescription for incorporating the most important non-resonant contributions into experimental analyses for resonant di-Higgs production. \s

With our work, we hope to contribute to the measurement and consistent interpretation of the multi-scalar production processes in BSM models that will give us deep insights in the vacuum structure of the universe and help us advance our knowledge of the true nature underlying physics. 

\clearpage
\section*{Acknowledgments}

The research of R.B.\ and M.M.\ is supported by the Deutsche Forschungsgemeinschaft (DFG, German Research Foundation) under grant 396021762 - TRR 257. T.R.\ and M.O.\ are supported by the Croatian Science Foundation (HRZZ) under Grant No. HRZZ-IP 2022-10-2520.  In addition, M.O.\ acknowledges support from COMETA (COmprehensive Multiboson Experiment–Theory Action) through a Short-Term
Scientific Mission (STSM) within COST Action CA22130. S.P.\ acknowledges the \textit{Mobilnost Istraživača} program for supporting a visit to the Ruđer Bošković Institute. 
J.B., F.E.\ and A.V.S.\ are supported by the DFG Emmy Noether Grant No.\ BR 6995/1-1. J.B., F.E., D.N., W.N., A.V.S.\ and G.W.\ acknowledge support by the Deutsche Forschungsgemeinschaft (DFG, German Research Foundation) under Germany's Excellence Strategy --- EXC 2121 ``Quantum Universe'' --- 390833306. This work has been partially funded by the Deutsche Forschungsgemeinschaft (DFG, German Research Foundation) --- 491245950.  K.R.\ acknowledges support
of the Spanish Agencia Estatal de Investigación through the grant IFT Centro de Excelencia
Severo Ochoa CEX2020-001007-S funded by MCIN/AEI/10.13039/ 501100011033. The project that gave rise to these results received the support of a fellowship from the “la Caixa” Foundation (ID 100010434) number  LCF/BQ/PI24/12040018. A.D. is supported by the Carl Trygger Foundation under the project CTS 23:2930.  S.M. is supported in part through the NExT Institute and STFC Consolidated Grant ST/X000583/1.
The work of S.D.C. and L.D.R. has been supported by the research grant number 20227S3M3B “Bubble Dynamics in Cosmological Phase Transitions” under the program PRIN 2022 of the Italian Ministero dell’Universit\`{a} e Ricerca (MUR). RS acknowledge financial support from FCT under contracts UID/PRR2/00618/2025 (https://doi.org/10.54499/UID/PRR2/00618/2025), UID/PRR/00618/2025
(https://doi.org/10.54499/UID/PRR/00618/2025), and UID/00618/
\noindent
2025 (https://doi.org/10.54499/UID/00618/2025).

{
}

\bibliography{ref}

\clearpage

\appendix

\end{document}